\documentclass{article}
\usepackage{arxiv} % Same base template supplied as the example.
\usepackage[utf8]{inputenc}
\usepackage[T1]{fontenc}
\usepackage{amsmath,amssymb,amsfonts}
\usepackage{amsthm}
\usepackage{graphicx}
\usepackage{microtype}
\usepackage{booktabs}
\usepackage{url}
\usepackage{natbib}
\usepackage{caption}
\usepackage{float}
\usepackage{subcaption}
\usepackage[section]{placeins}
\usepackage{hyperref}
\usepackage{algorithm}
\usepackage{algpseudocode}

\newtheorem{theorem}{Theorem}
\newtheorem{proposition}{Proposition}
\newtheorem{corollary}{Corollary}

\title{Calligraphic Cutting: Discrete Image Resizing with Cuts in Continuous Domain}

\author{
Youyou Wang\\
Original Research: Computer Science and Engineering, \\
College of Engineering \\
Texas A\&M University, USA \\
\texttt{kingyy2010@gmail.com}
\And
\href{https://orcid.org/0000-0003-3618-4166}{\includegraphics[scale=0.06]{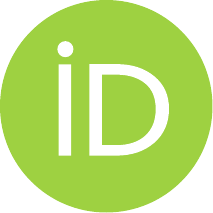}\hspace{1mm}Ergun Akleman} \\
Visual Computing \& Computational Media, SPVFA \\
Computer Science and Engineering, COE \\
Texas A\&M University, USA \\
\texttt{ergun@tamu.edu}
}
\date{December 2026}
\renewcommand{\shorttitle}{Calligraphic Cutting}
\hypersetup{
  pdftitle={Calligraphic Cutting: Discrete Image Resizing with Cuts in Continuous Domain},
  pdfauthor={Youyou Wang and Ergun Akleman},
  pdfsubject={Computer graphics; content-aware image retargeting},
  pdfkeywords={calligraphic cutting, image retargeting, seam carving, content-aware resizing}
}

\begin{document}

\maketitle

\begin{abstract}
Calligraphic cutting is a content-aware image resizing method that extends seam carving by replacing pixel-wide monotone seams with strip-shaped cuts defined in a continuous image domain. Their medial axes can follow image contours, allowing the removal of low-energy regions that conventional seams cannot access. Although this approach was originally introduced in a short presentation at SIGGRAPH 2012, its complete theoretical formulation, algorithmic details, and extensive experimental results have not previously been published. Furthermore, the original MATLAB implementation was not widely accessible. In this paper, we revisit the original work, provide its theoretical foundations and experimental results, and make the method publicly accessible through newly developed Python and interactive web-based implementations. During the reconstruction of the original algorithm, we also investigated several alternative strategies involving more elaborate energy functions, explicit detection of critical points, and additional geometric constraints. Interestingly, these experiments demonstrated that increased computational complexity does not necessarily improve geometric preservation. Our original algorithm, which combines flexible composite cutting trajectories with a simple gradient-based energy function, remains remarkably effective. By making both the theoretical framework and practical implementations publicly available, we aim to facilitate independent evaluation, reproduction, and further development of calligraphic cutting.
\end{abstract}


%%%%%%%%%%%%%%%%%%%%%%%%%%%%%%%%%%%%%%%%
%%%%%%%%%%%%%%%%%%%%%%%%%%%%%%%%%%%%%%%%
\section{Introduction and Motivation}\label{sec:intro}  %% sec 1

This paper revisits calligraphic cutting, a geometric approach to content-aware image resizing that we originally introduced in 2012. Our motivation for revisiting this work is twofold: to make the original theoretical framework, algorithmic details, and extensive experimental results publicly accessible, and to reassess the fundamental principles of the method through the development of new software implementations. We begin by presenting the historical background of the work and explaining our motivation for making it publicly available. We then discuss the limitations of existing image resizing approaches and introduce the geometric reasoning behind calligraphic cutting. After summarizing our original theoretical contributions, we describe our recent efforts to reconstruct the algorithm and investigate alternative computational strategies. A central theme throughout this paper is the relative importance of constructing geometrically meaningful cuts rather than relying on increasingly sophisticated energy functions to compensate for geometric limitations.

\begin{figure}[htbp!]
\centering
\begin{subfigure}[b]{0.27\textwidth}
\centering
\includegraphics[width=\linewidth]{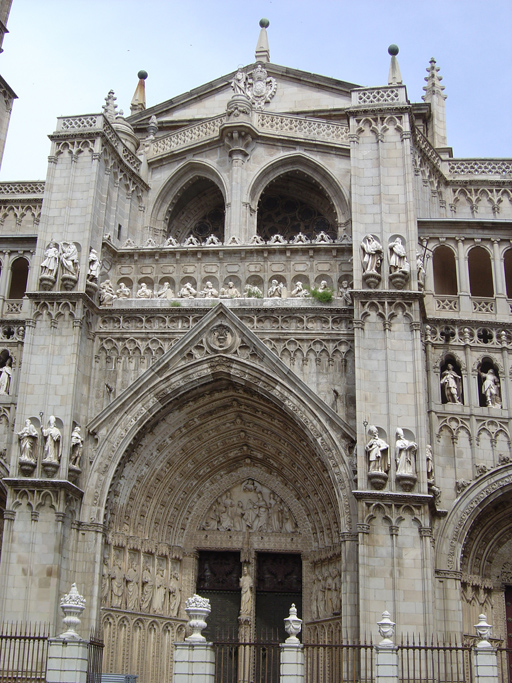}
\caption{Original \\image}
\end{subfigure}
\hfill
\begin{subfigure}[b]{0.135\textwidth}
\includegraphics[width=\linewidth]{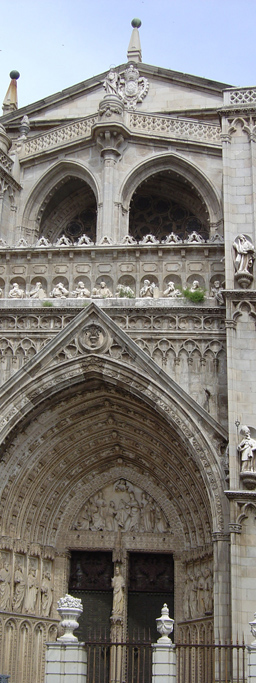}
\caption{50\% \\cropping}
\end{subfigure}
\hfill
\begin{subfigure}[b]{0.135\textwidth}
\includegraphics[width=\linewidth]{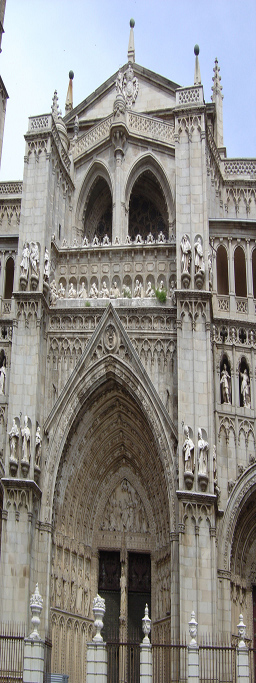}
\caption{50\% \\scaling}
\end{subfigure}
\hfill
\begin{subfigure}[b]{0.135\textwidth}
\includegraphics[width=\linewidth]{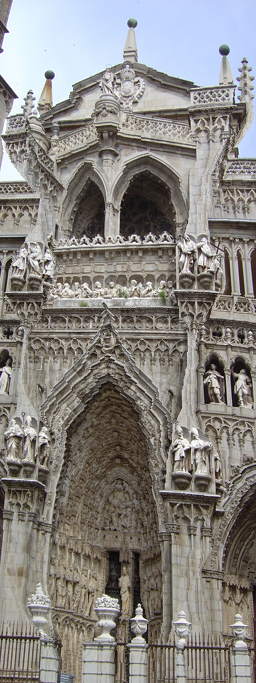}
\caption{Seam carving \\(SC)}
\end{subfigure}
\hfill
\begin{subfigure}[b]{0.135\textwidth}
\includegraphics[width=\linewidth]{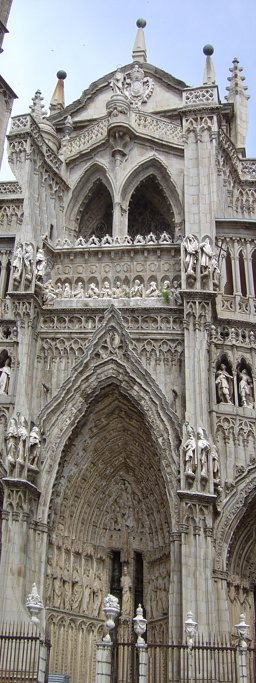}
\caption{Improved \\Seam Carving}
\end{subfigure}
\hfill
\begin{subfigure}[b]{0.135\textwidth}
\includegraphics[width=\linewidth]{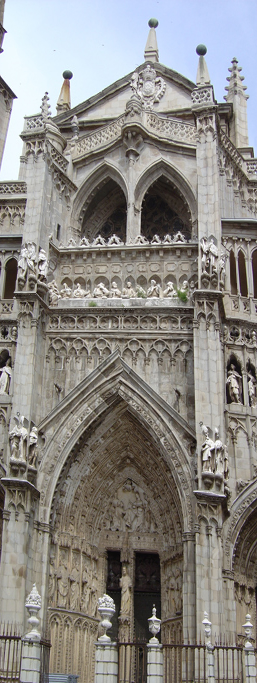}
\caption{Calligraphic Cutting}
\end{subfigure}
\caption{Comparison of image resizing strategies after reducing the image width to 50\% of its original value. Cropping preserves the geometry of retained content but removes surrounding architectural features. Nonuniform scaling retains the depicted content but changes slopes, angles, and proportions. Seam carving and improved seam carving introduce visible irregularities in the architectural contours. Calligraphic cutting reduces the dimensions of individual features while better preserving their characteristic geometry. In particular, the pointed entrance arch becomes narrower and its apex moves downward.}
\label{fig:teaser}
\end{figure}

\subsection{Historical Background and Motivation for Revisiting the Method}

Calligraphic cutting was originally developed in 2012 and introduced in a short publication at ACM SIGGRAPH 2012 \citep{WangAkleman2012}. Although the original research included a detailed theoretical framework, a practical implementation, and an extensive collection of experimental comparisons, the limited publication format did not allow us to communicate the full scope of the work. In particular, the geometric properties of calligraphic cuts and the advantages of formulating discrete image resizing in a continuous domain are difficult to appreciate from the short publication alone. A full-length manuscript was prepared in 2013, but we did not make it publicly available. 

Our original implementation was written in MATLAB and was not distributed in a readily accessible form. Consequently, other researchers and practitioners had limited opportunities to experiment with the method, reproduce our results, or explore alternative formulations. More than a decade later, we decided to revisit the work and make its theoretical foundations, algorithmic details, experimental results, and software implementations publicly accessible. The project page is at \url{https://people.tamu.edu/~ergun/software/calligraphic_cutting/}, accessible through the software collection at \url{https://people.tamu.edu/~ergun/software/index.html}.  The present manuscript documents the original research, including comparisons originally prepared as supplementary material, and reports observations from our recent efforts to reconstruct the algorithm.

\begin{figure}[htbp!]
\centering
\begin{subfigure}[b]{0.24\textwidth}
\includegraphics[width=\linewidth]{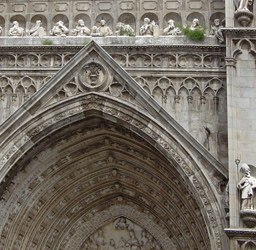}
\caption{Cropping}
\end{subfigure}
\hfill
\begin{subfigure}[b]{0.24\textwidth}
\includegraphics[width=\linewidth]{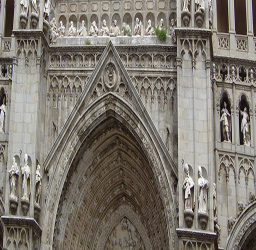}
\caption{Nonuniform scaling}
\end{subfigure}
\hfill
% \begin{subfigure}[b]{0.24\textwidth}
% \includegraphics[width=\linewidth]{images/teaser_20}
% \caption{Seam carving Detail}
% \end{subfigure}
% \hfill
\begin{subfigure}[b]{0.24\textwidth}
\includegraphics[width=\linewidth]{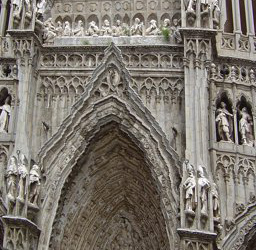}
\caption{Improved SC}
\end{subfigure}
\hfill
\begin{subfigure}[b]{0.24\textwidth}
\includegraphics[width=\linewidth]{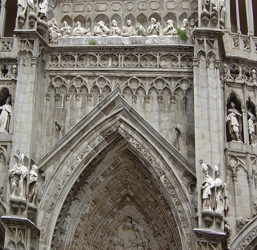}
\caption{Calligraphic cutting}
\end{subfigure}
\caption{Enlarged details of the pointed entrance arch in Figure~\ref{fig:teaser}. (a) Cropping retains the original slopes and apex angle but removes surrounding content. (b) Nonuniform scaling changes the slopes of the arch boundaries and the angle at the apex. (c) Improved seam carving introduces irregularities along the arch and adjacent architectural contours. (d) Calligraphic cutting lowers the apex while approximately preserving the slopes and apex angle, the surrounding reliefs, and the straightness of the column boundaries. This comparison illustrates how the dimensions of a feature can change substantially without comparably large changes in its characteristic geometry.}
\label{fig:teaser_detail}
\end{figure}

Interestingly, the practical motivation that led to our original research remains relevant more than a decade later. Despite the considerable amount of research devoted to content-aware image resizing since the introduction of seam carving in 2007, the standard mechanisms for responsive image presentation on the Web remain predominantly based on scaling, cropping, and selection among alternative image versions. Although content-aware resizing is available in some specialized image-processing applications and image-delivery services, it has not become a native, general-purpose mechanism for responsive image presentation in Web browsers (see Section~\ref{sec:previouswork}). This apparent gap between academic research and routine Web-based image presentation motivates us to revisit the fundamental problem. In particular, we believe that computational simplicity, geometric preservation, interactive performance, and ease of deployment deserve renewed consideration alongside the visual quality of individual retargeting results.

\subsection{Motivation for Calligraphic Cutting}

% Although there have been standards such as HTML that support dynamic text and page layout for more than two decades, visual media such as images and videos in layouts typically remain rigid.
The variety of display devices with significantly different sizes and aspect ratios creates a need for flexible image resizing methods. The broader problem of adapting visual media to different display dimensions is known as media retargeting. Here we focus on image resizing, although the underlying geometric framework may also be useful for other visual media. Cropping preserves the geometric properties of retained content but can remove important features, whereas nonuniform scaling retains the depicted content but changes slopes, angles, and curvatures.

\citet{Avidan2007} introduced seam carving, which changes image dimensions by progressively removing or inserting connected paths of pixels. % from top to bottom, or from left to right.
An important conceptual contribution of seam carving is that resizing can be achieved by removing selected regions and changing proximity relationships within an image rather than continuously deforming its entire contents. Conventional seams work particularly well when sufficiently large, accessible low-energy regions exist. As these regions diminish, however, seam carving can introduce geometric discontinuities. Several improvements and alternative approaches have been proposed to address these problems \citep{Rubinstein2008,Wang2008,Rubinstein2009}.

Comparative studies conducted around the time of our original research \citep{Castillo2011,Rubinstein2010} ranked seam carving among the less favored approaches, while cropping performed relatively well. Subjective evaluations further suggested that loss of information can be more acceptable than distortions and discontinuities \citep{Gutierrez2011}. We believe that the underlying concept of seam carving remains powerful and that its limitations arise, at least in part, from the restricted geometry of discrete seams. Our motivation was therefore to reconsider the geometry of the cutting operation itself, rather than to introduce a more elaborate energy function.

Figures~\ref{fig:teaser} and~\ref{fig:teaser_detail} illustrate this motivation. The objective of calligraphic cutting is not necessarily to preserve the dimensions or proportions of individual features, but to preserve their characteristic geometric properties while allowing their dimensions to change. The pointed entrance arch provides a particularly clear example: it becomes narrower and shorter without the pronounced change in apex angle associated with nonuniform scaling. Our original approach uses a simple gradient-based energy function without requiring user-specified importance or saliency maps.

\begin{figure}[htbp!]
\centering
\begin{subfigure}[b]{0.46\textwidth}
\centering
\includegraphics[width=\linewidth]{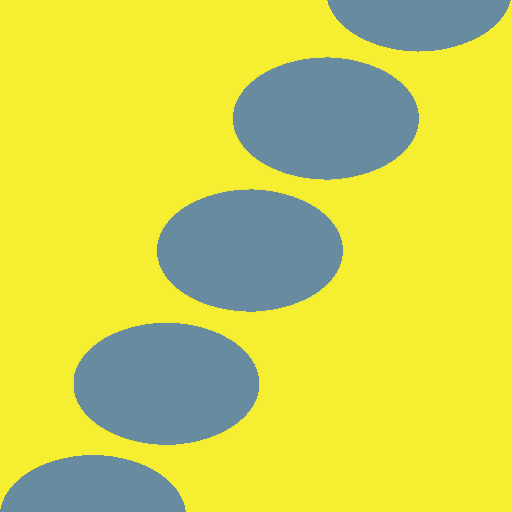}
\caption{Original}
\end{subfigure}
\hfill
\begin{subfigure}[b]{0.17\textwidth}
\centering
\includegraphics[width=\linewidth]{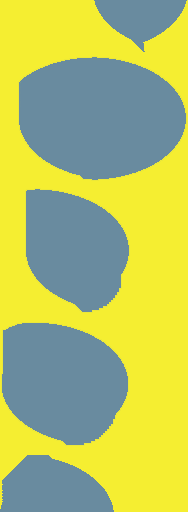}
\caption{SC}
\end{subfigure}
\hfill
\begin{subfigure}[b]{0.17\textwidth}
\centering
\includegraphics[width=\linewidth]{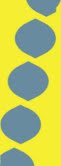}
\caption{Improved SC}
\end{subfigure}
\hfill
\begin{subfigure}[b]{0.17\textwidth}
\centering
\includegraphics[width=\linewidth]{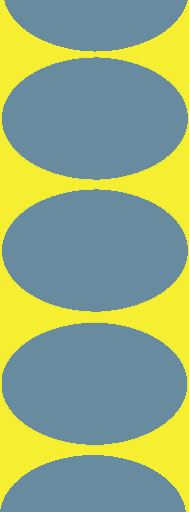}
\caption{CC}
\end{subfigure}
\caption{An image containing low-energy regions inaccessible to conventional seams. Seam carving and improved seam carving create discontinuities, while calligraphic cuts can reach and remove those low-energy regions.}
\label{fig:comparison00}
\end{figure}

\subsection{Fundamental Contributions}

The original work has three principal theoretical contributions. The first is the generalization of seams to calligraphic cuts defined in a continuous domain. Unlike conventional discrete seams, their piecewise-linear medial axes can undergo substantial horizontal displacement between successive rows for top-to-bottom cuts (or vertical displacement between columns for left-to-right cuts). This additional freedom allows cuts to follow contours and reach low-energy regions inaccessible to conventional seams, as illustrated in Figure~\ref{fig:comparison00}.

\begin{figure}[htbp!]
\centering
\begin{subfigure}[b]{0.235\textwidth}
\centering
\includegraphics[width=\linewidth,height=1.85in,keepaspectratio]{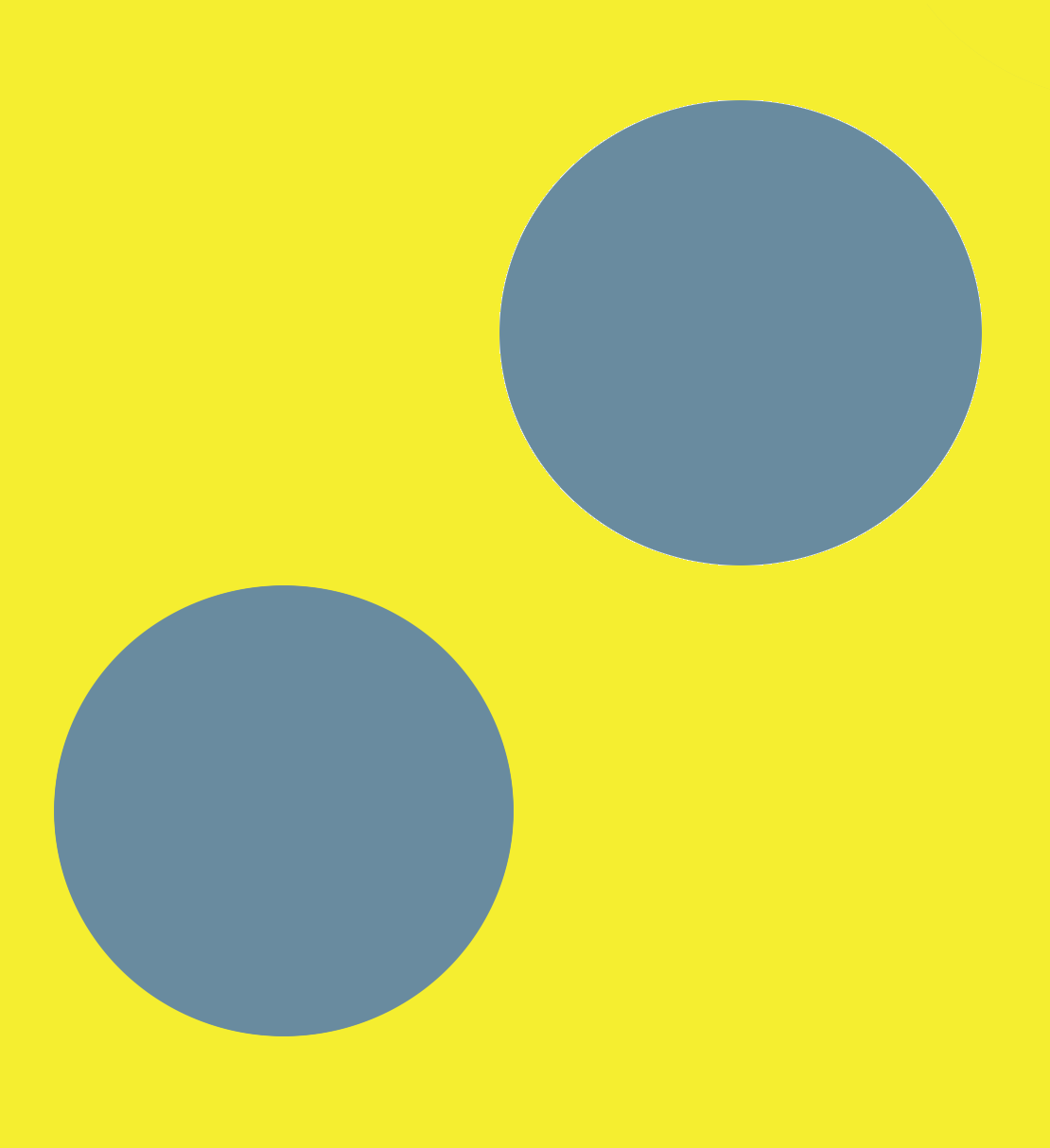}
\caption{Original}
\end{subfigure}
\hfill
\begin{subfigure}[b]{0.235\textwidth}
\centering
\includegraphics[width=\linewidth,height=1.85in,keepaspectratio]{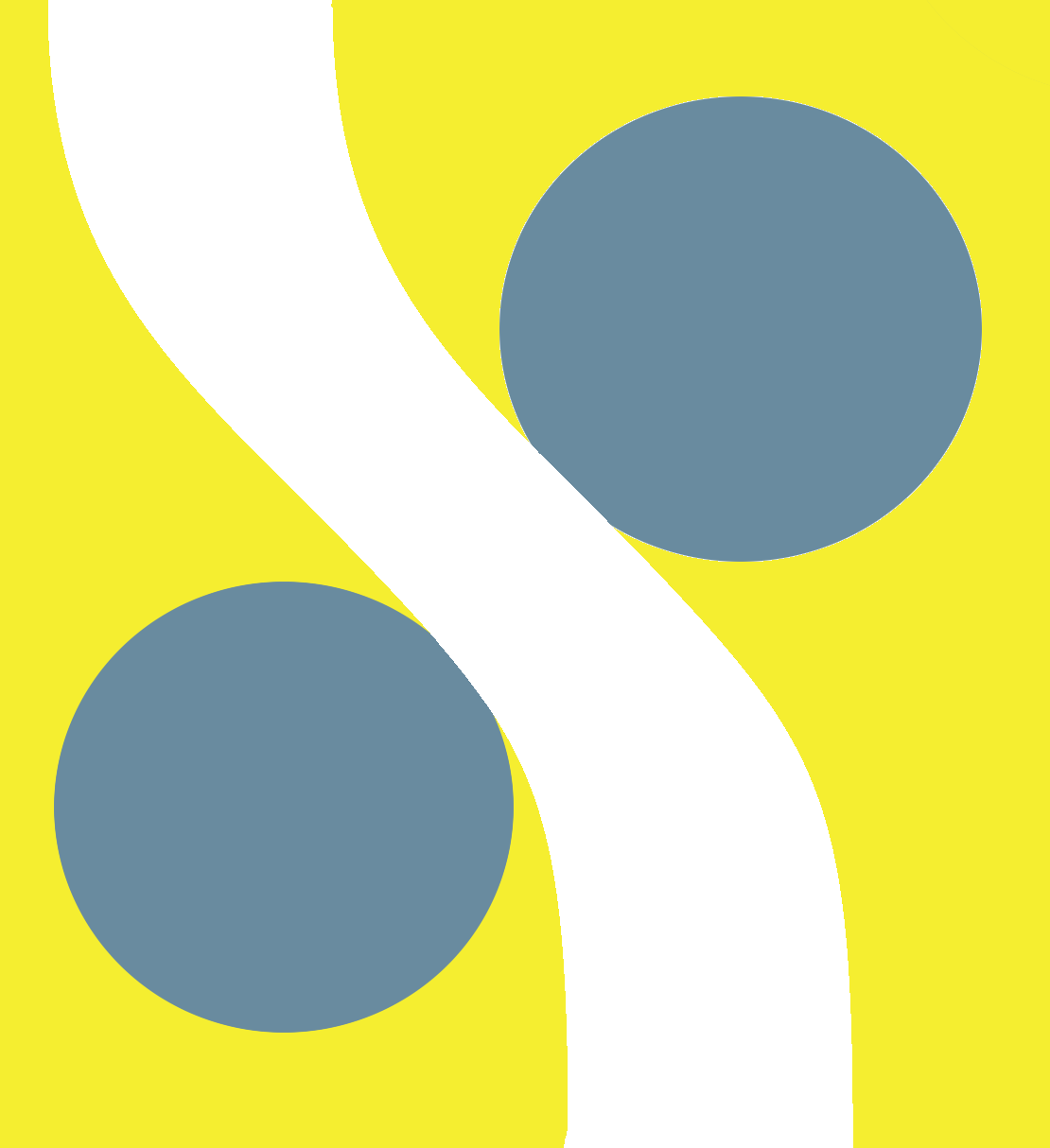}
\caption{Cut}
\end{subfigure}
\hfill
\begin{subfigure}[b]{0.175\textwidth}
\centering
\includegraphics[width=\linewidth,height=1.85in,keepaspectratio]{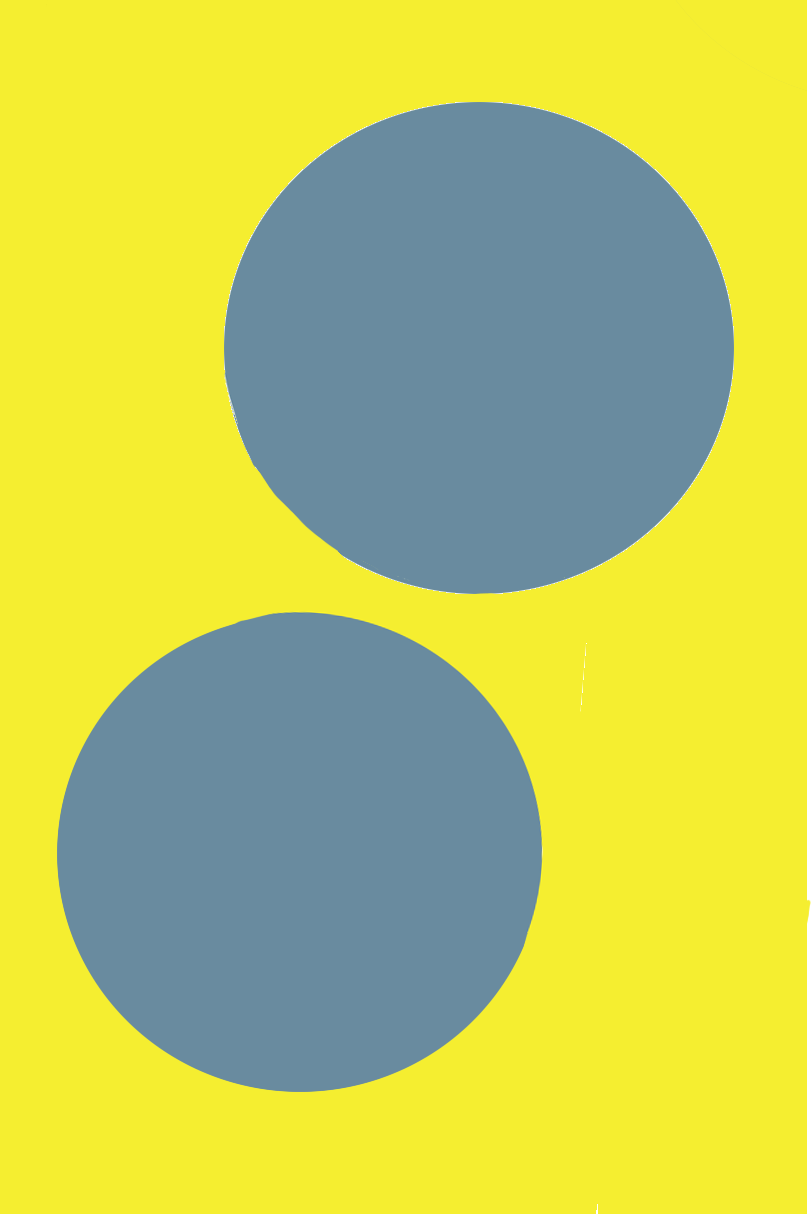}
\caption{Joined}
\end{subfigure}
\hfill
\begin{subfigure}[b]{0.175\textwidth}
\centering
\includegraphics[width=\linewidth,height=1.85in,keepaspectratio]{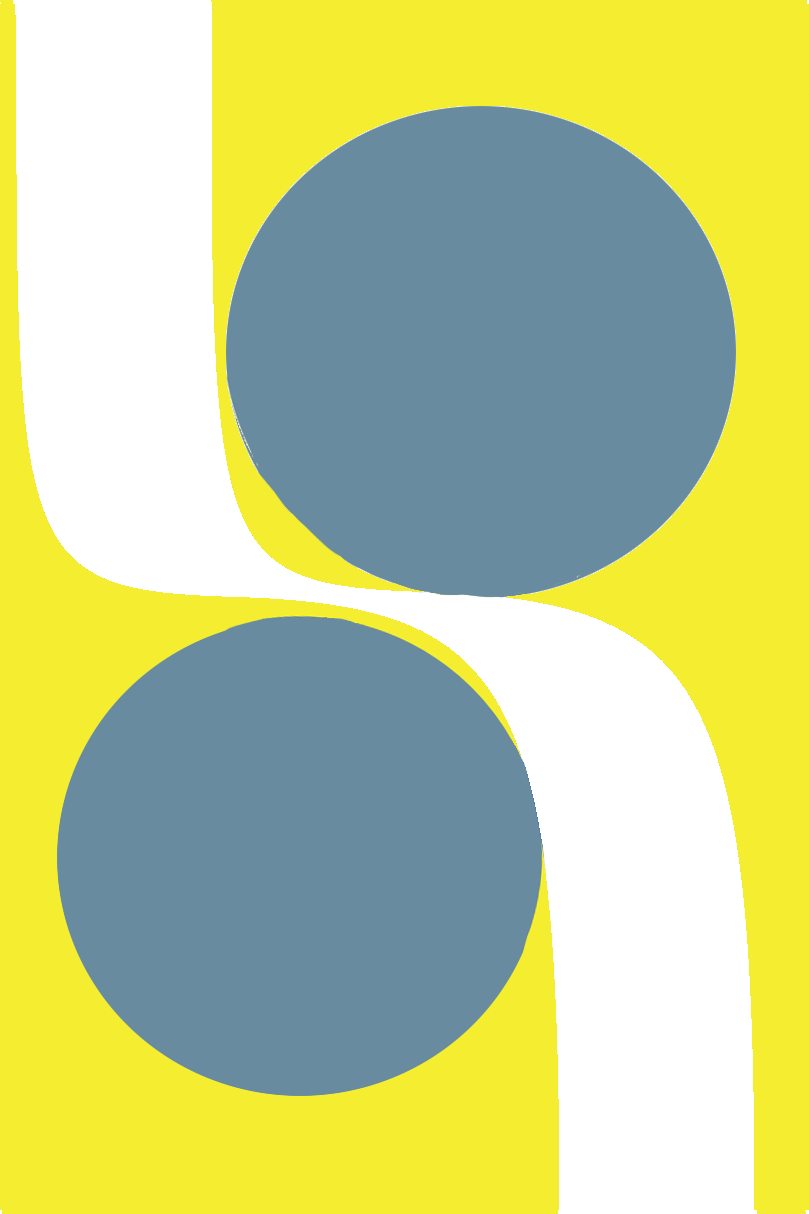}
\caption{Cut again}
\end{subfigure}
\hfill
\begin{subfigure}[b]{0.135\textwidth}
\centering
\includegraphics[width=\linewidth,height=1.85in,keepaspectratio]{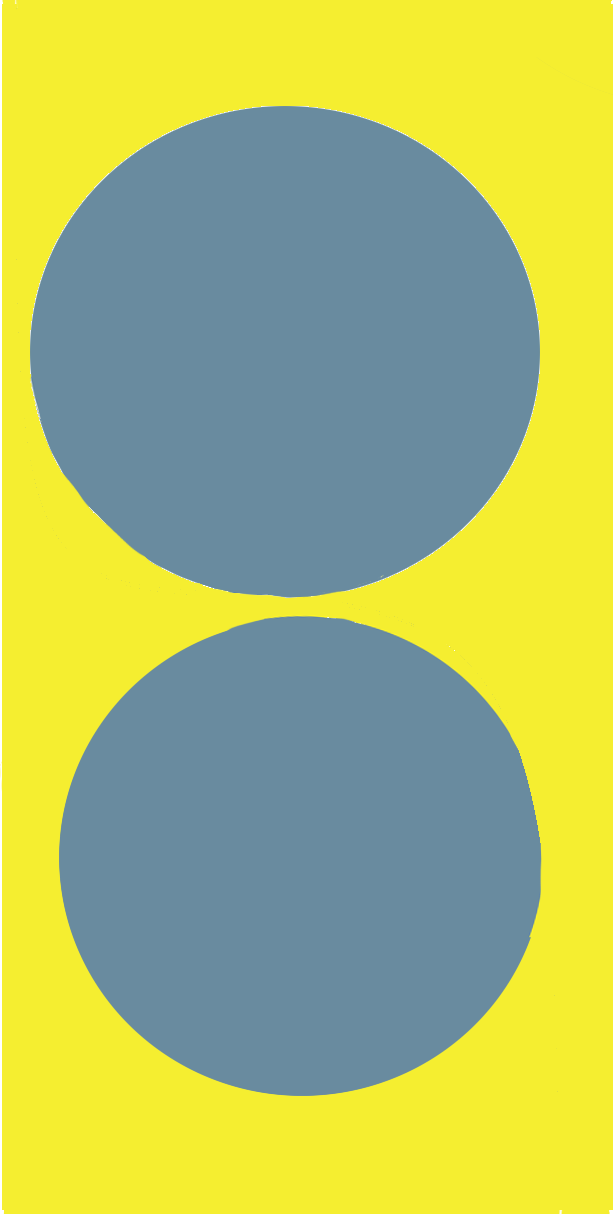}
\caption{Joined again}
\end{subfigure}
\caption{A succession of top-to-bottom calligraphic cuts. After each removal and rejoining operation, the image becomes $\lambda$ narrower. For gradual resizing we choose $\lambda=1$, although the width need not be an integer or remain constant.}
\label{fig:CCC}
\end{figure}

The second contribution is the identification of geometric conditions for preserving tangent continuity ($G^1$). Avoiding high-energy regions alone does not explain how to resize shapes once their boundaries must be affected. Where a cut follows a regular contour tangentially, the gradient is perpendicular to the cut direction. Under appropriate geometric conditions, such contour-following cuts preserve tangent directions and avoid introducing new discontinuities. Figure~\ref{fig:CCC} illustrates successive continuous cutting and rejoining operations.

Although our algorithm selects the cut with the lowest accumulated energy, preliminary observations suggest that even random selection among the constructed calligraphic cuts can sometimes produce visually acceptable results. This observation motivates a distinction between the construction of geometrically meaningful candidate cuts and the energy-based selection among them; systematic evaluation of random selection remains necessary.

The third contribution is the recognition that cuts through appropriately aligned extrema can resize shapes while maintaining positional continuity ($G^0$). At a smooth extremum, such a cut may introduce a new corner and therefore need not preserve $G^1$ continuity. At an existing sharp extremum, however, a suitably positioned cut can preserve the existing tangent discontinuity and, for piecewise-linear boundaries, the angle between the incident segments. Similarly, a perpendicular cut through a horizontal straight boundary can shorten it without changing its direction. These properties explain why cutting through a pointed architectural feature can be preferable to eroding its surroundings, as illustrated in Figure~\ref{fig:teaser_detail}. Area-weighted color interpolation is an additional practical contribution that follows directly from our continuous-domain representation.

\subsection{Revisiting and Reimplementing Calligraphic Cutting}

To make the original algorithm more accessible, we first reconstructed it in Python and released the implementation through GitHub (\url{https://github.com/frankwings/CalligraphicCut}). We subsequently developed a standalone browser-based implementation that allows users to observe successive cuts, compare the results with seam carving, and interactively resize images in one direction without installing additional software.

% Insert the public URL of the browser-based implementation here once it is available.

During the development of the browser-based implementation, we investigated alternative cut-construction and cut-selection strategies, including explicit detection of extrema, weighted cutting types, geometric penalties, and additional contour analysis. Several of these strategies increased computational cost without improving geometric preservation on our architectural test example. Returning to the original algorithm, with its flexible composite trajectories and simple gradient-based energy, recovered the desirable visual behavior of the historical implementation. These observations suggest that the construction of admissible cuts can be more consequential than the sophistication of the energy function used to select them. We revisit this issue in our discussion of the computational experiments.

%%%%%%%%%%%%%%%%%%%%%%%%%%%%%%%%%%%%%%%%
%%%%%%%%%%%%%%%%%%%%%%%%%%%%%%%%%%%%%%%%
\section{Previous Work}\label{sec:previouswork}  %% sec 1

Because calligraphic cutting was originally introduced in 2012, we distinguish the literature that motivated our original research from subsequent developments. This historical distinction also helps explain why our approach deliberately relies on a simple energy function and concentrates instead on the geometry of the resizing operation.

\subsection{Image Retargeting through 2012}

By the time of our original research, content-aware image retargeting had become an active area of computer graphics \citep{Shamir2009}, with some techniques already incorporated into commercial image-editing software \citep{Ado2010}. The approaches developed during this period can broadly be divided into continuous deformation methods, discrete content-removal methods, and hybrid approaches.

\citet{Wang2008} introduced a content-aware warping approach that distributes scaling nonuniformly over the image. %The main advantage of warping techniques is fast computation of resizing in real time using GPU operations \citep{Wang2008}.
Other continuous deformation approaches formulate resizing as an optimization problem subject to target-domain constraints \citep{Karni2009,Chen2010}. Avoiding foldovers while preserving important structures can complicate the optimization, and the quality of the result depends on the choice of importance measures. \citet{Panozzo2012} addressed robust resizing through axis-aligned deformation and discussed limitations of automatic saliency estimation. A fundamental distinction is that a homeomorphic deformation preserves the topology of the image domain \citep{Firby1982}, whereas content removal can eliminate depicted structures or change their connectivity and proximity relationships.

\citet{Avidan2007} introduced seam carving, which progressively removes or inserts connected pixel paths to alter image dimensions. Improved seam carving \citep{Rubinstein2008} considers discontinuities introduced by seam removal through forward energy. Shift-map editing \citep{Pritch2009} provides another discrete approach, allowing image regions to be rearranged while encouraging local consistency. Seam carving supports gradual resizing but can introduce contour discontinuities; shift-map can preserve local structures yet discard substantial regions or produce abrupt changes between independently computed target sizes. Hybrid approaches combine complementary operations: \citet{Dong2009} combine seam carving with scaling, while \citet{Rubinstein2009} consider multiple resizing operators.

\paragraph{RetargetMe and perceptual evaluation.} \citet{Rubinstein2010} established a benchmark and conducted a comparative perceptual study of representative retargeting methods. The accompanying RetargetMe website \citep{RetargetMeWebsite} provides access to the benchmark and its historical comparison resources. Multi-operator retargeting performed favorably in the reported evaluations \citep{Rubinstein2010,Gutierrez2011}. The RetargetMe benchmark was also the basis of many comparisons in our original study. Its continued use in subsequent work, including Cycle-IR and PruneRepaint \citep{Tan2020CycleIR,Shen2024PruneRepaint}, makes these historical comparisons useful as a reference, although they do not constitute comparisons against all contemporary methods.

Our original work challenged the assumption that gradual removal of image content must necessarily introduce substantial geometric discontinuities. Rather than modifying only the energy used to choose discrete seams, we reformulated the cutting operation in a continuous domain. This formulation identifies geometric conditions under which cutting can preserve local contour properties, without requiring saliency maps or user-specified importance regions. These conditions do not guarantee that every cut or every extreme resizing operation is free of artifacts.

\subsection{Developments in Image Retargeting after 2012}

Research following our original work has continued along several directions, including geometric deformation, improved importance estimation, texture synthesis, deep learning, and generative image manipulation. A recent comprehensive survey by \citet{Fan2024RetargetingReview} provides a broader account of the literature; here we focus on developments particularly relevant to our approach.

\paragraph{Geometric methods and computational efficiency.} \citet{Dong2016Texture} distinguish textural from nontextural regions, using example-based synthesis for the former and multi-operator retargeting for the latter. \citet{Zhou2018Mobile} explicitly address the computational demands of retargeting on mobile devices through learned perceptual guidance. \citet{Lau2018Beltrami} formulate image retargeting through a Beltrami representation to control geometric deformation. Particularly relevant to our continuous-domain perspective is the recent work of \citet{Pei2026Bezier}, which represents seams using B\'ezier curves and employs a Mamba-based learning architecture. Both approaches recognize limitations of conventional discrete seam representations, but our formulation focuses on removing strips of constant horizontal width (for top-to-bottom cuts) with contour-following medial axes and analyzing the geometric consequences of joining their boundaries. A detailed mathematical comparison with the B\'ezier-based method remains an interesting direction for future work.

\paragraph{Learning-based and generative methods.} \citet{Cho2017DeepRetargeting} introduced weakly and self-supervised learning for content-aware retargeting. \citet{Tan2020CycleIR} used forward--reverse consistency and learned attention to guide resizing without explicit user annotations. \citet{Givkashi2024Fourier} developed a supervised approach using Fourier convolutions and training examples derived from original images. More recently, Object-IR combines self-supervised learning with mesh deformation and object-consistency constraints \citep{Liao2026ObjectIR}, illustrating the continuing relevance of geometric reasoning within learned retargeting frameworks.

Generative approaches extend the available operations beyond deformation and removal. InGAN learns the internal patch distribution of a single image to support retargeting and synthesis \citep{Shocher2019InGAN}. PruneRepaint combines selective content removal with generative repainting to restore visually plausible local structures \citep{Shen2024PruneRepaint}. Such approaches can be advantageous when synthesizing plausible content is acceptable. Our objective is different: calligraphic cutting removes and recombines existing image content, with area-weighted interpolation, rather than reconstructing depicted structures using a generative model. It requires neither training nor a pretrained network. These distinctions are design choices rather than evidence that one class of methods is universally superior.

\subsection{Practical Web Deployment and the Continuing Motivation}

A motivation for early retargeting research was the need to adapt images to displays of different sizes and aspect ratios. Despite substantial subsequent research, the standard mechanisms documented for responsive images on the Web still rely on scaling, cropping, or selecting alternative image assets. HTML's \texttt{srcset} and \texttt{picture} mechanisms support resolution selection and art direction, while CSS's \texttt{object-fit} controls how an existing image fits its display box \citep{MDNResponsiveImages,MDNObjectFit}. These mechanisms do not themselves define a geometry-aware cutting operation that automatically adapts the depicted content to the available display dimensions.

This does not imply that content-aware resizing is absent from practical applications. For example, Cloudinary documents seam-carving-based liquid rescaling as an image-delivery transformation \citep{CloudinaryLiquidRescaling}. Nevertheless, such specialized services differ from a native, general-purpose retargeting operation in a Web browser. The contrast between the extensive research literature and standard responsive-image mechanisms motivates renewed consideration of computational simplicity, predictable geometric behavior, and ease of deployment. We do not infer the prevalence of individual methods or the reasons for their adoption from browser documentation alone.

In this context, calligraphic cutting provides an alternative that can be implemented directly in a browser without a trained model or a server-side image-processing engine. Its distinguishing characteristic is the construction of flexible, geometrically motivated cutting trajectories, followed by selection using a simple gradient-based energy. The method could also serve as an operator within a hybrid retargeting system. In the following section, we present the theoretical framework underlying this approach.

\section{Theoretical Framework}\label{sec:theory}  %% sec 1

We formulate calligraphic cutting in a continuous image domain to distinguish the geometry of the resizing operation from its numerical implementation. Our main observation is that the retained portions of an image undergo translations rather than deformations. Consequently, the geometric consequences of cutting can be analyzed in terms of the removal of content and the conditions under which the remaining portions are rejoined. We first establish strict directional monotonicity, area invariance, and the inverse relationship between segment length and cutting thickness. We then derive geometric preservation conditions for non-intersecting, tangential, perpendicular, and oblique cuts, distinguishing changes in dimensions from changes in characteristic boundary geometry. Finally, we discuss the construction of composite cuts and their energy-based selection.

% Theorem and proof environments are declared in the main preamble (amsthm).
\subsection{Continuous-Domain Representation of Images}

Let $D=[0,X_M]\times[0,Y_M]$ be the rectangular image domain and let $F:D\longrightarrow[0,1]$ be a scalar image function. For color images, $F$ may represent an intensity function used to guide cutting, while the operation itself is applied to all color channels. We assume differentiability wherever gradients are used, rather than requiring differentiability at sharp image boundaries.
%Note that any discrete image can be converted to a function $F$ with bilinear or bicubic interpolation. We can also consider piecewise constant functions.

For a threshold $a\in[0,1]$, define the implicit region $S(F,a)=\{(x,y)\in D:F(x,y)<a\}$ and denote its boundary by $\partial S(F,a)$. At a regular interior level-set point, $F(x,y)=a$ and $\nabla F\neq 0$, the gradient is normal to the contour. We use $\partial S(F,a)$ in place of the original notation $\delta S(F,a)$ for the boundary.
%These images, which conceptually correspond to images such as cartoons and illustrations with sharp boundaries and large regions of constant colors, are useful to analyze the effect of image resizing operations.

For geometric analysis, we consider idealized two-color images whose regions are painted yellow and blue, as in our illustrations. The interiors of these regions have constant color and zero gradient, whereas their interfaces represent sharp transitions. The ideal two-color image is discontinuous at such an interface; its geometric boundary can nevertheless be analyzed independently of the image gradient. In the practical algorithm, gradients are estimated from sampled image data or a smoothed representation. Our objective is to identify conditions for preserving geometric properties of these boundaries, including positional, tangent, and curvature continuity ($G^0$, $G^1$, and $G^2$). These properties are distinct from subjective image quality.

\subsection{Calligraphic Cutting Operation}

%Similar to seam carving,
A top-to-bottom calligraphic cut is obtained by sweeping a horizontal segment of fixed length $\lambda$ along a continuous trajectory. For $0<\lambda<X_M$ and a continuous function $f:[0,Y_M]\longrightarrow[\lambda/2,X_M-\lambda/2]$, define
\begin{equation}\label{eq:cc_strip}
CC(f,\lambda)=\{(x,y)\in D:f(y)-\lambda/2\leq x<f(y)+\lambda/2\}.
\end{equation}
The curve $c(t)=(f(t),t)$ is called the medial axis of the cut. We use this term for the central trajectory of the swept strip, not necessarily the locus of centers of maximal inscribed disks in the conventional medial-axis transform. Wherever $f$ is differentiable with finite derivative, its tangent is $(f'(t),1)$ and cannot be horizontal. The vertical coordinate is strictly monotonic: the trajectory can move left and right but cannot reverse its vertical direction. Traversal in the opposite direction gives a strictly decreasing vertical coordinate. There is exactly one medial-axis point at each height. We allow arbitrarily steep graph segments in the continuous model, but not finite exactly horizontal segments. A continuous graph may have a horizontal tangent at an isolated point under a different parametrization; this is not a horizontal segment. The piecewise-linear implementation always advances by one row, even when it moves across almost the entire image width.

\begin{figure}[htbp]
    \centering
    \begin{subfigure}[t]{0.07\textwidth}
        \centering
        \includegraphics[width=1.0\textwidth]{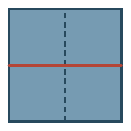}
        \caption{Vert. \\ $\Delta x=0$\\ $L=1$\\ $h=1$}
    \end{subfigure}\hfill
    \begin{subfigure}[t]{0.13\textwidth}
        \centering
        \includegraphics[width=1.0\textwidth]{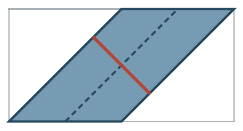}
        \caption{Diagonal\\ $\Delta x=1$\\ $L=\sqrt{2}$\\ $h=1/\sqrt{2}$}
    \end{subfigure}\hfill
    \begin{subfigure}[t]{0.30\textwidth}
        \centering
        \includegraphics[width=1.0\textwidth]{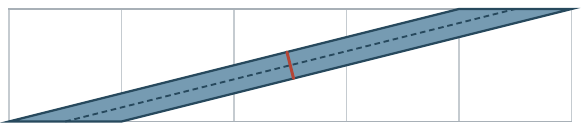}
        \caption{Oblique\\ $\Delta x=4$\\ $L=\sqrt{17}$\\ $h=1/\sqrt{17}$}
    \end{subfigure}\hfill
    \begin{subfigure}[t]{0.45\textwidth}
        \centering
        \includegraphics[width=1.0\textwidth]{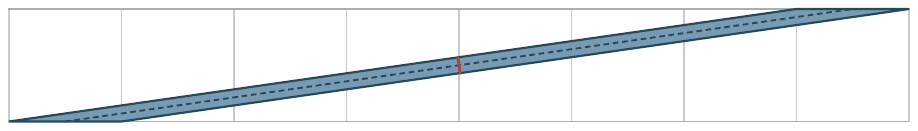}
        \caption{Nearly horizontal.\\ $\Delta x=7$\\ $L=\sqrt{50}$,\\ $h=1/\sqrt{50}$}
    \end{subfigure}
    \caption{Direction-dependent thickness of calligraphic cutting segments drawn at a common geometric scale. Each segment advances one pixel row ($\Delta y=1$) and sweeps a horizontal interval of unit length ($\lambda=1$). The dashed lines indicate the central cutting trajectories, and the red segments indicate their perpendicular thickness $h$. All four strips have the same area $A=Lh=1$. Conventional seam trajectories are restricted to $|\Delta x|\leq 1$, as in (a) and (b), whereas calligraphic cuts also permit the longer, thinner segments in (c) and (d).}
    \label{fig:cc_directional_thickness}
\end{figure}

\begin{theorem}[Area invariance]\label{thm:cc_area}
Every admissible top-to-bottom cut of horizontal width $\lambda$ removes area $\lambda Y_M$, independently of the medial-axis geometry.
\end{theorem}

\begin{proof}
Every horizontal cross-section of the strip has length $\lambda$. Integration gives
\begin{equation}\label{eq:cc_area}
|CC(f,\lambda)|=\int_0^{Y_M}\int_{f(y)-\lambda/2}^{f(y)+\lambda/2} dx\,dy=\lambda Y_M.
\qedhere
\end{equation}
\end{proof}

\begin{theorem}[Inverse relationship between segment length and perpendicular thickness]\label{thm:cc_thickness}
Let a linear medial-axis segment have displacement $(\Delta x,\Delta y)$, where $\Delta y>0$, and length $L=\sqrt{(\Delta x)^2+(\Delta y)^2}$. The perpendicular distance $h$ between the parallel longitudinal sides of its swept strip is
\begin{equation}\label{eq:cc_thickness}
h=\frac{\lambda\Delta y}{L}.
\end{equation}
\end{theorem}

\begin{proof}
Sweeping a horizontal interval of length $\lambda$ along the segment generates a parallelogram of area $\lambda\Delta y$. Taking the longitudinal side of length $L$ as its base gives the same area as $Lh$. Equating the two expressions proves the result.
\end{proof}

In the piecewise-linear representation used for sampled images, each segment starts at the bottom of a pixel row and ends at its top, possibly in a distant column. In pixel units, $\Delta y=1$. For a unit horizontal cutting width ($\lambda=1$), each segment removes exactly one square pixel of area, and its perpendicular thickness is exactly $h=1/L$. The removed area need not coincide with one original pixel. Figure~\ref{fig:cc_directional_thickness} illustrates this inverse relationship at a common geometric scale. For a conventional seam trajectory, $|\Delta x|\leq 1$, giving $1/\sqrt{2}\leq h\leq1$. For a calligraphic cut in an image of width $X_M$ pixels, the admissible centers can be separated by as much as $X_M-1$, giving a minimum thickness of $1/\sqrt{1+(X_M-1)^2}$ for an individual unit-row segment. Thus a segment traversing almost the full image width has thickness approximately $1/X_M$. The so-called horizontal chains in our discrete algorithm represent lateral connections used to construct such nearly horizontal segments, not exactly horizontal portions of the removed strip. They preserve strict vertical monotonicity.

At a differentiable point of a general trajectory the corresponding local projected nib width is $\lambda/\sqrt{1+f'(y)^2}$. For curved trajectories this is a local projection, not necessarily the exact shortest distance between the finite-width curved strip boundaries. In the horizontal limit the projected width tends to zero. This direction-dependent thickness, together with constant horizontal width and constant removed area, is the geometric reason for the calligraphic analogy.

Removing the strip leaves portions on its left and right. Define the rejoining map on the retained domain by
\begin{equation}\label{eq:cc_rejoin}
T_{f,\lambda}(x,y)=\begin{cases}
(x,y),&x<f(y)-\lambda/2,\\
(x-\lambda,y),&x\geq f(y)+\lambda/2.
\end{cases}
\end{equation}
The resulting image occupies $D'=[0,X_M-\lambda]\times[0,Y_M]$. In particular, the two limiting strip boundaries are brought to the same joining curve $j(y)=(f(y)-\lambda/2,y)$. This removes the geometric gap between the image portions but does not guarantee agreement of their colors or contours. Figure~\ref{fig:CCC} illustrates successive applications of the operation. Left-to-right calligraphic cuts are obtained by exchanging $x$ and $y$; throughout the following analysis we use the top-to-bottom case.

\begin{proposition}[Inclusion of conventional seams]\label{prop:cc_seams}
For a unit-width cut and a piecewise-linear representation at successive unit-spaced rows, every conventional top-to-bottom seam is an admissible calligraphic trajectory. The converse is false for images sufficiently wide to permit a displacement greater than one pixel between successive rows.
\end{proposition}

\begin{proof}
A conventional seam has one pixel center $x_i$ in each row, with $|x_{i+1}-x_i|\leq 1$. Linear interpolation produces a continuous function $f$ satisfying the domain bounds and $|f'|\leq 1$ on each open interpolation interval. Equation~\eqref{eq:cc_strip} imposes no such slope bound. Thus any admissible piecewise-linear trajectory containing a segment with $|f'|>1$ cannot represent a conventional seam.
\end{proof}

The inclusion concerns the continuous trajectories associated with seams, not the exact equality of their raster removal or interpolation rules. For the same energy functional $E$ defined on both trajectory families, the inclusion $\mathcal{S}\subseteq\mathcal{C}$ implies
\begin{equation}\label{eq:cc_energy_inclusion}
\inf_{c\in\mathcal{C}} E(c)\leq\inf_{s\in\mathcal{S}} E(s).
\end{equation}
This is a statement about the admissible search space, not a guarantee that our practical algorithm finds its global minimum. Figure~\ref{fig:comparison00} illustrates an instance in which additional horizontal mobility gives access to low-energy regions unavailable to conventional seams.

\subsection{Fundamental Geometric Properties}

\begin{theorem}[Piecewise Euclidean invariance]\label{thm:cc_isometry}
Any retained feature entirely on one side of a calligraphic cut is preserved up to a translation. In particular, distances, angles, arc lengths, straightness, and all existing differential geometric properties of such a feature are unchanged.
\end{theorem}

\begin{proof}
On each retained side, Equation~\eqref{eq:cc_rejoin} has the form $T(p)=p+v$, where $v$ is a constant vector. Hence $T(p)-T(q)=p-q$ for any two points on that side. For a parametrized curve $p(t)$, $(T\circ p)^{(k)}(t)=p^{(k)}(t)$ for every existing derivative of order $k\geq 1$. Translation is a Euclidean isometry and preserves the asserted properties.
\end{proof}

The theorem establishes that deformation of retained content is not intrinsic to the cutting operation. Changes in global shape geometry can instead arise from removal, relative translations of different portions, and the creation of new joins.

\begin{theorem}[Geometric continuity at a join]\label{thm:cc_join}
Let two regular, sufficiently smooth retained planar boundary arcs have endpoints $p_L$ and $p_R$ on the left and right strip boundaries, respectively. Assume that these arcs are intended to form a single boundary after rejoining and that their orientations are consistent with traversal of that boundary. The join is $G^0$ if and only if the endpoints coincide after translation; it is $G^1$ if and only if it is $G^0$ and the oriented unit tangents agree; and it is $G^2$ if and only if it is $G^1$ and the signed curvatures agree.
\end{theorem}

\begin{proof}
Write $p_L=(f(y_L)-\lambda/2,y_L)$ and $p_R=(f(y_R)+\lambda/2,y_R)$. Taking the limiting value of the left translation at its boundary, their images are $j(y_L)$ and $j(y_R)$. Since the second coordinate of $j(y)$ is $y$, these images coincide precisely when $y_L=y_R$. By Theorem~\ref{thm:cc_isometry} the oriented unit tangents and signed curvatures of the retained arcs are unchanged. Using the geometric continuity conditions for regular planar curves \citep{Bartels1987}, tangent agreement and then curvature agreement establish the stated equivalences.
\end{proof}

These conditions characterize an individual join. They do not guarantee that all contours in a complex image meet correctly or that the reconstructed boundary remains globally simple. In particular, even a geometrically valid join may be photometrically inconsistent.

\subsection{Preserving Geometric Structures}\label{sec:shapes}

We classify cuts locally according to their interaction with shape boundaries: Type-1 cuts avoid the boundary, Type-2 cuts follow it tangentially, Type-3 cuts cross it perpendicularly or pass through aligned extrema, and Type-4 cuts produce unmatched crossings, typically through oblique interactions. Perpendicularity refers to the boundary tangent at a smooth extremum or horizontal straight portion; at a corner there is no unique tangent. The exact finite-width test is the endpoint alignment condition of Theorem~\ref{thm:cc_join}, not the angle of incidence alone. The four types in our original formulation can now be interpreted using the invariance and joining conditions above. A single complete cut may contain segments of several types.

\paragraph{Type-1: Non-intersecting cuts.} The most desirable cuts in the original formulation pass through homogeneous regions without touching the boundaries of depicted shapes (Figure~\ref{fig:CCC}).

\begin{corollary}[Preservation of unaffected shapes]\label{cor:cc_unaffected}
A connected shape lying entirely outside the closed removed strip is preserved up to a translation. Consequently its area, internal distances, topology, and existing boundary continuities are unchanged.
\end{corollary}

\begin{proof}
The continuous function $x-f(y)$ cannot change from a value less than $-\lambda/2$ to one greater than $\lambda/2$ on a connected shape without taking an intermediate value. Therefore the shape lies entirely on one retained side. Theorem~\ref{thm:cc_isometry} applies to the whole shape.
\end{proof}

Type-1 cuts can change the relative positions of separate shapes without changing their individual geometry. The larger trajectory family makes more homogeneous corridors accessible (Figure~\ref{fig:comparison00}), but does not guarantee access to every low-energy region: a corridor must still be compatible with a top-to-bottom trajectory of sufficient width. When such corridors are exhausted, we consider other cutting types.

\begin{figure}[htbp!]
\centering
\begin{subfigure}[b]{0.31\textwidth}
\centering
\includegraphics[width=\linewidth]{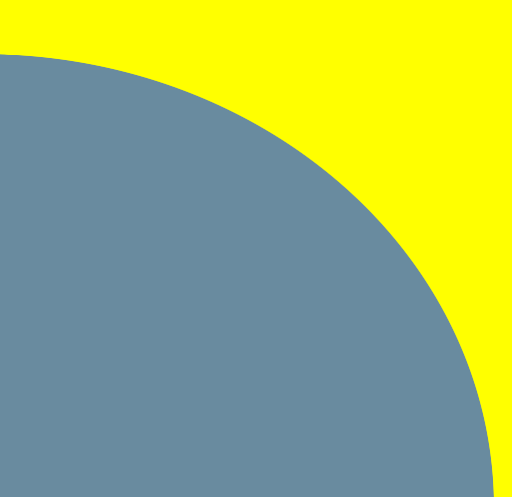}
\caption{Curved: original}
\end{subfigure}
\hfill
\begin{subfigure}[b]{0.31\textwidth}
\centering
\includegraphics[width=\linewidth]{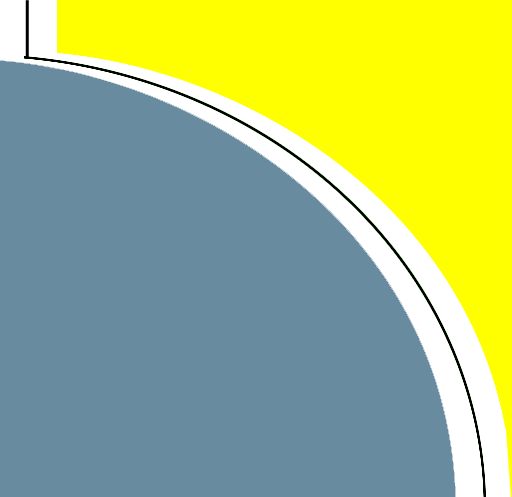}
\caption{Curved: cut}
\end{subfigure}
\hfill
\begin{subfigure}[b]{0.31\textwidth}
\centering
\includegraphics[width=\linewidth]{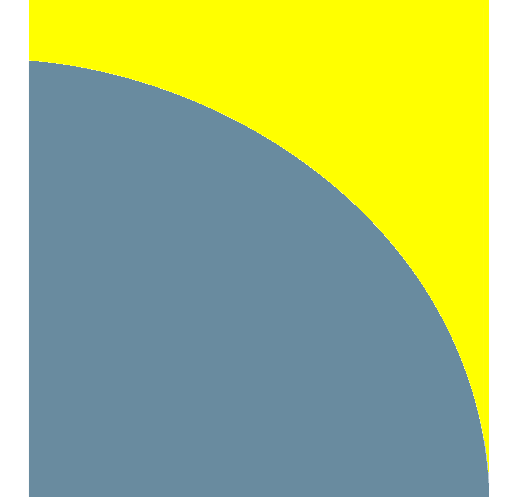}
\caption{Curved: result}
\end{subfigure}
\par\smallskip
\begin{subfigure}[b]{0.31\textwidth}
\centering
\includegraphics[width=\linewidth]{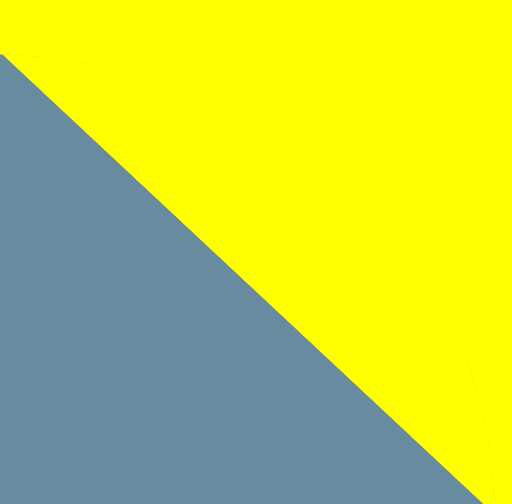}
\caption{Straight: original}
\end{subfigure}
\hfill
\begin{subfigure}[b]{0.31\textwidth}
\centering
\includegraphics[width=\linewidth]{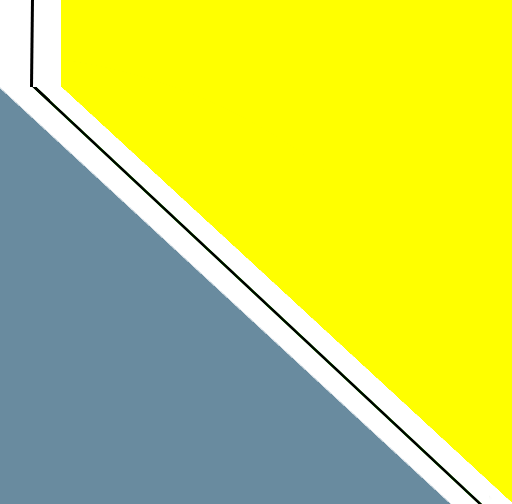}
\caption{Straight: cut}
\end{subfigure}
\hfill
\begin{subfigure}[b]{0.31\textwidth}
\centering
\includegraphics[width=\linewidth]{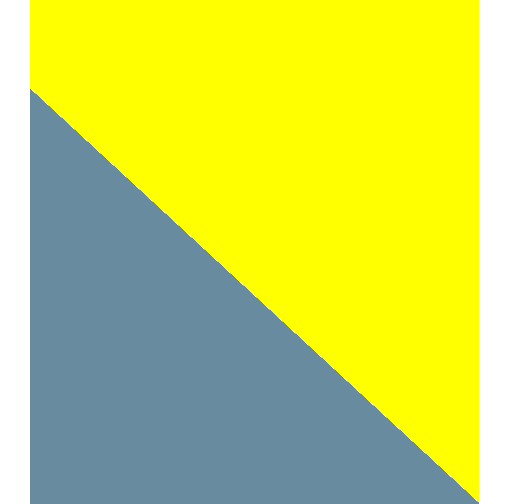}
\caption{Straight: result}
\end{subfigure}
\caption{Type-2 calligraphic cuts follow a shape boundary. Ideally, the reconstructed contour is a translated copy of the original contour, preserving its tangent directions and curvature. The dimensions and global geometry of the complete shape may nevertheless change.}
\label{fig:erosion}
\end{figure}

\paragraph{Type-2: Tangential cuts.} These cuts follow a regular interface and remove a strip around it, as illustrated in Figure~\ref{fig:erosion}. The ideal case admits an exact characterization.

\begin{theorem}[Differential invariance of a contour-following cut]\label{thm:cc_tangential}
Suppose an isolated two-color interface on an interval $I$ is the graph $p(t)=(f(t),t)$, with different constant colors on its two sides throughout the cut neighborhood. If a calligraphic cut follows this interface exactly and no other interface intervenes within the removed strip, the reconstructed interface on $I$ is a translated copy of $p$. All its existing parametric derivatives and intrinsic differential geometric properties are preserved.
\end{theorem}

\begin{proof}
The left retained color extends to the limiting boundary $p_-(t)=(f(t)-\lambda/2,t)$ and the right retained color starts at $p_+(t)=(f(t)+\lambda/2,t)$. Rejoining sends both limiting boundaries to $q(t)=(f(t)-\lambda/2,t)$. Since the colors differ, this curve is the reconstructed interface. As $q(t)=p(t)+(-\lambda/2,0)$, all positive-order derivatives agree with those of $p$. In particular, $q'(t)=p'(t)=(f'(t),1)$ and $q''(t)=p''(t)=(f''(t),0)$ wherever these derivatives exist. The signed curvature for increasing $t$ is $-f''(t)/(1+f'(t)^2)^{3/2}$, which is unchanged. Thus existing $C^k$ and $G^k$ regularity is preserved wherever defined on the reconstructed segment.
\end{proof}

\paragraph{Curvature, sidedness, and tangential cutting.} To distinguish convex and concave portions, orient each boundary with the selected region on its left and use signed curvature $\kappa=\det(p',p'')/\|p'\|^3$. A positive sign denotes local bending toward the selected region and a negative sign denotes bending toward its complement. Reversing the selected region reverses the sign; the two colors in our examples have opposite sidedness along their common interface. Thus concavity is a useful way to reason about which side of a contour can supply removable material, but curvature sign alone cannot establish preservation for a finite strip.

A tangential cut can be non-destructive to the selected shape when the removed strip lies on its exterior and the shape remains on one retained side (Corollary~\ref{cor:cc_unaffected}). In particular, a concave portion may provide an opportunity to remove material from the complementary region rather than erode the selected shape. The sufficient condition is actual exterior clearance of the full strip, including its transitions to adjacent cut segments. If the strip follows the boundary itself and removes material from the selected region, Theorem~\ref{thm:cc_tangential} instead guarantees preservation of the reconstructed local contour under its isolation assumptions. The selected region can lose area or change dimensions even though its contour retains the same tangent and curvature. These two meanings of non-destructive cutting should not be conflated. Neither positive nor negative curvature alone determines the success of a tangential cut; the chosen side, finite width, and global geometry are also relevant.

The center of an osculating circle moves under translation, but its radius and curvature do not change. This distinction corrects the curvature interpretation in our original manuscript. The complete shape may nevertheless become narrower, lose symmetry, or acquire new junctions between translated segments. Figure~\ref{fig:erosion} illustrates how local geometric preservation can coexist with a change in overall proportions. For an approximate contour-following cut or a cut that transitions to another type, exact differential invariance of the reconstructed interface is not guaranteed. Moreover, a regular contour with horizontal tangent cannot locally be represented by a differentiable graph $(f(t),t)$ with finite $f'(t)$. Such locations motivate Type-3 cuts.

\paragraph{Type-3: Perpendicular cuts and cuts through extrema.} In a top-to-bottom cut, we consider extrema with respect to the vertical coordinate, including smooth extrema and existing sharp corners. Horizontal straight boundaries are treated separately within this same type. At a smooth horizontal boundary a vertical cutting direction is perpendicular to the boundary tangent. At an existing sharp extremum, we use an aligned transverse cut as the corresponding generalization, since the tangent is not uniquely defined. In each case the key requirement is that the retained endpoints have the same vertical coordinate, as established by Theorem~\ref{thm:cc_join}. Two geometrically favorable cases are a straight boundary ($\kappa=0$ throughout the removed portion) and an existing piecewise-linear corner. A corner is sometimes described informally as having infinite curvature; classical pointwise curvature is undefined there, and its turning angle is the appropriate geometric quantity. A smooth extremum of finite nonzero curvature generally behaves differently.

\begin{theorem}[Preservation of horizontal straightness]\label{thm:cc_straightness}
If a horizontal boundary segment contains the entire removed interval at its height, with nonempty retained portions on both sides, rejoining shortens the segment by $\lambda$ without changing its direction or zero curvature.
\end{theorem}

\begin{proof}
Write the segment as $(x,y_0)$ for $a\leq x\leq b$, where $a<f(y_0)-\lambda/2<f(y_0)+\lambda/2<b$. The retained left interval is unchanged, while the right interval is translated by $(-\lambda,0)$. The intervals meet at $j(y_0)$ and form the segment from $(a,y_0)$ to $(b-\lambda,y_0)$. Its length is $b-a-\lambda$ and its direction and curvature remain horizontal and zero, respectively.
\end{proof}

\begin{theorem}[Preservation of an existing piecewise-linear extremum]\label{thm:cc_corner}
Suppose a sharp vertical extremum consists locally of two nonparallel straight segments, one retained on each side of a cut. If the removed neighborhood leaves endpoints at the same height and no additional boundary intervenes, the reconstructed corner preserves the original incident directions and included angle.
\end{theorem}

\begin{proof}
By Theorem~\ref{thm:cc_join} the retained endpoints coincide after translation. By Theorem~\ref{thm:cc_isometry} the two incident directions $u$ and $v$, taken outward from the corner, are unchanged. Their included angle $\arccos((u\cdot v)/(\|u\|\|v\|))$ is therefore unchanged. Because the directions are nonparallel and the original corner was a vertical extremum, the reconstructed corner remains a sharp vertical extremum.
\end{proof}

A useful constructive example is a pointed arch with its apex at $(x_0,y_0)$ and straight incident sides $x_L(y)=x_0-a(y_0-y)$ and $x_R(y)=x_0+b(y_0-y)$, where $a,b>0$ and the sides extend sufficiently far below the apex. At $y_*=y_0-\lambda/(a+b)$ their horizontal separation is exactly $\lambda$. A vertical cut centered at $f=(x_L(y_*)+x_R(y_*))/2$ removes the apex and joins the retained sides at height $y_*$. The apex is lowered by $\lambda/(a+b)$, while both slopes and the included angle remain unchanged. A reflected construction applies to a minimum. This explains how the dimensions of a pointed feature can change without altering its characteristic angles; it does not require that every cut through an apex be successful.

\begin{proposition}[Corner formation at smooth extrema]\label{prop:cc_smooth_corner}
A cut through a smooth extremum can preserve positional continuity while introducing a corner if the retained endpoints align but their consistently oriented unit tangents differ.
\end{proposition}

\begin{proof}
The first condition establishes $G^0$ by Theorem~\ref{thm:cc_join}. The second violates its necessary condition for $G^1$. Thus the join is continuous but has a tangent discontinuity. Classical curvature is not defined at that corner.
\end{proof}

\begin{proposition}[Curvature and angular damage at smooth extrema]\label{prop:cc_angular_damage}
Consider an isolated smooth symmetric extremum $y=g(x)$ near $x=0$, with $g'(0)=0$, and a centered vertical strip of width $\lambda$ small enough that its two intersections belong to this local graph. If $g$ is twice continuously differentiable and $g(-\lambda/2)=g(\lambda/2)$, the join is positionally continuous and the magnitude of its tangent jump satisfies
\begin{equation}\label{eq:cc_angular_damage}
\Delta\theta=\left|\arctan g'(\lambda/2)-\arctan g'(-\lambda/2)\right|=\lambda|\kappa(0)|+o(\lambda).
\end{equation}
\end{proposition}

\begin{proof}
The endpoint heights agree by assumption, and translations preserve their tangent slopes. With increasing-$x$ orientation, $\kappa(0)=g''(0)$ because $g'(0)=0$. Taylor expansion gives $g'(\pm\lambda/2)=\pm(\lambda/2)g''(0)+o(\lambda)$; using $\arctan z=z+o(z)$ proves the result.
\end{proof}

If the removed arc has strictly signed nonzero curvature, its tangent rotates monotonically and the resulting join has a nonzero tangent jump (for a sufficiently small local graph). More generally the signed jump equals the integral of signed curvature along the removed arc, modulo the choice of angle branch. A zero-curvature point alone is not sufficient for exact preservation over a finite interval; Theorem~\ref{thm:cc_straightness} assumes zero curvature throughout that interval. Likewise, finite nonzero curvature does not by itself imply damage for arbitrary nonsymmetric or nonlocal cuts: endpoint tangents can agree if turning cancels. Proposition~\ref{prop:cc_angular_damage} quantifies the usual damage at a smooth curved extremum, whereas Theorem~\ref{thm:cc_corner} concerns preservation of an already existing corner, not creation of a new one.

\begin{figure}[htbp!]
\centering
\begin{subfigure}[b]{0.31\textwidth}
\centering
\includegraphics[width=\linewidth,height=1.10in,keepaspectratio]{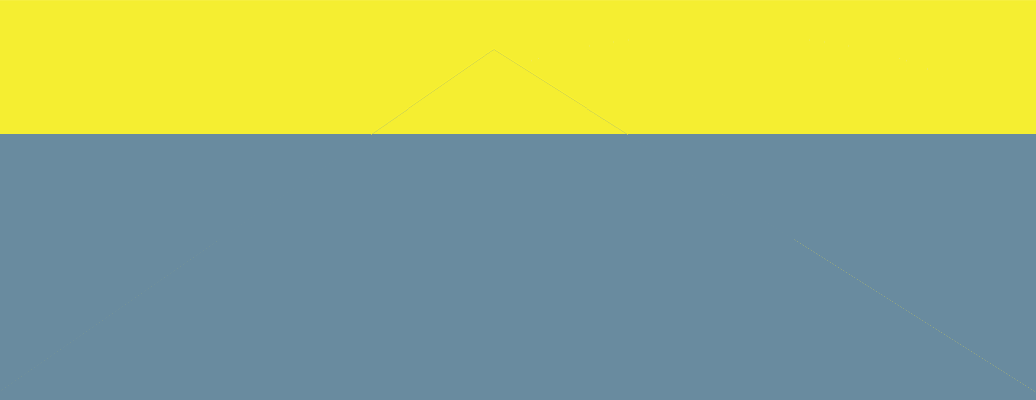}
\caption{Horizontal: original}
\end{subfigure}
\hfill
\begin{subfigure}[b]{0.31\textwidth}
\centering
\includegraphics[width=\linewidth,height=1.10in,keepaspectratio]{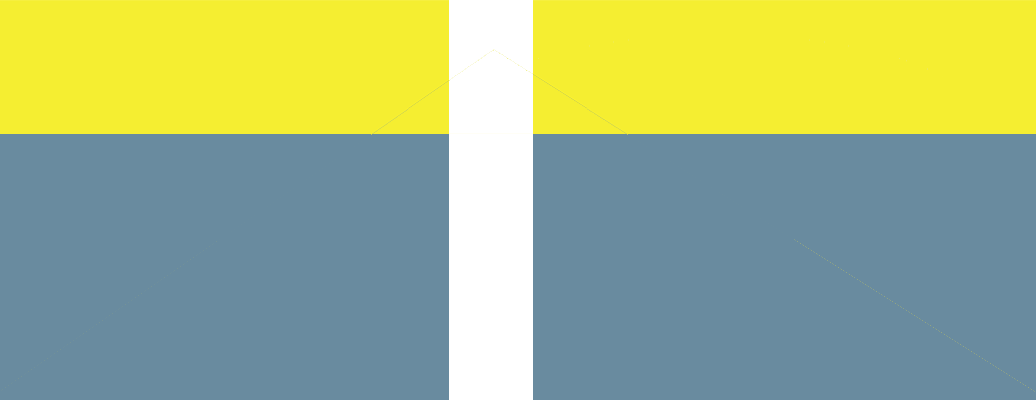}
\caption{Horizontal: cut}
\end{subfigure}
\hfill
\begin{subfigure}[b]{0.31\textwidth}
\centering
\includegraphics[width=\linewidth,height=1.10in,keepaspectratio]{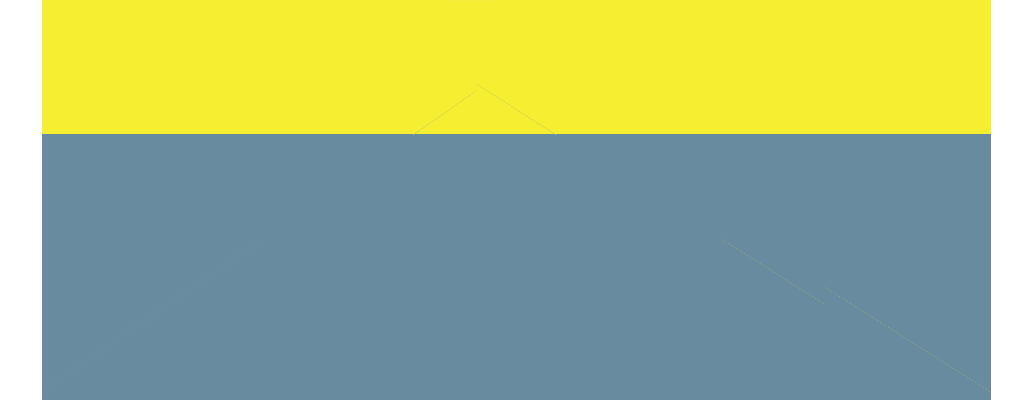}
\caption{Horizontal: result}
\end{subfigure}
\par\smallskip
\begin{subfigure}[b]{0.31\textwidth}
\centering
\includegraphics[width=\linewidth,height=1.10in,keepaspectratio]{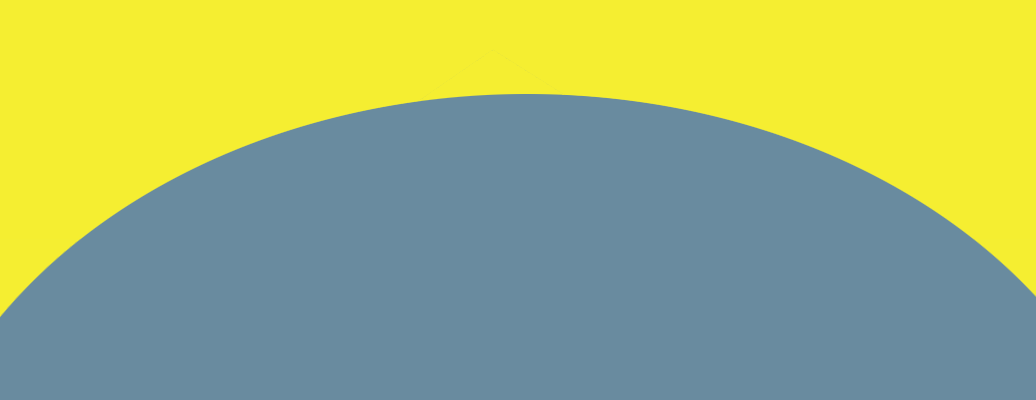}
\caption{Maximum: original}
\end{subfigure}
\hfill
\begin{subfigure}[b]{0.31\textwidth}
\centering
\includegraphics[width=\linewidth,height=1.10in,keepaspectratio]{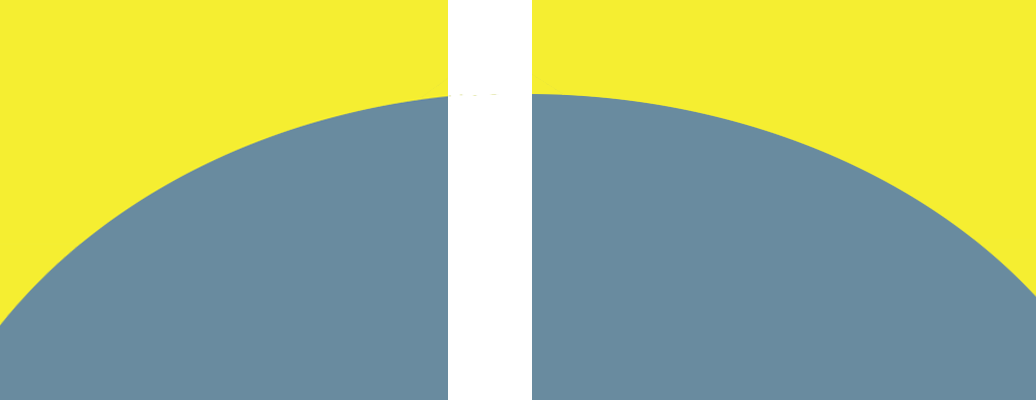}
\caption{Maximum: cut}
\end{subfigure}
\hfill
\begin{subfigure}[b]{0.31\textwidth}
\centering
\includegraphics[width=\linewidth,height=1.10in,keepaspectratio]{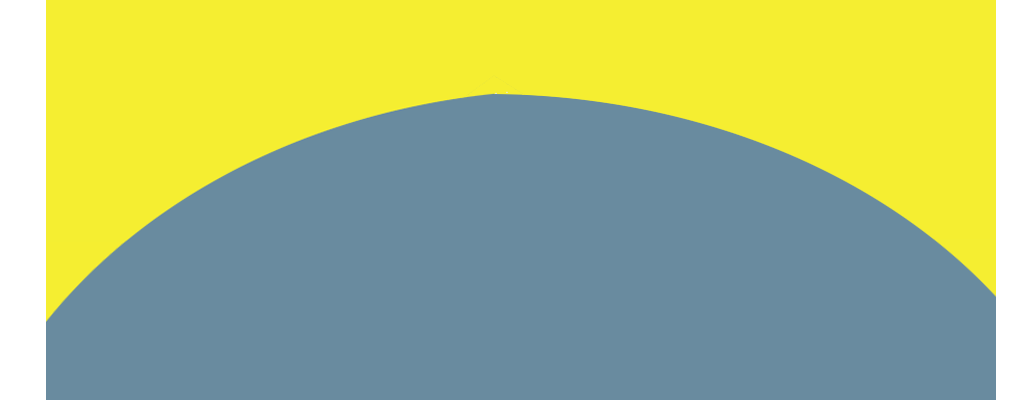}
\caption{Maximum: result}
\end{subfigure}
\par\smallskip
\begin{subfigure}[b]{0.31\textwidth}
\centering
\includegraphics[width=\linewidth,height=1.10in,keepaspectratio]{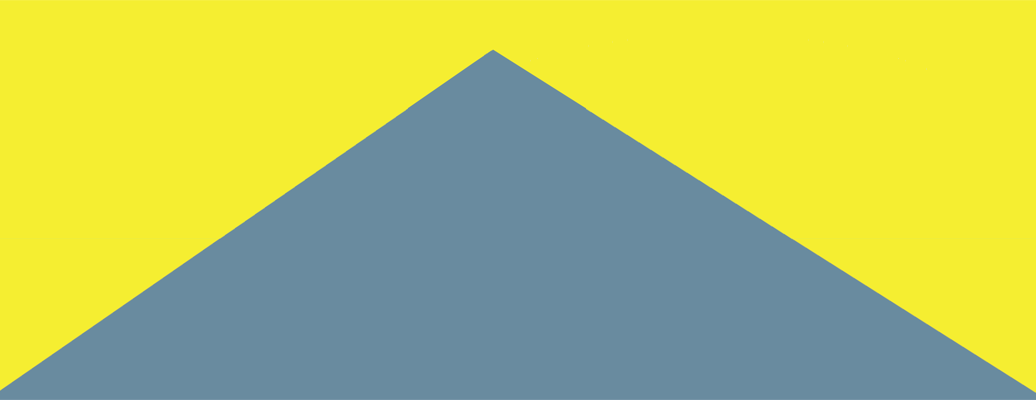}
\caption{High curvature: original}
\end{subfigure}
\hfill
\begin{subfigure}[b]{0.31\textwidth}
\centering
\includegraphics[width=\linewidth,height=1.10in,keepaspectratio]{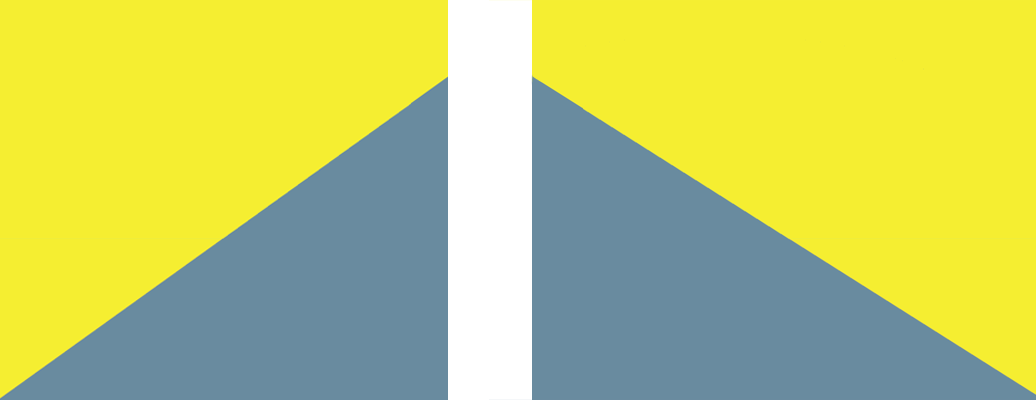}
\caption{High curvature: cut}
\end{subfigure}
\hfill
\begin{subfigure}[b]{0.31\textwidth}
\centering
\includegraphics[width=\linewidth,height=1.10in,keepaspectratio]{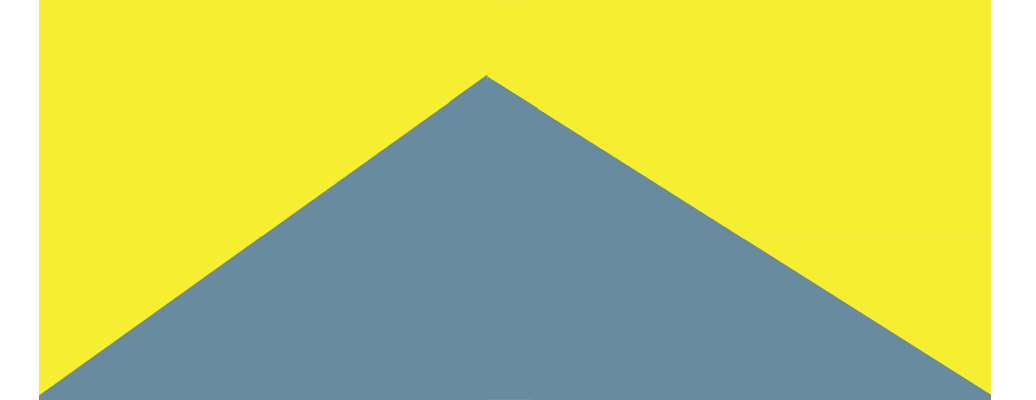}
\caption{High curvature: result}
\end{subfigure}
\caption{Type-3 calligraphic cuts through horizontal boundaries and extrema. When the retained endpoints align after rejoining, horizontal boundaries remain straight and extrema can move without introducing positional discontinuities. A smooth extremum may become a corner; an existing piecewise-linear corner can retain its angle.}
\label{fig:totalenergy1}
\end{figure}

Figure~\ref{fig:totalenergy1} illustrates these possibilities. Type-3 cutting can shorten a horizontal boundary, move an existing sharp extremum, or transform a smooth extremum into a corner. The last case is a geometric limitation, not a general preservation result. These distinctions also explain why the method may be particularly suitable for pointed architectural features, while a circular object may lose its characteristic overall geometry under substantial resizing.

\begin{figure}[htbp!]
\centering
\begin{subfigure}[b]{0.31\textwidth}
\centering
\includegraphics[width=\linewidth]{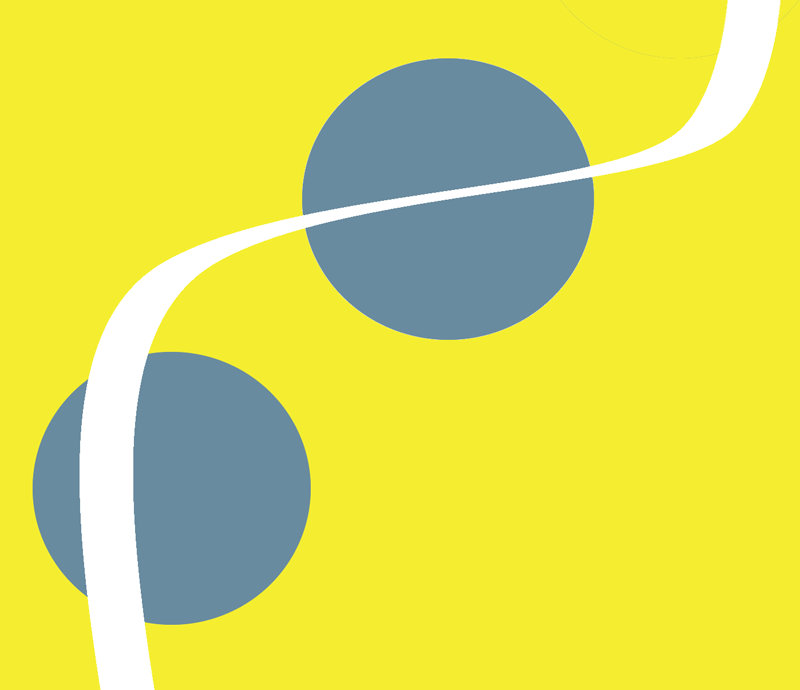}
\caption{Original}
\end{subfigure}
\hfill
\begin{subfigure}[b]{0.31\textwidth}
\centering
\includegraphics[width=\linewidth]{images/CCC_1}
\caption{Cut location}
\end{subfigure}
\hfill
\begin{subfigure}[b]{0.31\textwidth}
\centering
\includegraphics[width=\linewidth]{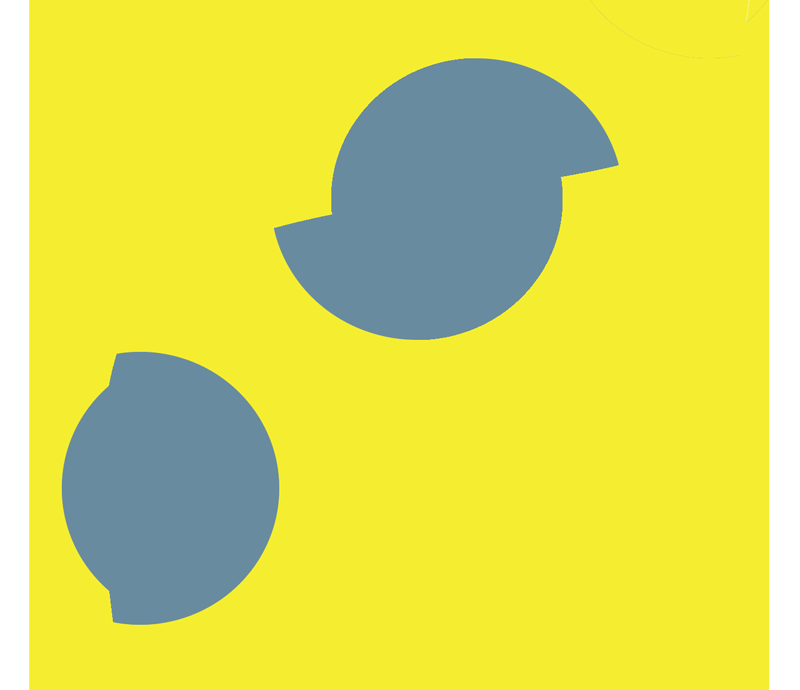}
\caption{Result}
\end{subfigure}
\caption{Type-4 cuts can introduce positional mismatches between retained boundary segments, producing visible steps or sliding artifacts along the joining curve.}
\label{fig:totalenergy2}
\end{figure}

\paragraph{Type-4: Oblique cuts and unmatched boundary crossings.} We use this category for transverse boundary crossings that do not satisfy the intended alignment conditions. Such cuts can introduce visible discontinuities, as shown in Figure~\ref{fig:totalenergy2}.

\begin{corollary}[Positional mismatch]\label{cor:cc_mismatch}
If two intended matching boundary endpoints occur at different vertical coordinates $y_L\neq y_R$, the rejoining transformation cannot make them coincide.
\end{corollary}

\begin{proof}
Their translated endpoints are $j(y_L)$ and $j(y_R)$, whose vertical coordinates differ. Their separation is $\sqrt{(f(y_L)-f(y_R))^2+(y_L-y_R)^2}>0$.
\end{proof}

For example, for a vertical strip crossing a straight line $y=mx+b$, the vertical mismatch is $\lambda|m|$. It vanishes for a horizontal boundary and is nonzero for an oblique crossing with $m\neq0$. For a general curved strip the local angle alone does not determine the finite-width mismatch, so the endpoint test remains decisive. The mismatch may appear as a step or a sliding artifact along the joining curve. For a steep graph in the sense $|f'|>1$, a small vertical mismatch can also produce a substantial horizontal mismatch. For conventional seam trajectories, the slope bound limits this horizontal component but does not eliminate positional mismatches. These artifacts are related to the discontinuities discussed in the original seam carving paper \citep{Avidan2007}. In a two-color image, the joining curve may itself become part of a new boundary between the unmatched endpoints; the term positional discontinuity here refers to the failure of the intended original contour portions to meet, not necessarily to a literal gap in the raster image.
%{\em Remark:} The discussion of the four types of cuts illustrates the basic strategy to develop resizing operations that cause minimum harm to images: {\bf (1) } the resizing operation must always avoid type-4 cuts; {\bf (2) } type-3 cuts must not be used if there are any type-2 or type-1 cuts possible; and {\bf (3) } type-1 cuts must always be preferred to type-2 cuts.

The classification motivates preference for non-intersecting cuts and geometrically non-destructive tangential or perpendicular cuts, followed by cuts that introduce limited changes in boundary geometry. In particular, an aligned cut through an existing straight-edged corner need not be less desirable than a tangential cut that erodes a shape. Smooth-extremum cuts can introduce new corners, and unmatched oblique crossings can introduce positional mismatches. We use geometric destruction here to mean loss of specified characteristic geometric properties, not every reduction of area or length. It does not establish a universal perceptual ordering. The geometric results above are exact for ideal continuous interfaces and do not imply exact preservation after rasterization.

\subsection{Composite Calligraphic Cuts}

Most images require trajectories that traverse several kinds of regions. We therefore construct composite calligraphic cuts whose segments are guided by local image gradients. Let $g=\nabla F=(F_x,F_y)$, let $\xi_1>0$ be a gradient magnitude threshold, and let $0<\xi_2<1$ be a directional reliability threshold. The following three regions provide a local classification for trajectory construction.

\paragraph{Region-1: Weak gradients.} If $\|g\|\leq\xi_1$, gradient directions are unreliable. A trajectory may move freely within the admissible domain in search of a low-energy corridor. In a genuinely homogeneous strip this corresponds to Type-1 cutting; a weak gradient at the medial axis alone does not prove that the entire strip is homogeneous.

\paragraph{Region-2: Reliable contour directions.} If $\|g\|>\xi_1$ and $|F_x|/\|g\|>\xi_2$, the contour direction can be expressed as a graph over the vertical coordinate. We seek a trajectory satisfying
\begin{equation}\label{eq:cc_tangent_ode}
\frac{df}{dt}=-\frac{F_y(f(t),t)}{F_x(f(t),t)}.
\end{equation}
Indeed, $(f'(t),1)\cdot\nabla F=0$, so the chain rule gives $dF(f(t),t)/dt=0$. Thus, on a differentiable solution interval, the trajectory follows a level set. This is the local basis for Type-2 cutting.

\paragraph{Region-3: Nearly horizontal or unreliable contour directions.} If $\|g\|>\xi_1$ and $|F_x|/\|g\|\leq\xi_2$, the graph-based tangent estimate is ill-conditioned or undefined. A vertical link, corresponding locally to $f'(t)=0$, is one possible continuation. Consecutive unreliable points can also be treated collectively through horizontal chains in the discrete construction described later. These chains permit a link across many columns while advancing to the next row, and the resulting long, thin parallelogram obeys Equation~\eqref{eq:cc_thickness}. These choices can yield Type-3 cuts at suitable horizontal boundaries or extrema, but the local gradient test alone does not guarantee endpoint alignment or rule out Type-4 crossings.

These three regions partition the points at which the gradient is defined. They provide a practical construction principle, not a proof that a globally admissible trajectory composed only of geometrically valid Type-1, Type-2, and Type-3 segments exists for every image. A conceptual construction starts at one image boundary, follows the appropriate local direction, and changes its continuation rule as the trajectory enters another region, until it reaches the opposite boundary. In practice, multiple candidates, domain constraints, unreliable directions, and merging of trajectories must be handled explicitly. The discrete construction in the following section addresses these issues.

\subsection{Metrics For Selecting Better Cuts}

The geometry of admissible cuts and their energy-based selection are two distinct components of the approach. To favor homogeneous strips, our original formulation considers the gradient-based energy
\begin{equation}\label{eq:cc_energy1}
E_1(f,\lambda)=\int_{CC(f,\lambda)}\|\nabla F\|\,dx\,dy.
\end{equation}
This expression assumes an integrable gradient, for example for a smoothed image representation; for ideal sharp interfaces a corresponding edge-sensitive formulation would be needed. Its motivation is similar to the gradient-based energy used in original seam carving \citep{Avidan2007}. We intentionally use a simple gradient-based criterion to investigate the effect of changing the family of cutting trajectories. The practical algorithm uses a discrete accumulated cost, including a maximum-gradient rule for horizontal chains, rather than exact numerical integration of Equation~\eqref{eq:cc_energy1}.
%In fact, it does not thoroughly consider the damage caused by type-3 cuts. The problem is that type-3 cuts are usually short pieces, and their effect on $E_1(f,\lambda)$ is not significant. $G^2$ discontinuities resulting from type-3 cuts can be visually significant.

The energy favors cuts through low-gradient regions but does not directly measure geometric damage at joins or enforce the theoretical conditions established above. For instance, a short transverse crossing of a strong edge can receive a lower accumulated cost than a long contour-following cut. Such a crossing can be advantageous at a suitably aligned sharp extremum but detrimental elsewhere. In particular, the preservation of the local geometry of retained arcs does not guarantee preservation of global shape proportions or symmetry. A rounded arch may acquire a pointed appearance and still be recognizable as an architectural feature, whereas a circular object such as a basketball may lose its characteristic appearance. Such outcomes illustrate the distinction between geometric invariance and application-dependent perceptual quality.

Other selection criteria could incorporate saliency, importance maps, or user-specified regions, as in the warping approaches discussed in Section~\ref{sec:previouswork} \citep{Wang2008}. A continuous-domain counterpart of boundary mismatch criteria used in improved seam carving and shift-map \citep{Pritch2009} is
\begin{equation}\label{eq:cc_energy2}
E_2(f,\lambda)=\int_0^{Y_M}\left(F(f(t)+\lambda/2,t)-F(f(t)-\lambda/2,t)\right)^2\,dt.
\end{equation}
This criterion measures photometric disagreement across the proposed join (using appropriate one-sided traces for discontinuous images). It can help detect undesirable joins, although it does not by itself determine geometric continuity and may penalize a valid contour-following cut that deliberately retains a contrast boundary. Related criteria could measure disagreement in local derivatives or contour directions. Our original implementation deliberately avoids these additional penalties to emphasize the role of trajectory construction. The subsequent reconstruction experiments revisit this design decision.

The theoretical results establish exact invariance on retained portions and explicit conditions for constructing geometrically valid joins. The practical challenge is to approximate these conditions using sampled image data, finite-width strips, and discrete estimates of contour directions. We address that challenge in the following section.

%%%%%%%%%%%%%%%%%%%%%%%%%%%%%%%%%%%%%%%%

% Required in the main preamble (load each package only once):
% \usepackage{algorithm}
% \usepackage{algpseudocode}
\section{Discrete Formulation and Algorithmic Implementation}\label{sec:DCC}

The continuous-domain analysis in the preceding section establishes the geometry of an individual calligraphic cut and the conditions under which it can preserve characteristic boundary properties. We now formulate its implementation for sampled images. The algorithm separates three operations: constructing a family of admissible piecewise-linear medial axes from local gradient estimates, selecting a trajectory using accumulated energy, and removing the corresponding strip followed by area-weighted resampling. The distinction between trajectory construction and energy-based selection is essential to our approach. We describe width reduction; height reduction follows by exchanging the coordinate axes.

\subsection{Pixel Representation and Discrete Cutting Trajectories}

Let $W=X_M$ and $H=Y_M$ be the integer image dimensions. We represent each pixel as a unit square $P_{n,i}=[n,n+1)\times[i,i+1)$ with constant color $I_{n,i}$, for $0\leq n<W$ and $0\leq i<H$. The image is therefore a piecewise-constant function on the continuous rectangular domain. We use a scalar intensity field for gradient estimation and apply the cutting operation to all color channels.

A unit-width cut ($\lambda=1$) is represented by $H+1$ real coordinates $x_0,\ldots,x_H$ satisfying $1/2\leq x_i\leq W-1/2$. Its medial axis interpolates the points $(x_i,i)$. On each row interval, it is defined by
\begin{equation}
 f(i+s)=(1-s)x_i+s x_{i+1},\qquad 0\leq s\leq 1,\quad 0\leq i<H.
 \label{eq:discrete_medial_axis}
\end{equation}
This definition includes the terminal point $f(H)=x_H$ and does not require an index beyond the image. Each segment advances exactly one row, while its horizontal displacement is unrestricted except by the image boundaries. Its length is $L_i=\sqrt{1+(x_{i+1}-x_i)^2}$ and its perpendicular thickness is $1/L_i$, as established in Theorem~\ref{thm:cc_thickness}. Every segment removes one square pixel of area, not necessarily an entire original pixel. The complete operation reduces the width from $W$ to $W-1$ without changing the height. An integer cutting width is useful when the output must retain unit-square pixels on an integer-sized domain; fractional widths are not excluded by the continuous formulation.

\begin{figure}[tbp]
\centering
\begin{subfigure}[b]{0.24\textwidth}
\centering
\includegraphics[width=\linewidth,height=1.40in,keepaspectratio]{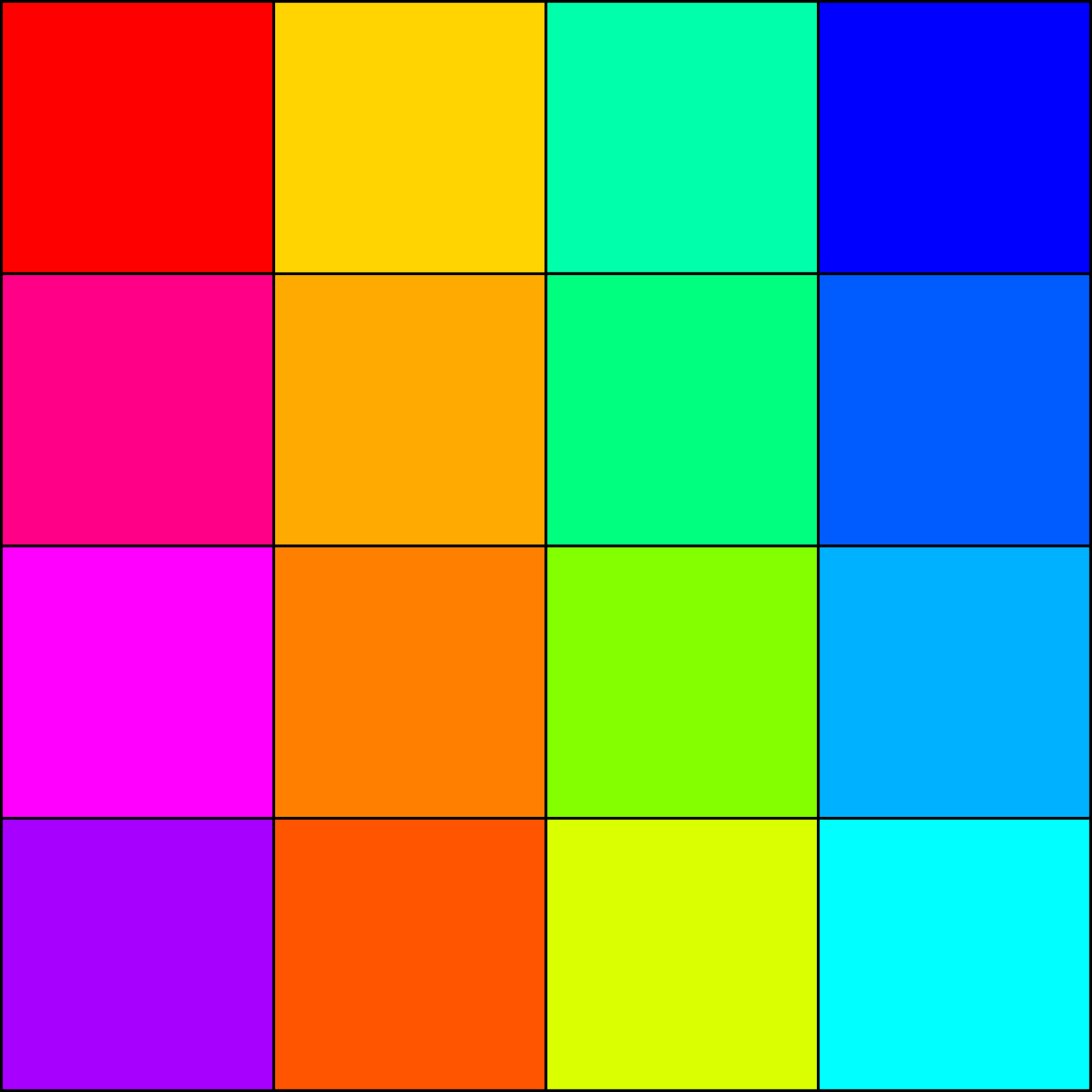}
\caption{Original}
\end{subfigure}
\hfill
\begin{subfigure}[b]{0.24\textwidth}
\centering
\includegraphics[width=\linewidth,height=1.40in,keepaspectratio]{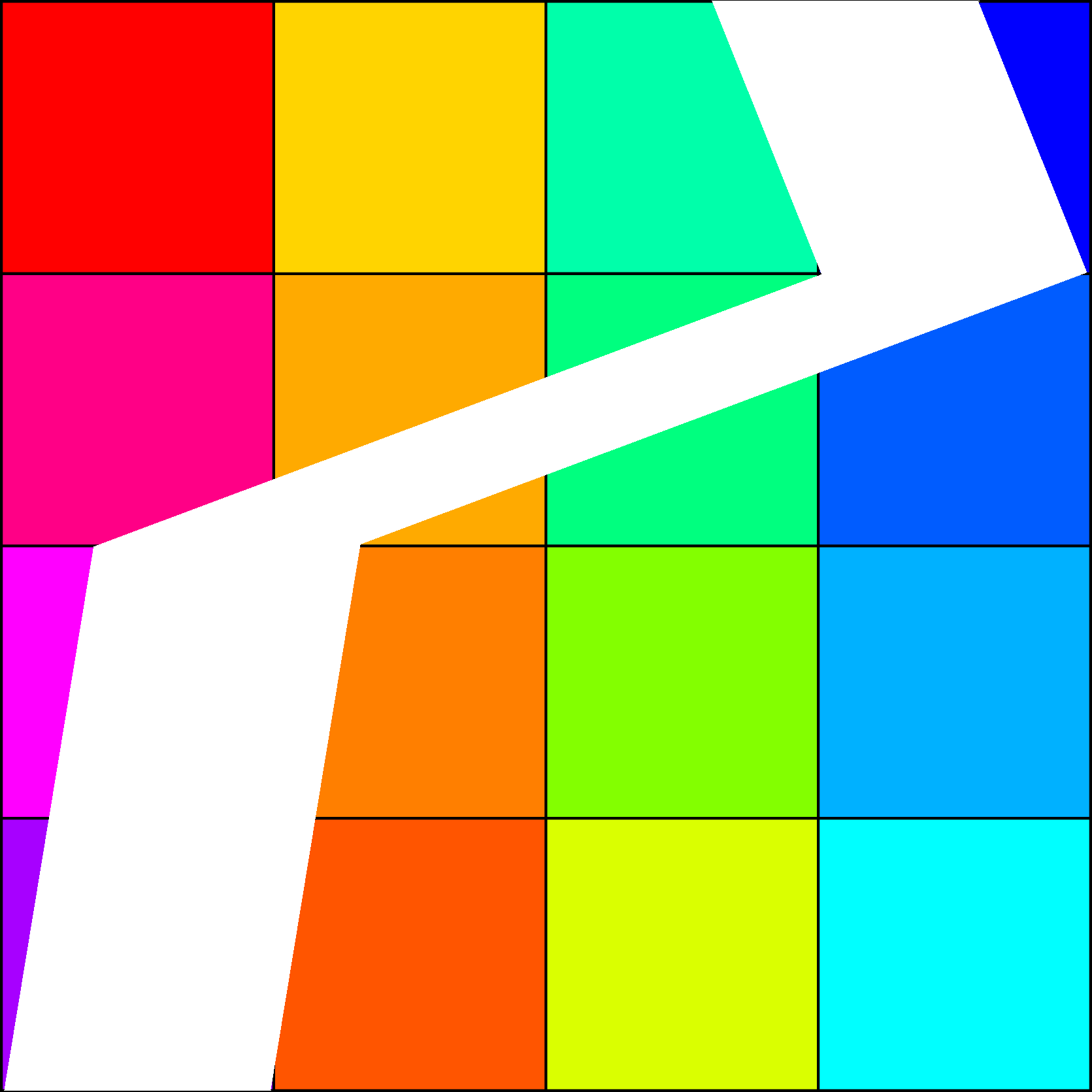}
\caption{Before cut}
\end{subfigure}
\hfill
\begin{subfigure}[b]{0.24\textwidth}
\centering
\includegraphics[width=\linewidth,height=1.40in,keepaspectratio]{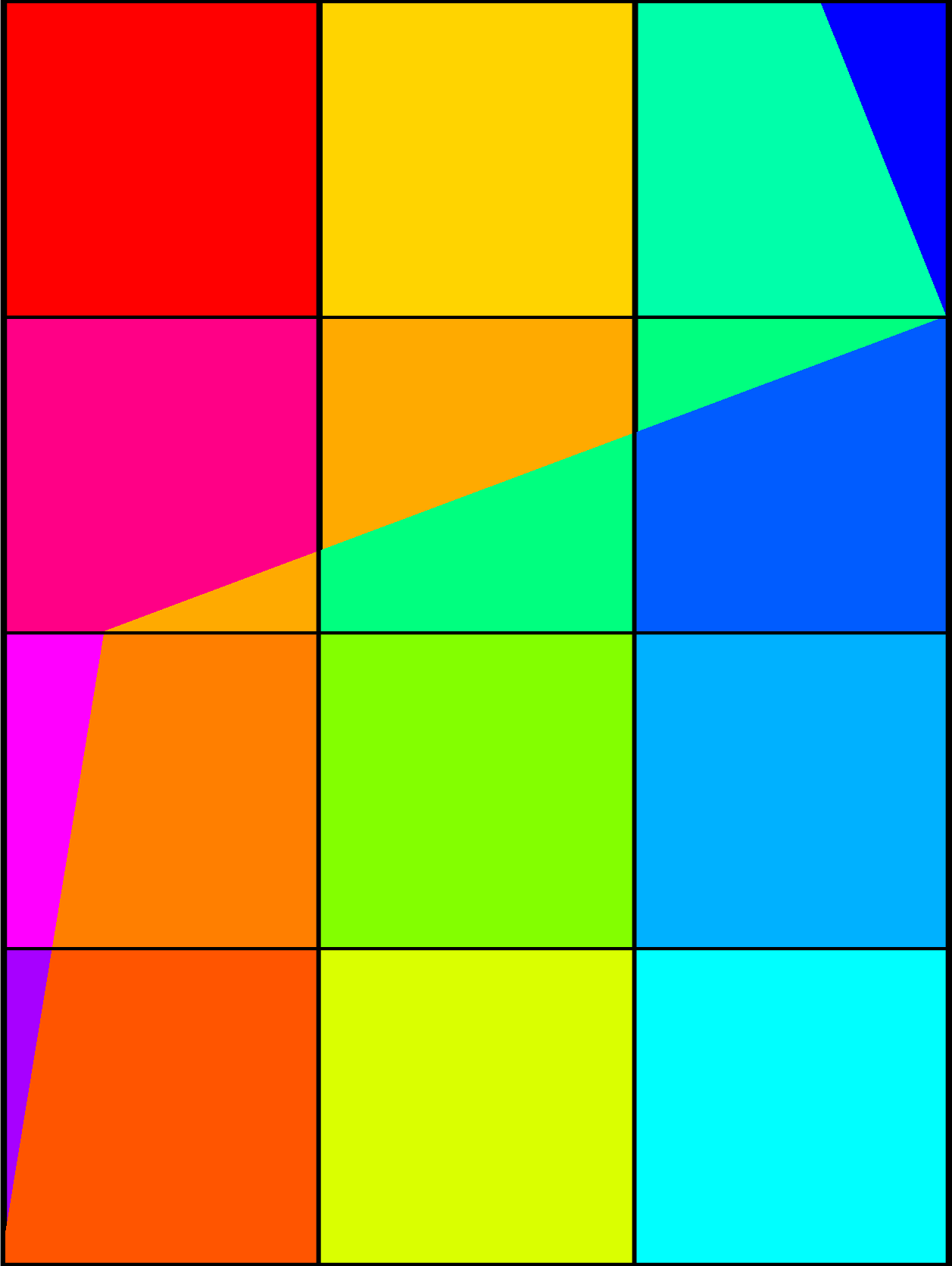}
\caption{After cut}
\end{subfigure}
\hfill
\begin{subfigure}[b]{0.24\textwidth}
\centering
\includegraphics[width=\linewidth,height=1.40in,keepaspectratio]{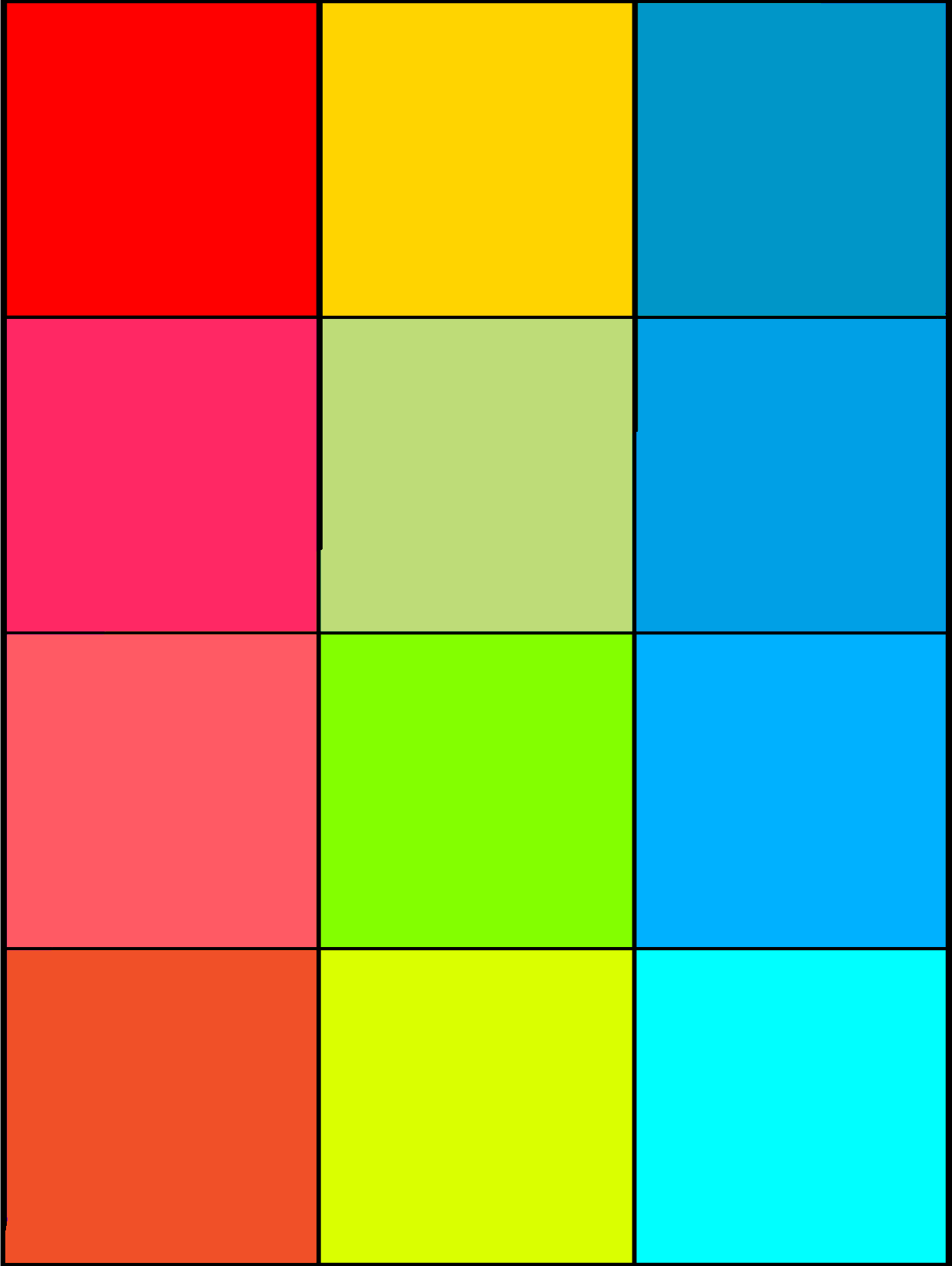}
\caption{Interpolated}
\end{subfigure}
\caption{Area-weighted resampling after a unit-width calligraphic cut. The rejoined image contains portions of adjacent input pixels; integrating their areas gives the output pixel colors.}
\label{fig:interpolation}
\end{figure}

\subsection{Exact Area-Weighted Color Resampling}

After removing the strip, the left retained region remains fixed and the right retained region is translated horizontally by one unit. The resulting image is generally not piecewise constant on the output pixel grid (Figure~\ref{fig:interpolation}). We reconstruct each output pixel by integrating the rejoined image over its unit-square support. This is an area average rather than an interpolation based only on the medial-axis position at the center of a pixel.

For row $i$, define the joining coordinate $a(s)=f(i+s)-1/2$. For output column $n$, $0\leq n<W-1$, the fraction of the output pixel lying on the left of the join is
\begin{equation}
 w_{n,i}=\int_0^1 \operatorname{clamp}(a(s)-n,0,1)\,ds,
 \label{eq:pixel_area_weight}
\end{equation}
where $\operatorname{clamp}(z,0,1)=\min(1,\max(0,z))$. The remaining area fraction is $1-w_{n,i}$. The output color is consequently
\begin{equation}
 I'_{n,i}=w_{n,i} I_{n,i}+(1-w_{n,i})I_{n+1,i}.
 \label{eq:area_color}
\end{equation}
The formula applies componentwise to the color representation used by the implementation.

\begin{proposition}[Two-pixel support]\label{prop:cc_two_pixel}
For an integer unit-width cut and unit-square output pixels, each output pixel receives contributions from at most two horizontally adjacent input pixels in the same row, regardless of the length or slope of the medial-axis segment.
\end{proposition}

\begin{proof}
The inverse rejoining map is the identity to the left of the joining curve and translation by $(1,0)$ to its right. Thus the portion of output pixel $P_{n,i}$ on the left originates in input pixel $P_{n,i}$, while its right portion originates in $P_{n+1,i}$. These two portions partition the output pixel up to sets of area zero. Integrating the piecewise-constant input colors yields Equation~\eqref{eq:area_color}.
\end{proof}

Since $a(s)$ is affine within a row, Equation~\eqref{eq:pixel_area_weight} has a closed-form solution. Let $u=x_i-1/2-n$, $v=x_{i+1}-1/2-n$, and define the antiderivative
\begin{equation}
 B(z)=\begin{cases}0,&z\leq 0,\\ z^2/2,&0<z<1,\\ z-1/2,&z\geq 1.\end{cases}
\end{equation}
Then
\begin{equation}
 w_{n,i}=\begin{cases}\dfrac{B(v)-B(u)}{v-u},&v\ne u,\\ \operatorname{clamp}(u,0,1),&v=u.\end{cases}
 \label{eq:closed_area_weight}
\end{equation}
This follows by integrating the clipped affine function. The weights describe areas bounded by a straight line and the pixel edges, including triangular, trapezoidal, and complementary polygonal regions. The formula remains valid even when a single segment spans many columns. Pixels entirely to one side of the joining curve are copied directly; only pixels intersected by the join require blending. The area average is exact for the piecewise-constant input model in exact arithmetic, but repeated resampling can introduce blur or alter the appearance of sampled boundaries.

\begin{algorithm}[tbp]
\caption{Area-weighted calligraphic cutting}\label{alg:cc_resample}
\begin{algorithmic}[1]
\Require Image $I$ of width $W\geq 2$ and height $H$; trajectory $(x_0,\ldots,x_H)$
\Ensure Image $I'$ of width $W-1$ and height $H$
\For{$i=0,\ldots,H-1$}
    \For{$n=0,\ldots,W-2$}
        \State $u\gets x_i-1/2-n$; $v\gets x_{i+1}-1/2-n$
        \If{$u=v$}
            \State $w\gets \operatorname{clamp}(u,0,1)$
        \Else
            \State $w\gets (B(v)-B(u))/(v-u)$ \Comment{Equation~\eqref{eq:closed_area_weight}}
        \EndIf
        \State $I'_{n,i}\gets w I_{n,i}+(1-w)I_{n+1,i}$
    \EndFor
\EndFor
\State \Return $I'$
\end{algorithmic}
\end{algorithm}

Algorithm~\ref{alg:cc_resample} gives the complete resampling operation. The reference implementation skips the blend calculation for pixels wholly on either side of the join and evaluates the same area weights using a clipped antiderivative, with a midpoint approximation for nearly equal endpoints. The pseudocode uses the closed-form expression for clarity; a numerically stable coverage evaluation is preferable when the endpoints are nearly equal.

\begin{figure}[tbp]
\centering
\begin{subfigure}[b]{0.31\textwidth}
\centering
\includegraphics[width=\linewidth,height=1.1in,keepaspectratio]{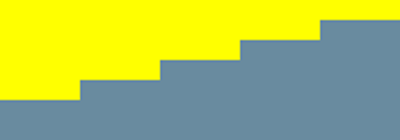}
\caption{Original slope}
\end{subfigure}
\hfill
\begin{subfigure}[b]{0.31\textwidth}
\centering
\includegraphics[width=\linewidth,height=1.1in,keepaspectratio]{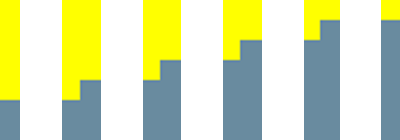}
\caption{Type-3 cuts}
\end{subfigure}
\hfill
\begin{subfigure}[b]{0.31\textwidth}
\centering
\includegraphics[width=\linewidth,height=1.1in,keepaspectratio]{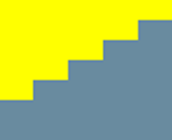}
\caption{Altered slope}
\end{subfigure}
\caption{Discretization can alter the apparent slope of an oblique contour. Successive transverse cuts shorten horizontal staircase runs, although the individual runs remain horizontal.}
\label{fig:discussion2}
\end{figure}

Figure~\ref{fig:discussion2} illustrates an important discretization limitation. A shallow oblique contour can be represented by a staircase containing horizontal runs. Shortening those runs through successive transverse cuts changes the apparent slope of the sampled contour, even though each individual horizontal run remains horizontal. Thus the continuous geometric guarantees do not automatically extend to the underlying unsampled geometry. In addition, approximate tangent estimation and repeated area averaging can accumulate errors. We do not assume a universal upper bound on the curvature of the geometry represented by sampled images.

\subsection{Construction of Candidate Medial Axes}

The objective is to construct a compact family of complete monotone trajectories covering the image, rather than enumerate all admissible trajectories. The construction uses a layered directed graph with $W$ nodes on each of the $H+1$ row boundaries. A node $p_{n,i}=(x_{n,i},i)$ is associated with column $n$, where $n\leq x_{n,i}<n+1$. Its coordinate is real-valued. Initially $x_{n,0}=n+1/2$. Each resolved node has a successor on the next row boundary. The graph is acyclic because every edge advances one row; a complete path from one image boundary to the opposite boundary specifies a cut.

Let $g_{n,i}=(g^x_{n,i},g^y_{n,i})$ denote a discrete estimate of the intensity gradient associated with pixel $P_{n,i}$ and let $e_{n,i}=\|g_{n,i}\|$. A contour-following tangent of the form $(\alpha,1)$ satisfies $g^x\alpha+g^y=0$, hence $\alpha=-g^y/g^x$. We regard this estimate as reliable if
\begin{equation}
 e_{n,i}>\xi_1\quad\text{and}\quad |g^x_{n,i}|/e_{n,i}>\xi_2,
 \label{eq:discrete_reliability}
\end{equation}
where $\xi_1>0$ and $0<\xi_2<1$. The ratio is evaluated only for nonzero gradients satisfying the first condition. Weak gradients provide no stable tangent direction, while nearly vertical gradients correspond to nearly horizontal contour directions that are poorly conditioned in the graph parametrization. These two cases are handled separately from ordinary tangent propagation.

\begin{figure}[tbp]
\centering
\begin{subfigure}[b]{0.235\textwidth}
\centering
\includegraphics[width=\linewidth,height=1.45in,keepaspectratio]{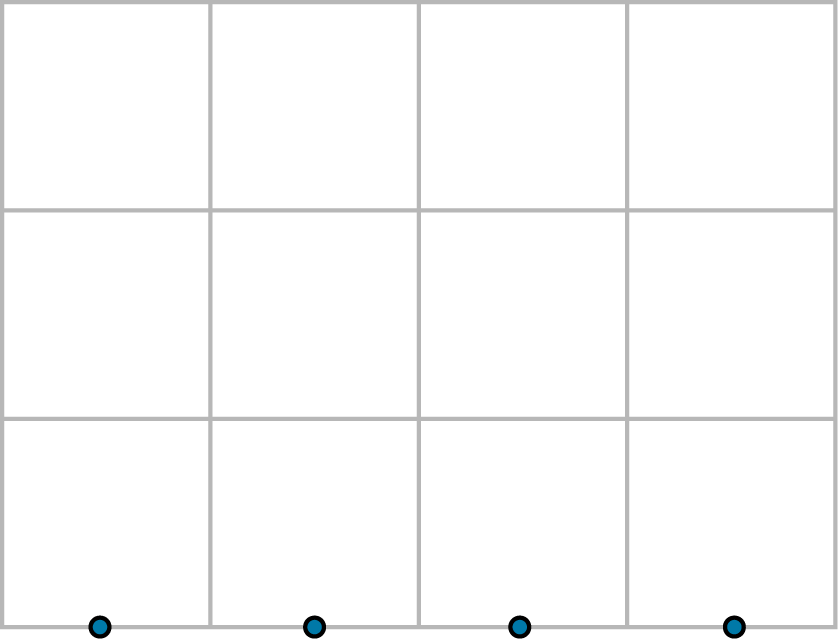}
\caption{Initialization}
\end{subfigure}
\hfill
\begin{subfigure}[b]{0.235\textwidth}
\centering
\includegraphics[width=\linewidth,height=1.45in,keepaspectratio]{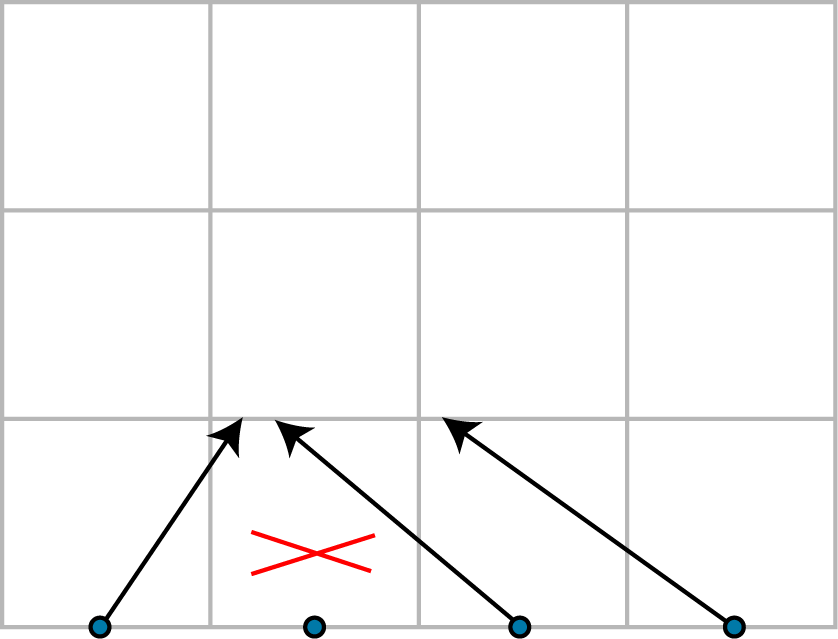}
\caption{Tangent propagation}
\end{subfigure}
\hfill
\begin{subfigure}[b]{0.235\textwidth}
\centering
\includegraphics[width=\linewidth,height=1.45in,keepaspectratio]{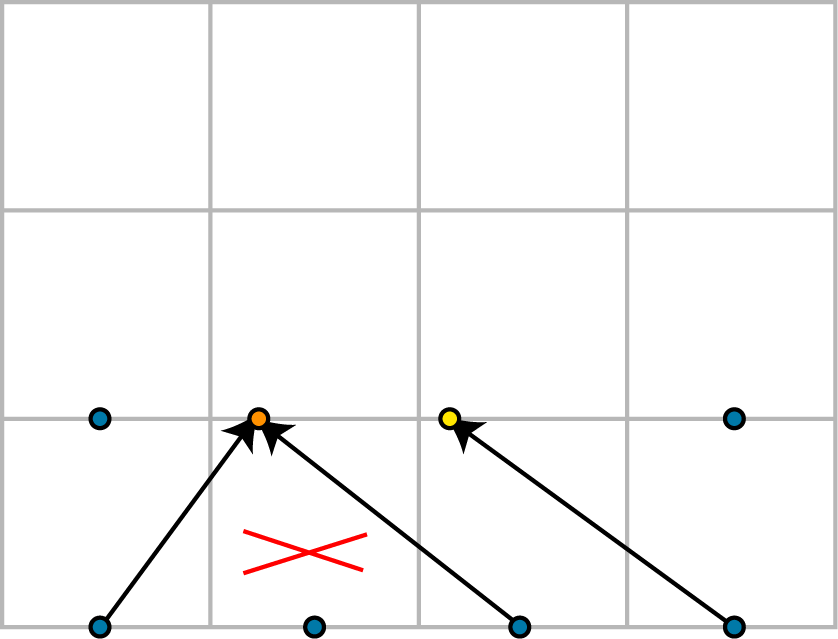}
\caption{Merge and replenish}
\end{subfigure}
\hfill
\begin{subfigure}[b]{0.235\textwidth}
\centering
\includegraphics[width=\linewidth,height=1.45in,keepaspectratio]{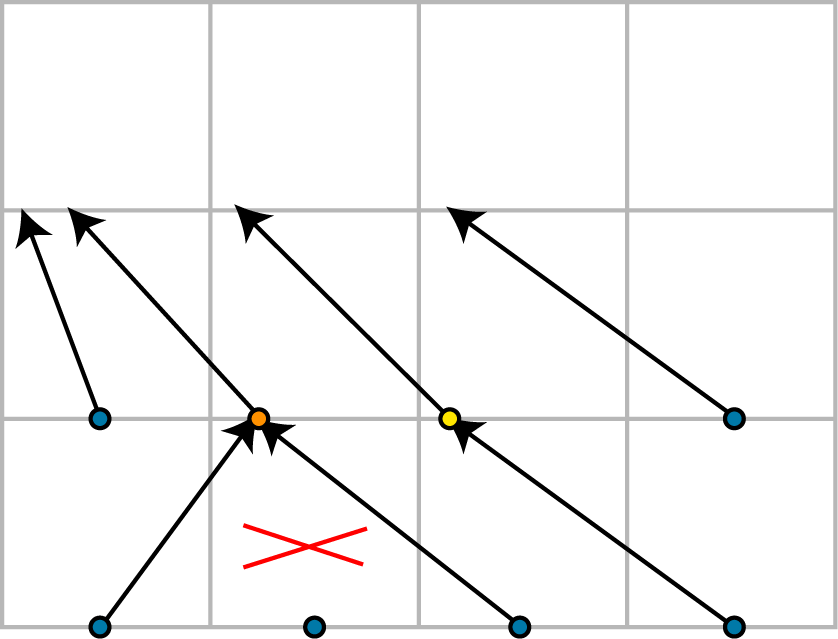}
\caption{Next propagation}
\end{subfigure}
\par\smallskip
\begin{subfigure}[b]{0.235\textwidth}
\centering
\includegraphics[width=\linewidth,height=1.45in,keepaspectratio]{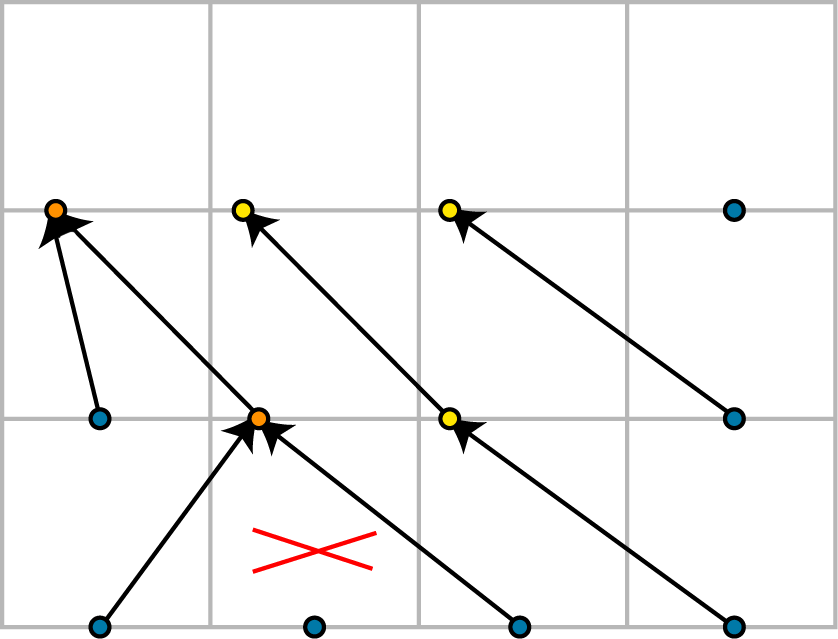}
\caption{Next merge}
\end{subfigure}
\hfill
\begin{subfigure}[b]{0.235\textwidth}
\centering
\includegraphics[width=\linewidth,height=1.45in,keepaspectratio]{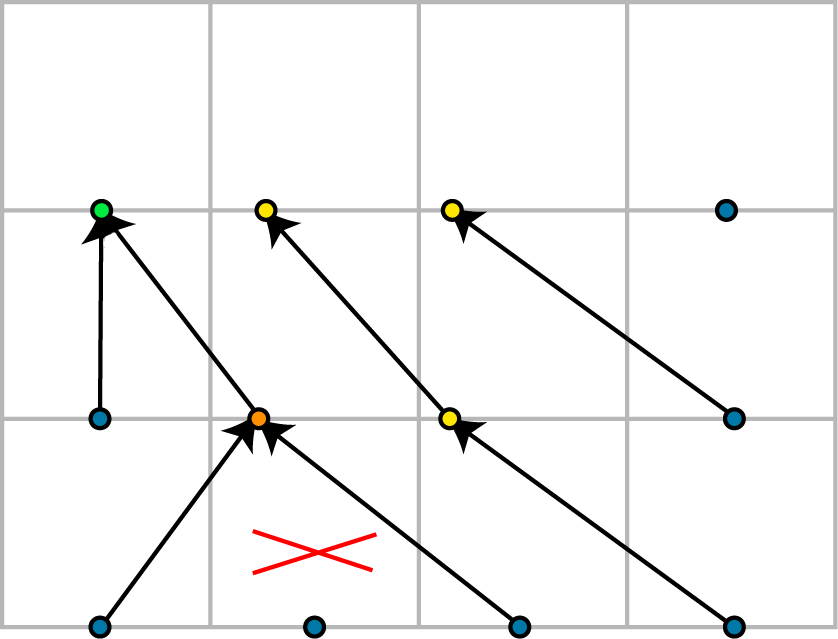}
\caption{Boundary correction}
\end{subfigure}
\hfill
\begin{subfigure}[b]{0.235\textwidth}
\centering
\includegraphics[width=\linewidth,height=1.45in,keepaspectratio]{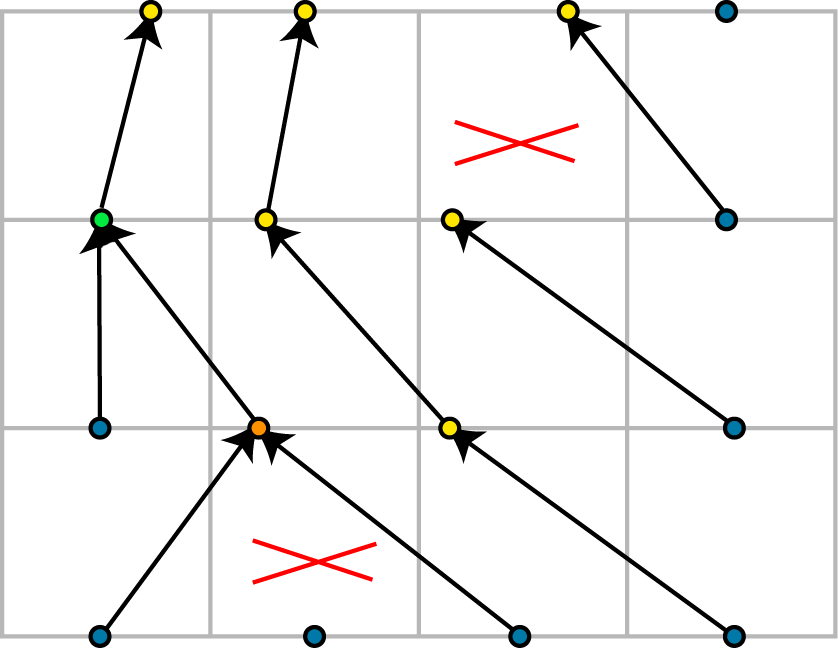}
\caption{Completed links}
\end{subfigure}
\hfill
\begin{subfigure}[b]{0.235\textwidth}
\centering
\includegraphics[width=\linewidth,height=1.45in,keepaspectratio]{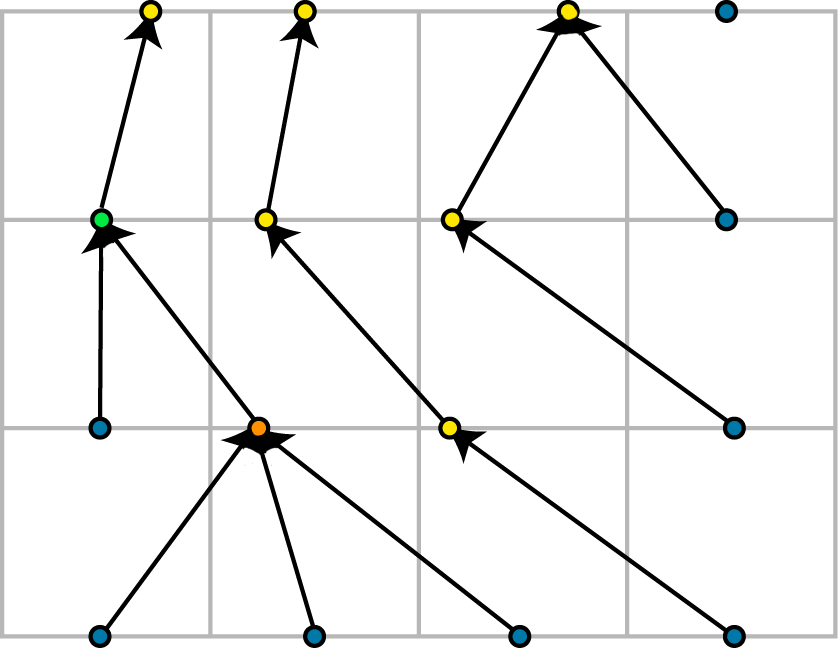}
\caption{Unreliable nodes}
\end{subfigure}
\caption{Layered construction of candidate medial axes: initialization, tangent propagation, merging and replenishment, boundary correction, and identification of unreliable nodes. The illustrations show successive instances of propagation and merging.}
\label{fig:algorithm1}
\end{figure}

Algorithm~\ref{alg:cc_graph} formalizes the construction illustrated in Figure~\ref{fig:algorithm1}. To accommodate both traversal directions without changing the recurrence, we use a traversal-layer index $k$ and a direction $d\in\{+1,-1\}$. The input pixel row associated with layer $k$ is $r_d(k)=k$ for $d=+1$ and $r_d(k)=H-1-k$ for $d=-1$. The gradient components refer to the fixed image coordinates, so the horizontal tangent increment is $-d\,g^y/g^x$. The arrays $X_{n,k}$ and $L(n,k)$ store the real horizontal coordinate and successor column of each node in traversal order. The sentinel $-1$ denotes an unresolved link. Clamping precedes column assignment, and merging averages only reliable incoming predictions. Isolated unreliable nodes receive same-column links but do not contribute predictions to the averages. Consecutive unreliable nodes remain unresolved until the energy pass.

\begin{algorithm}[tbp]
\caption{Geometry-guided construction of candidate medial axes}\label{alg:cc_graph}
\begin{algorithmic}[1]
\Require Gradient arrays $g^x,g^y,e$; dimensions $W,H$; thresholds $\xi_1,\xi_2$; direction $d$
\Ensure Node coordinates $X$ and partially resolved successors $L$
\For{$n=0,\ldots,W-1$}
    \State $X_{n,0}\gets n+1/2$
\EndFor
\For{$k=0,\ldots,H-1$}
    \State $r\gets r_d(k)$; initialize all sums $S_m$ and counts $C_m$ to zero
    \For{$n=0,\ldots,W-1$}
        \State $R_n\gets (e_{n,r}>\xi_1)$
        \If{$R_n$}
            \State $R_n\gets (|g^x_{n,r}|/e_{n,r}>\xi_2)$
        \EndIf
        \If{$R_n$}
            \State $q\gets\operatorname{clamp}(X_{n,k}-d\,g^y_{n,r}/g^x_{n,r},1/2,W-1/2)$
            \State $m\gets\lfloor q\rfloor$; $L(n,k)\gets m$
            \State $S_m\gets S_m+q$; $C_m\gets C_m+1$
        \Else
            \State $L(n,k)\gets -1$
        \EndIf
    \EndFor
    \For{$n=0,\ldots,W-1$}
        \If{$\neg R_n$ and $(n=0\text{ or }R_{n-1})$ and $(n=W-1\text{ or }R_{n+1})$}
            \State $L(n,k)\gets n$ \Comment{Isolated unreliable node}
        \EndIf
        \If{$C_n>0$}
            \State $X_{n,k+1}\gets S_n/C_n$ \Comment{Merge}
        \Else
            \State $X_{n,k+1}\gets n+1/2$ \Comment{Replenish}
        \EndIf
    \EndFor
\EndFor
\State \Return $(X,L)$
\end{algorithmic}
\end{algorithm}

The merging operation ensures one representative per column and limits graph size. It provides regular column coverage, not a guarantee that complete trajectories are uniformly spaced or nonoverlapping. The successive propagation and merging stages in Figure~\ref{fig:algorithm1} illustrate these operations.

This procedure approximates the contour-following differential equation in the preceding section with a first-order, unit-row propagation rule, followed by merging and boundary correction. In particular, the resulting segments need not be exactly tangent to an image contour. Their geometry is nevertheless admissible by construction. The graph stores a restricted candidate family, so it does not represent every mathematically possible calligraphic cut.

\subsection{Horizontal Chains and Backward Energy Accumulation}

\begin{figure}[tbp]
\centering
\begin{subfigure}[b]{0.485\textwidth}
\centering
\includegraphics[width=\linewidth,height=1.15in,keepaspectratio]{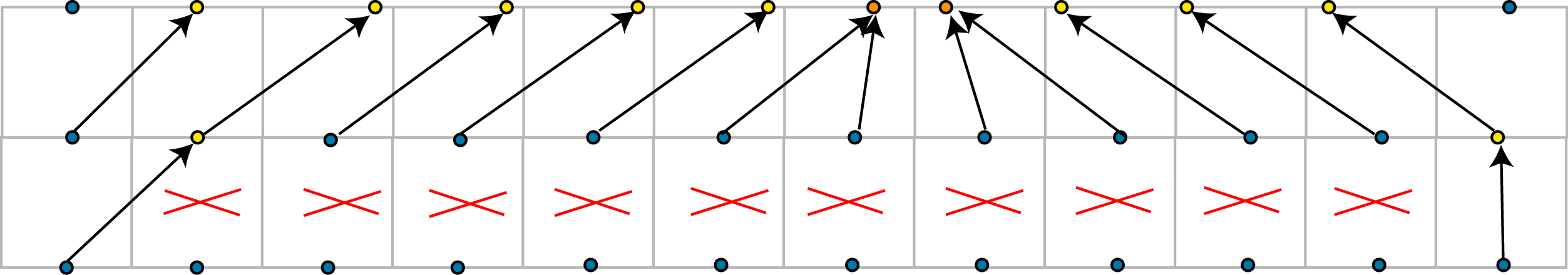}
\caption{Horizontal chain}
\end{subfigure}
\hfill
\begin{subfigure}[b]{0.485\textwidth}
\centering
\includegraphics[width=\linewidth,height=1.15in,keepaspectratio]{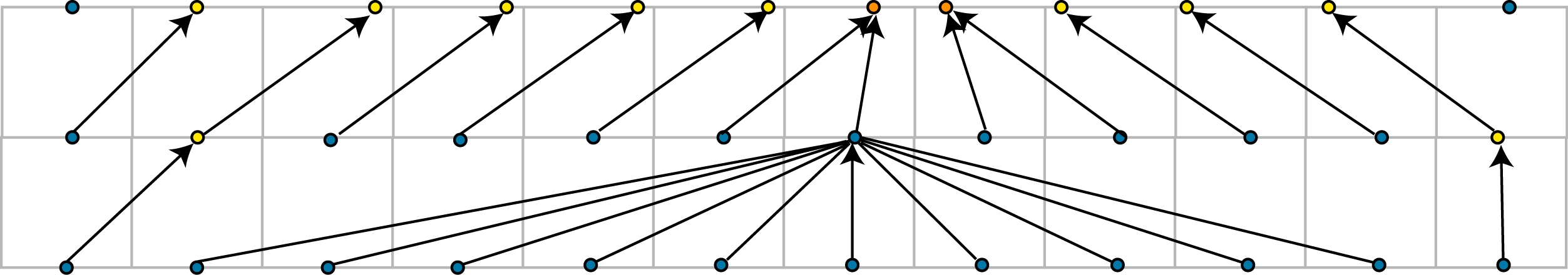}
\caption{Creating links}
\end{subfigure}
\caption{Resolution of a horizontal chain of consecutive unreliable nodes. All chain members link to a common successor in the next row; the actual cutting segments advance one row and may have large horizontal displacements.}
\label{fig:algorithm2}
\end{figure}

We define a horizontal chain as a maximal run of at least two consecutive unreliable nodes in one row. Such a chain may represent a low-gradient corridor or a region where contour-following directions are nearly horizontal. Resolving all its members by same-column links would unnecessarily restrict lateral motion. Instead, the algorithm chooses a common successor on the next row using the accumulated energy of the already resolved upper part of the graph (Figure~\ref{fig:algorithm2}). Importantly, the chain itself is not the medial axis of a cut. It is a set of candidate origins for links that advance one row, potentially spanning a large horizontal distance. Each resulting segment therefore retains the strict monotonicity and inverse thickness property of the continuous model.

For clarity, in the following recurrence we first use the increasing-row traversal ($d=+1$). Let $E_{n,i}$ denote the accumulated cost of the resolved trajectory starting at node $p_{n,i}$. Set $E_{n,H}=0$ for every terminal node. Process the layers in reverse order, from $i=H-1$ to $0$. For an already linked node, use the recurrence
\begin{equation}
 E_{n,i}=e_{n,i}+E_{L(n,i),i+1}.
 \label{eq:regular_cost}
\end{equation}

For an unresolved horizontal chain occupying columns $a,\ldots,b$, choose a common exit column by
\begin{equation}
 m^*\in\operatorname*{arg\,min}_{a\leq m\leq b} E_{m,i+1}.
 \label{eq:chain_exit}
\end{equation}
For every node $n\in\{a,\ldots,b\}$, set
\begin{align}
 L(n,i)&=m^*,\\
 e^{\mathrm{chain}}_{n,i}&=\max_{\min(n,m^*)\leq k\leq\max(n,m^*)}e_{k,i},\\
 E_{n,i}&=E_{m^*,i+1}+e^{\mathrm{chain}}_{n,i}.
 \label{eq:chain_cost}
\end{align}
The maximum is used instead of summing the gradient magnitudes of every laterally traversed column. A long segment removes the same area as a short segment in the same row, so a sum over all crossed columns would penalize lateral displacement independently of the strip's decreasing perpendicular thickness. The maximum rule is a simple heuristic that avoids this direct length penalty while remaining sensitive to strong gradients along the traversal. It is not an exact integration of gradient magnitude over the removed parallelogram.

The exit is chosen using the successor cost alone, before evaluating the chain's local maximum. Thus this procedure does not minimize the sum of both terms over all possible exit columns independently for each origin; it intentionally restricts the chain to a common exit. After resolving every row, all nodes have successors except the terminal layer. Select $n^*\in\operatorname*{arg\,min}_{0\leq n<W}E_{n,0}$ and recover the corresponding medial axis by following successor links until the terminal layer. The recurrence yields the minimum accumulated cost among the starting nodes of this resolved graph, not a global minimum over all admissible continuous cuts.

\begin{algorithm}[tbp]
\caption{Horizontal-chain resolution and minimum-cost path extraction}\label{alg:cc_energy}
\begin{algorithmic}[1]
\Require Node coordinates $X$, partial links $L$, gradient magnitudes $e$, dimensions $W,H$, direction $d$
\Ensure Candidate path $p$ in increasing image-row order and its cost $J$
\State $E_n\gets 0$ for all $0\leq n<W$ \Comment{Terminal layer}
\For{$k=H-1,\ldots,0$}
    \State $r\gets r_d(k)$; $n\gets 0$
    \While{$n<W$}
        \If{$L(n,k)\geq 0$}
            \State $N_n\gets E_{L(n,k)}+e_{n,r}$; $n\gets n+1$
        \Else
            \State $a\gets n$; find last column $b$ of this unresolved run
            \State $m\gets$ smallest minimizer of $E_j$ for $a\leq j\leq b$
            \State $M\gets 0$
            \For{$j=m,\ldots,b$}
                \State $M\gets\max(M,e_{j,r})$; $N_j\gets E_m+M$; $L(j,k)\gets m$
            \EndFor
            \State $M\gets 0$
            \For{$j=m,\ldots,a$ \textbf{ in decreasing order}}
                \State $M\gets\max(M,e_{j,r})$; $N_j\gets E_m+M$; $L(j,k)\gets m$
            \EndFor
            \State $n\gets b+1$
        \EndIf
    \EndWhile
    \State $E\gets N$ \Comment{Swap cost buffers}
\EndFor
\State $c\gets$ smallest minimizer of $E_n$ over all columns; $J\gets E_c$
\State $p_0\gets X_{c,0}$
\For{$k=0,\ldots,H-1$}
    \State $c\gets L(c,k)$; $p_{k+1}\gets X_{c,k+1}$
\EndFor
\If{$d=-1$}
    \State Reverse $p$ into increasing image-row order
\EndIf
\State \Return $(p,J)$
\end{algorithmic}
\end{algorithm}

Algorithm~\ref{alg:cc_energy} implements the recurrence with two running-maximum scans per unresolved chain. This makes the linear-time chain computation explicit. Ties are resolved by choosing the smallest column index, as in the reconstructed browser implementation. The two cost buffers refer to adjacent traversal layers, not necessarily increasing physical image rows.

\subsection{Bidirectional Selection and Successive Resizing}

Since merging and chain resolution depend on the direction in which the graph is constructed, the two traversal directions can generate different candidate trajectories. We construct and evaluate the graph in both directions. In a coordinate system with fixed increasing $y$, the tangent step for reverse traversal has horizontal increment $+g^y/g^x$ and vertical increment $-1$. The reverse path is reordered into increasing row order before resampling. We select the lower-cost path among the two directional candidates. The operation is then applied to all image channels, and the construction is repeated for the reduced image until the requested width is reached. Height reduction is obtained by transposing the image or exchanging the axes.

\begin{algorithm}[tbp]
\caption{Successive calligraphic image resizing}\label{alg:cc_resize}
\begin{algorithmic}[1]
\Require Image $I$ of initial width $W$; integer target width $1\leq W_T\leq W$; thresholds $\xi_1,\xi_2$
\Ensure Image of width $W_T$ and unchanged height $H$
\While{$W>W_T$}
    \State Compute gradient components and magnitudes from current $I$
    \For{$d\in\{+1,-1\}$}
        \State $(X,L)\gets$ Algorithm~\ref{alg:cc_graph} with direction $d$
        \State $(p^{d},J^{d})\gets$ Algorithm~\ref{alg:cc_energy} with direction $d$
    \EndFor
    \If{$J^{-1}<J^{+1}$}
        \State $p\gets p^{-1}$
    \Else
        \State $p\gets p^{+1}$
    \EndIf
    \State $I\gets$ Algorithm~\ref{alg:cc_resample} applied to $(I,p)$
    \State $W\gets W-1$
\EndWhile
\State \Return $I$
\end{algorithmic}
\end{algorithm}

Algorithm~\ref{alg:cc_resize} combines the preceding operations. In the browser reference implementation, gradient estimation uses normalized luminance $F=(0.299R+0.587G+0.114B)/255$ for channels on the $[0,255]$ scale. The Sobel components are divided by eight, with boundary samples replicated. Both directions use the same gradient arrays computed from the current image. On equal directional costs the increasing-row candidate is retained. No intermediate rounding of colors to integer values is required.

\subsection{Computational Complexity and Software Implementation}

For one cut, gradient evaluation with a fixed-size stencil, graph construction with column-indexed accumulation, and backward energy evaluation each require $O(WH)$ time. For a chain of length $k$, its exit can be found by one linear scan and the local maximum costs by two running-maximum scans starting from the chosen exit; thus the cost of resolving all chains in a row is $O(W)$. Recovering a path takes $O(H)$ time, and resampling all output pixels takes $O(WH)$ time. Bidirectional construction changes the constant factor, not the asymptotic bound. Storing coordinates and successor indices for all layers requires $O(WH)$ space; the energy recurrence itself needs only two rows. For $K$ successive unit-width cuts without incremental updates, the time bound is $O(H\sum_{j=0}^{K-1}(W-j))$, with $O(WH)$ working space when the intermediate images need not all be retained. This analysis concerns the resizing algorithm, not optional interactive history or display storage.

Our original implementation was written in MATLAB. The recent Python reconstruction and browser-based implementation follow the same construction principles. In the reconstructed browser reference implementation, gradients are estimated from normalized luminance using a Sobel stencil with replicated boundary samples. The browser uses increasing row indices from top to bottom; the theoretical coordinate convention is equivalent under reflection. Its default reliability thresholds are $\xi_1=0.003$ and $\xi_2=0.3$; these values depend on the gradient normalization and can be adjusted. Real-valued coordinates and floating-point color values are retained during the successive operations. The implementation uses the simple gradient cost and horizontal-chain maximum rule described above, rather than explicit curvature penalties or learned importance maps. These design choices make it possible to examine the contribution of the cutting geometry independently of more elaborate energy estimation. The following section presents the historical comparative results; the recent reconstruction experiments are discussed separately.

\section{Historical Comparative Evaluation}\label{sec:implementation}

% Set the following switch to true only when suppimages/page2 through page22 are available and the full gallery is desired.
\newif\ifccfullgallery
\ccfullgalleryfalse

We conducted the original experiments using a MATLAB implementation of calligraphic cutting. We compared successive cuts with a MATLAB implementation of improved seam carving \citep{Rubinstein2009a} and used the RetargetMe benchmark for comparisons with shift-map and other available historical results \citep{Rubinstein2010,RetargetMeWebsite}. The original manuscript reports that calligraphic cutting required approximately four times the computation time of improved seam carving, although the two procedures have the same asymptotic per-cut time complexity. This is a historical observation, not a timing result for the reconstructed Python or browser implementations; the available manuscript does not specify a complete timing protocol. The algorithmic specification in Section~\ref{sec:DCC}, including Algorithms~\ref{alg:cc_resample}--\ref{alg:cc_resize}, describes the reconstructed procedure; the historical comparisons below are not newly generated measurements of that implementation. Our experiments deliberately used a simple gradient-based energy rather than additional saliency maps or user constraints to examine the effect of trajectory geometry.

\begin{figure}[htbp!]
\centering
\begin{subfigure}[b]{0.36\textwidth}
\centering
\includegraphics[width=\linewidth]{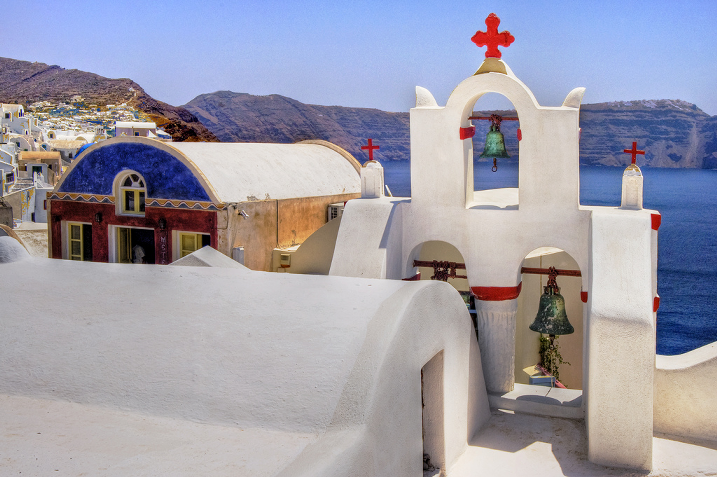}
\caption{Original}
\end{subfigure}
\hfill
\begin{subfigure}[b]{0.18\textwidth}
\centering
\includegraphics[width=\linewidth]{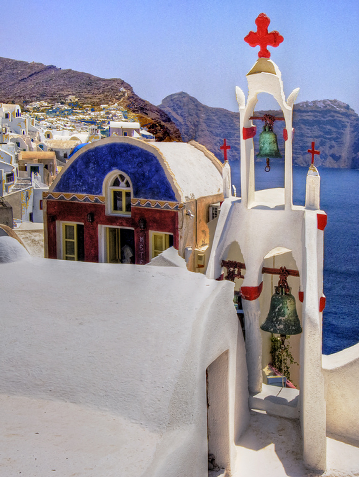}
\caption{ISC: 50\%}
\end{subfigure}
\hfill
\begin{subfigure}[b]{0.18\textwidth}
\centering
\includegraphics[width=\linewidth]{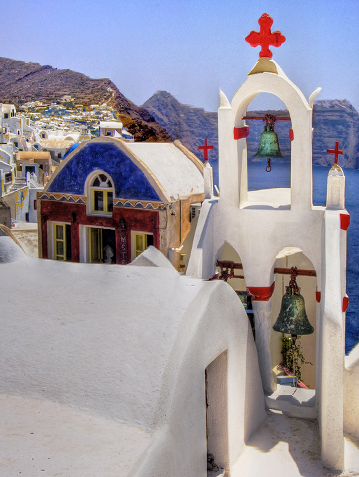}
\caption{CC: 50\%}
\end{subfigure}
\hfill
\begin{subfigure}[b]{0.11\textwidth}
\centering
\includegraphics[width=\linewidth]{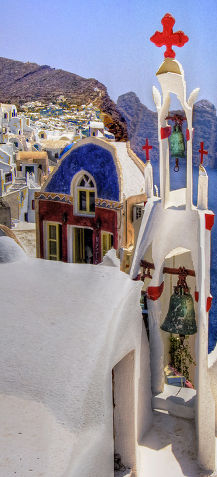}
\caption{ISC: 30\%}
\end{subfigure}
\hfill
\begin{subfigure}[b]{0.11\textwidth}
\centering
\includegraphics[width=\linewidth]{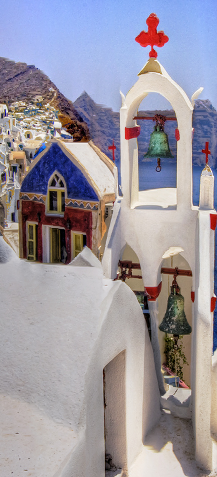}
\caption{CC: 30\%}
\end{subfigure}
\caption{Resizing a benchmark photograph of a Greek island to 50\% and 30\% of its original width. In these examples, curved building silhouettes remain visually recognizable after extreme calligraphic cutting. (Shift-map results were not available for this photograph.)}
\label{fig:comparison1}
\end{figure}

The architectural examples in Figures~\ref{fig:teaser} and~\ref{fig:comparison1} illustrate the behavior of the method under substantial width reduction. In the pointed entrance arch, the apex moves downward while the incident slopes and angle remain approximately recognizable. This is consistent with the theoretical analysis of suitably aligned cuts through sharp extrema and contour-following cuts. In the Greek island example, curved building silhouettes remain recognizable at reduced widths, although this does not establish exact preservation of curvature throughout the reconstructed shapes. The synthetic example in Figure~\ref{fig:comparison00} illustrates the ability of flexible trajectories to access homogeneous corridors that conventional seams cannot reach. Once suitable corridors are exhausted, new joins can alter boundary geometry. Hybrid approaches combining cutting and scaling remain possible \citep{Rubinstein2009,Dong2009}.

In natural photographs subjected to more moderate resizing, visual differences between methods may be less pronounced. In the close-up face example (Figure~\ref{fig:page10}), shift-map removes part of the back of the head, while calligraphic cutting retains a recognizable silhouette. These examples illustrate different kinds of geometric change and information loss; they do not establish a universal perceptual ranking. Illustrations containing large homogeneous regions may also benefit from the greater mobility of calligraphic trajectories, as suggested by the synthetic examples.

% \begin{figure}[tbp]
% \centering
% \begin{subfigure}[b]{0.27\textwidth}
% \centering
% \includegraphics[width=\linewidth,height=2.2in,keepaspectratio]{images/comparison_04OR}
% \caption{Original}
% \end{subfigure}
% \hfill
% \begin{subfigure}[b]{0.23\textwidth}
% \centering
% \includegraphics[width=\linewidth,height=2.2in,keepaspectratio]{images/comparison_04SM1}
% \caption{Shift-map}
% \end{subfigure}
% \hfill
% \begin{subfigure}[b]{0.23\textwidth}
% \centering
% \includegraphics[width=\linewidth,height=2.2in,keepaspectratio]{images/comparison_04ISC1}
% \caption{Improved SC}
% \end{subfigure}
% \hfill
% \begin{subfigure}[b]{0.23\textwidth}
% \centering
% \includegraphics[width=\linewidth,height=2.2in,keepaspectratio]{images/comparison_04CC1}
% \caption{Calligraphic cutting}
% \end{subfigure}
% \caption{Resizing a benchmark photograph of a face to 75\% of its original width. Shift-map removes part of the back of the head, whereas calligraphic cutting preserves a recognizable head silhouette.}
% \label{fig:comparison3}
% \end{figure}

\subsection{Geometric and Open Comparative Visual Assessment}

Mathematical analysis, expert visual assessment, and user studies address different questions. Geometric properties such as slopes, angles, straightness, and boundary continuity can be analyzed mathematically and examined in comparative images. User studies are appropriate for determining whether viewers notice particular artifacts or prefer one result over another. Neither a subjective preference ranking nor an expert visual judgment substitutes for a mathematical proof, and a geometric proof does not establish a universal perceptual preference. Our primary objective is to identify geometric possibilities unavailable to conventional discrete seam carving, rather than establish a universal ranking of retargeting algorithms.

To facilitate independent visual assessment, Appendix~\ref{sec:extended_comparisons} presents an extensive collection of additional comparative results from our original 2012--2013 research, including streaming-video retargeting results where available in the archived panels. The images span diverse geometric structures, textures, and compositions, and allow readers to examine both the advantages and limitations of calligraphic cutting according to their own expertise and application-specific priorities. The reconstructed interactive implementation provides a further means of exploring other images and resizing amounts once publicly hosted. Together, these resources support open comparative evaluation, but do not constitute a formal user study or a comparison against contemporary state-of-the-art methods.

%%%%%%%%%%%%%%%%%%%%%%%%%%%%%%%%%%%%%%%%

\section{Discussion and Conclusion}\label{sec:results}
% TODO (future companion): add a tested link/citation to the browser-based implementation only when it is publicly available.
  %% sec 6

The continuous-domain formulation of calligraphic cutting separates three questions that are often treated together in image retargeting: what geometric operations are admissible, how candidate operations are constructed from sampled image data, and how one operation is selected among the candidates. This separation provides a useful perspective for interpreting both the original experimental results and our recent reconstruction of the algorithm. In particular, the availability of a more flexible family of cuts does not by itself ensure that a numerical algorithm will discover useful members of that family. We discuss how our reconstruction experiments exposed this distinction, what geometric properties can be retained in practice, and what limitations remain.

\subsection{Revisiting the Original Algorithm}

\begin{figure}[htbp]
\centering
\begin{subfigure}[t]{0.19\linewidth}
    \centering
    \includegraphics[width=0.99\textwidth]{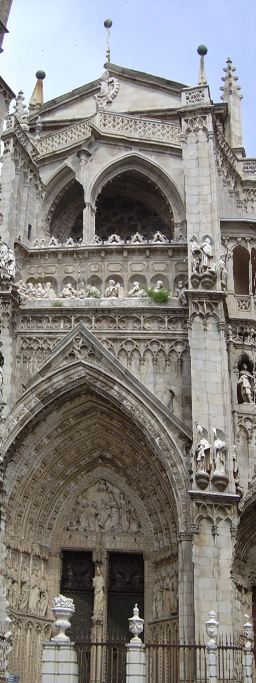}
    \caption{Tangent tracing}\label{fig:strategy-v4}
\end{subfigure}
\hfill
\begin{subfigure}[t]{0.19\linewidth}
    \centering
    \includegraphics[width=0.99\textwidth]{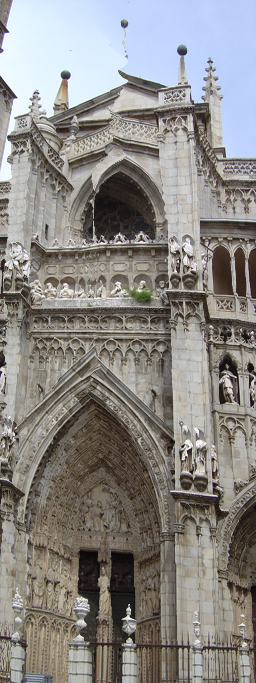}
    \caption{Extremum weighting}\label{fig:strategy-v5}
\end{subfigure}
\hfill
\begin{subfigure}[t]{0.19\linewidth}
    \centering
    \includegraphics[width=0.99\textwidth]{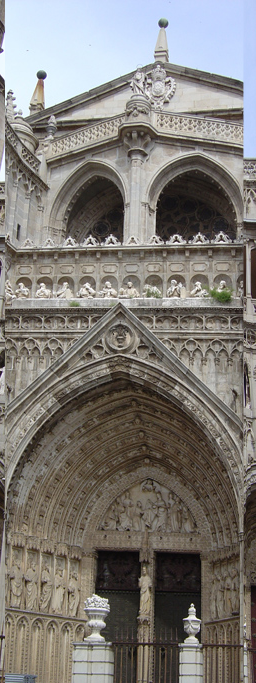}
    \caption{Crossing penalties}\label{fig:strategy-v8}
\end{subfigure}
\hfill
\begin{subfigure}[t]{0.19\linewidth}
    \includegraphics[width=0.99\textwidth]{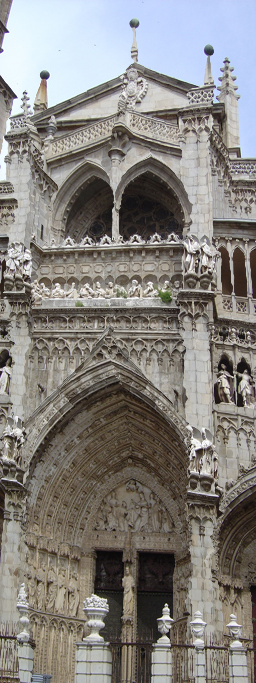}
    \caption{Composite corner search}\label{fig:strategy-v11}
\end{subfigure}
\hfill
\begin{subfigure}[t]{0.19\linewidth}
    \includegraphics[width=0.99\textwidth]{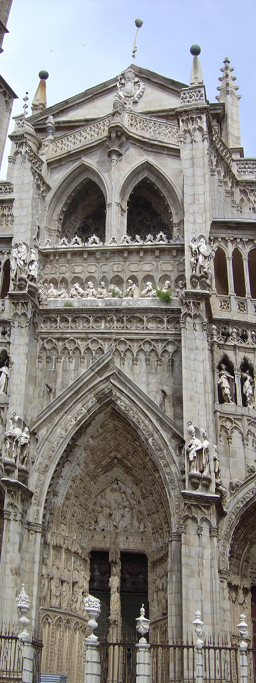}
    \caption{Horizontal-chain linking}\label{fig:strategy-v13}
\end{subfigure}
\caption{Comparison of five policies for constructing and selecting calligraphic cuts. Each result uses the same $512\times683$ input and $256$ top-to-bottom cuts. (a) Tangent tracing with vertical fallback leaves the pointed entrance relatively wide while eroding adjacent structures. (b) Extremum weighting encourages narrowing of the entrance but introduces distortions elsewhere. (c) Crossing penalties discourage estimated geometric damage, but the restricted trajectories remain predominantly vertical. (d) Composite corner search expands the candidate set and incorporates multiscale corner and straightness information, yet visible irregularities remain along the columns. (e) Horizontal-chain linking, reconstructed from the original algorithm, permits long lateral transitions with maximum-gradient chain costs; the entrance apex moves downward while the surrounding architectural details and column boundaries are better retained in this example.}
\label{fig:cut-strategy-comparison}
\end{figure}

The reconstruction of our original MATLAB implementation in Python and its subsequent translation into a browser-based implementation provided an opportunity to reconsider several decisions made during the original research. Instead of initially reproducing every detail of the original algorithm, we investigated alternative policies for constructing and selecting cuts. These experiments were exploratory: successive prototypes combined different modifications, and the resulting comparisons are not a controlled ablation study. Nevertheless, their behavior on the architectural example in Figure~\ref{fig:cut-strategy-comparison} reveals useful differences between the policies. We name each policy according to its principal computational characteristic rather than its internal software version number.

\paragraph{Tangent tracing with vertical fallback.} This policy follows reliable contour directions and uses vertical continuations where the tangent estimate becomes unreliable. Additional preference for straight-edged apex candidates was introduced in the representative prototype. Although the resulting cuts can improve local continuity relative to conventional seams, vertical fallback at nearly horizontal contours substantially restricts lateral mobility. In Figure~\ref{fig:strategy-v4}, the entrance remains comparatively wide and much of the resizing occurs by removing surrounding content.

\paragraph{Extremum weighting.} We next attempted to exploit the theoretical distinction between tangential cuts and cuts through extrema by assigning different weights to cutting types and rewarding detected extrema. This policy encourages cuts through the pointed entrance and produces a narrower arch (Figure~\ref{fig:strategy-v5}). However, the roof and upper architectural contours exhibit unwanted changes. A preference for a locally desirable operation does not ensure that the complete trajectory remains geometrically appropriate elsewhere in the image.

\paragraph{Geometric crossing penalties.} Another family of policies modifies local crossing costs and separates image-content energy from estimated geometric damage. The intention is to discourage oblique crossings while favoring tangential cuts and appropriate transverse cuts. The representative result (Figure~\ref{fig:strategy-v8}) illustrates a limitation of this approach: even an informative cost cannot select a useful trajectory if that trajectory is absent from the candidate graph. The restricted construction still tends to favor nearly vertical paths.

\paragraph{Composite corner search.} We subsequently expanded the search for lateral connections and composite apex candidates, incorporating multiscale corner classification and penalties associated with changes in angle and straightness. These operations increased computational work through repeated neighborhood analysis and segment evaluation. Despite the additional geometric information, the representative result (Figure~\ref{fig:strategy-v11}) did not fully recover the straight column boundaries and characteristic behavior of the original implementation. We did not conduct standardized timing measurements for these prototypes; the computational observation is qualitative.

\paragraph{Horizontal-chain linking.} Finally, we returned to the original construction through its Python reconstruction. Isolated unreliable tangent estimates receive vertical links, whereas consecutive unreliable points are treated collectively as horizontal chains. A chain selects a common successor using the accumulated costs in the next layer; each member receives a local cost equal to the maximum gradient magnitude along its lateral traversal toward that successor. This policy, described in Section~\ref{sec:DCC}, recovers the characteristic behavior observed in the historical results: the pointed entrance becomes narrower and its apex moves downward, while the surrounding reliefs and column boundaries are better retained in this example (Figure~\ref{fig:strategy-v13}).

\subsection{The Geometry of Candidate Cuts versus Energy-Based Selection}

A central lesson from these experiments is that geometric information can be incorporated in two fundamentally different ways. It can determine the admissible connections in the candidate graph, or it can modify the cost assigned to connections that already exist. The latter cannot compensate for the absence of a geometrically useful connection. In particular, increasing the penalty for an oblique crossing may discourage that crossing, but cannot create a contour-following path that was excluded during graph construction. This explains why the theoretical enlargement of the family of admissible trajectories must be accompanied by a practical construction that exploits its flexibility.

Horizontal chains are especially significant in this respect. The term horizontal describes the arrangement of unreliable samples, not an exactly horizontal cutting segment. A connection across a chain advances by one row even when its horizontal displacement is large. As established in Section~\ref{sec:theory}, a unit-width segment of length $L$ has perpendicular thickness $1/L$ and removes unit area. Summing the unweighted gradient magnitudes of all laterally traversed pixels would generally introduce a preference for shorter connections even though the removed area is unchanged. The original maximum-gradient rule avoids this particular length-dependent accumulation while retaining sensitivity to strong gradients encountered along the connection. It is not an exact area integral and may overemphasize an isolated strong gradient. Its effectiveness should therefore be understood in conjunction with the construction of the candidate graph, rather than as a universally optimal energy functional.

The chain exit is selected using the already accumulated cost in the next layer, so candidate construction and selection are not entirely independent. Nevertheless, the distinction between generating useful connections and evaluating them remains valuable. The original algorithm combines relatively inexpensive geometric construction with a simple selection criterion. The reconstruction experiments suggest that this combination can be more effective than adding elaborate geometric penalties to a more restrictive graph. They do not establish that either the maximum-gradient rule or the chain construction alone accounts for the observed improvement. A controlled comparison that varies each component independently would help determine their individual contributions.

\subsection{Geometric Preservation and Changes in Shape Dimensions}

Calligraphic cutting can be viewed as an operation performed by hypothetical calligraphic scissors: the retained portions are translated and rejoined rather than continuously stretched or compressed. In the ideal continuous model, translation preserves the intrinsic geometry of retained portions exactly. The important geometric question is therefore what happens where content is removed and new joins are created. A change in the size of a feature is not necessarily equivalent to a loss of its characteristic geometry. For instance, an appropriately aligned cut can lower an existing straight-edged pointed extremum without changing its incident slopes or included angle. By contrast, a cut through a smoothly curved extremum can introduce a new corner, and an unmatched crossing can introduce a positional mismatch.

These distinctions help explain why tangential cutting is not always preferable to perpendicular cutting. A tangential cut may erode the selected region even when the local reconstructed contour retains its differential geometry. An aligned transverse cut through a straight boundary or an existing piecewise-linear corner can instead change the dimensions of a feature without changing the relevant directions or angles. The choice between the two depends on which geometric properties are important and which side of the contour supplies removable material. Signed curvature and sidedness provide useful local information, but neither alone guarantees that a finite-width strip avoids other features.

The architectural example makes these issues visible because straight columns, pointed arches, and reliefs coexist within a single image. The desired behavior is not merely to avoid all strong gradients: once homogeneous corridors are exhausted, some high-gradient boundaries must be affected. A cut that modifies an existing sharp feature in a geometrically consistent manner may be preferable to one that repeatedly erodes its surroundings. Conversely, preservation of an arch's local tangent directions does not guarantee preservation of symmetry or global proportions. Such global characteristics may be particularly important for circular objects, faces, and other familiar shapes.

\subsection{Discretization and Accumulation of Geometric Error}

The exact geometric statements in Section~\ref{sec:theory} concern ideal continuous interfaces. The numerical algorithm operates on a piecewise-constant image representation, estimates directions from sampled gradients, and constructs piecewise-linear medial axes. Although area-weighted resampling is exact for the chosen piecewise-constant model and cut geometry, the resulting pixel averages do not preserve the entire continuous signal. Repeated reconstruction of the image from these averages can introduce smoothing and alter subsequent gradient estimates. Candidate merging and the use of finite row increments can also perturb the desired contour-following trajectories.

Nearly horizontal boundaries are a particularly instructive example. A sampled oblique line may contain a staircase of horizontal portions, which can be treated as suitable locations for transverse cutting. Repeated removal of these portions can change the observed slope of the underlying line, even though an exactly horizontal continuous boundary would remain horizontal. Thus the geometric classification is not an exact classification of the underlying scene when it is inferred from raster samples. Better subpixel contour estimation, more accurate integration of tangent directions, and representations that retain information across successive cuts may reduce these errors. These are possible improvements, not properties established by the present implementation.

\subsection{Limitations}

Although calligraphic cutting is designed to preserve local geometric properties, such preservation does not necessarily imply global geometric consistency. The method constructs cutting trajectories using local differential information without explicitly identifying objects or their spatial relationships. Consequently, spatially separated portions of the same geometric structure may undergo different cumulative translations during successive cutting operations.

\begin{figure}[htbp]
\centering
\begin{subfigure}[t]{0.16\linewidth}
    \centering
    \includegraphics[width=0.99\textwidth]{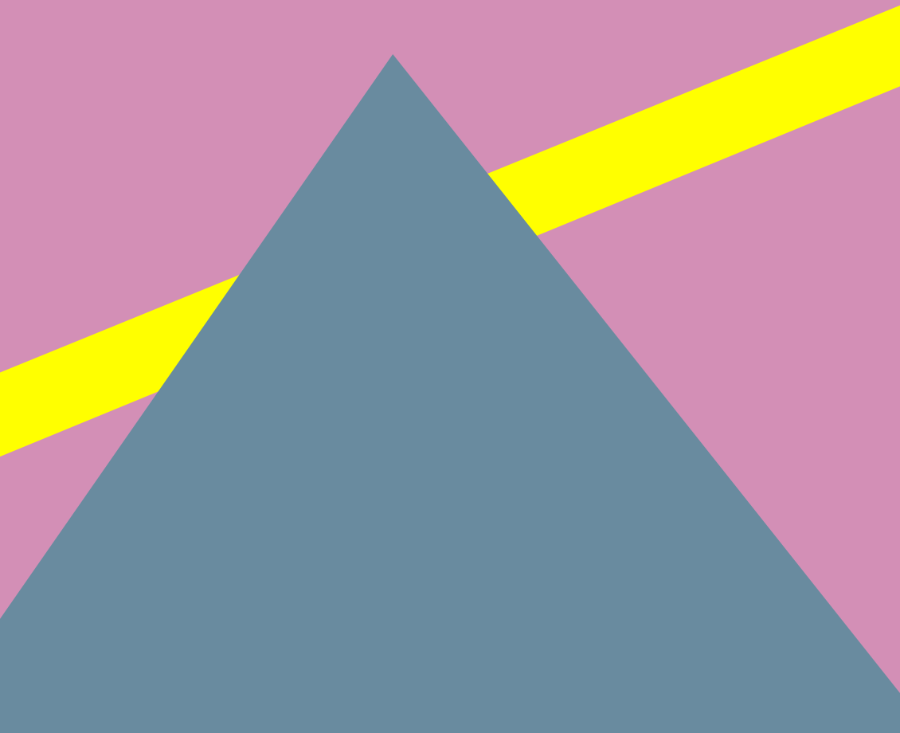}
    \caption{Original}\label{fig:L0}
\end{subfigure}
\hfill
\begin{subfigure}[t]{0.14\linewidth}
    \centering
    \includegraphics[width=0.99\textwidth]{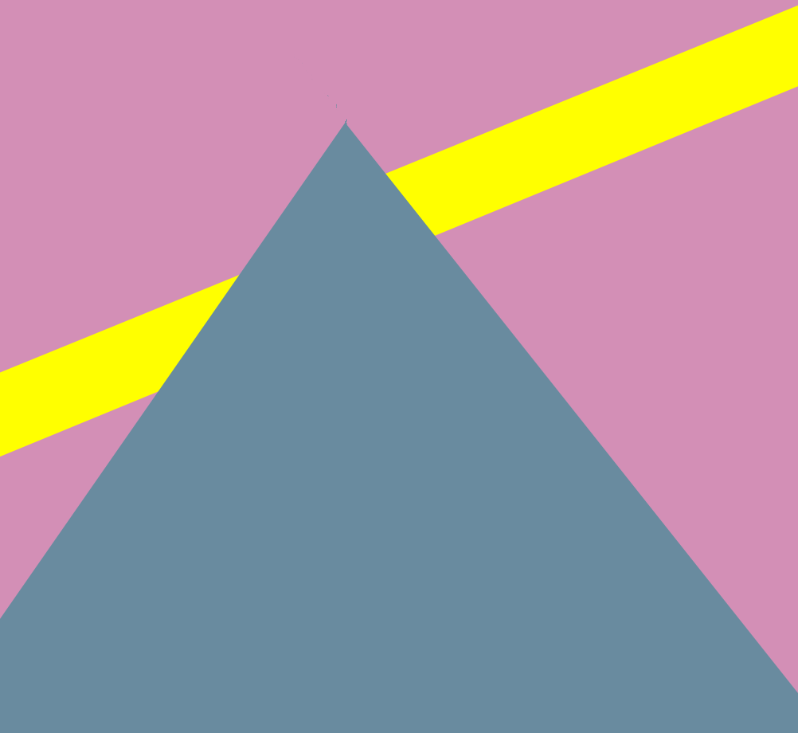}
    \caption{90\%}\label{fig:L1}
\end{subfigure}
\hfill
\begin{subfigure}[t]{0.126\linewidth}
    \centering
    \includegraphics[width=0.99\textwidth]{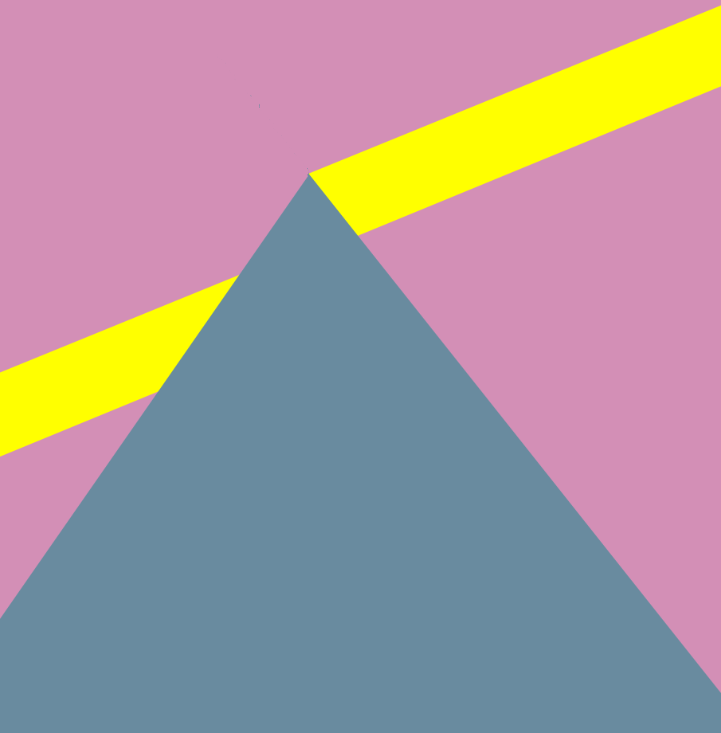}
    \caption{80\%}\label{fig:L2}
\end{subfigure}
\hfill
\begin{subfigure}[t]{0.117\linewidth}
    \centering
    \includegraphics[width=0.99\textwidth]{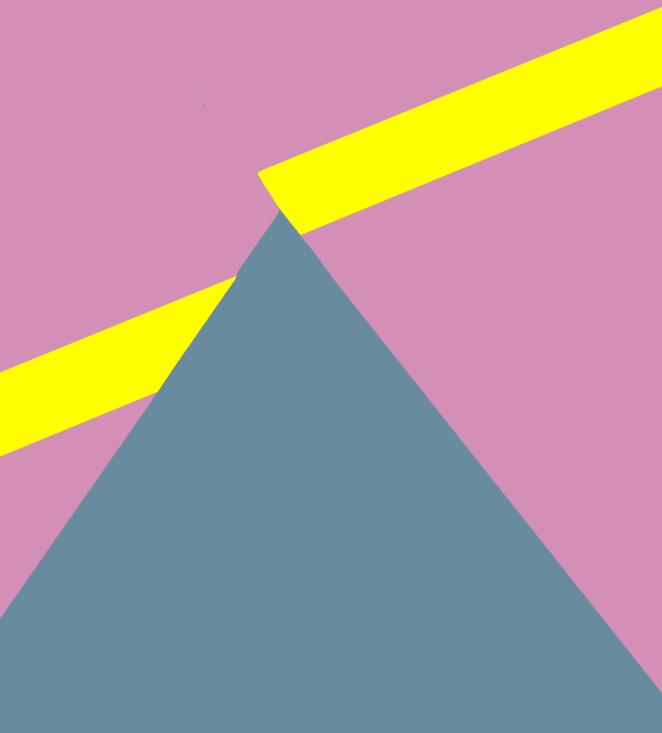}
    \caption{70\%}\label{fig:L3}
\end{subfigure}
\hfill
\begin{subfigure}[t]{0.107\linewidth}
    \centering
    \includegraphics[width=0.99\textwidth]{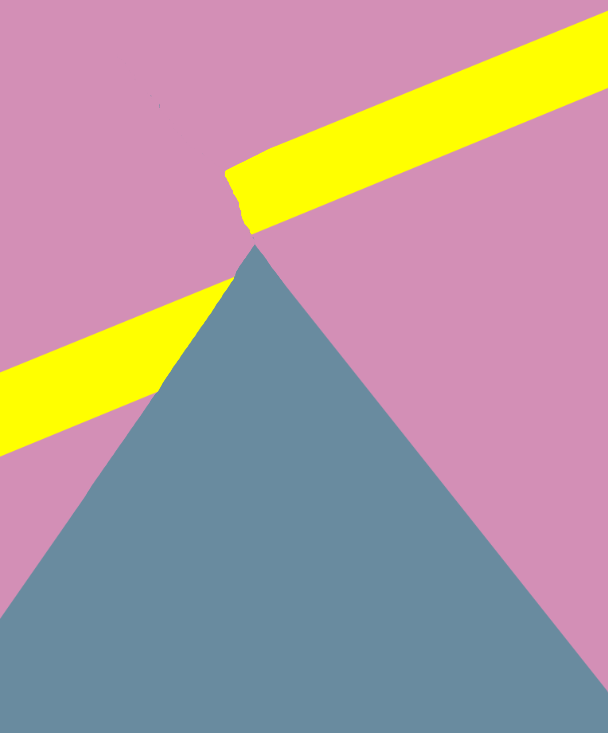}
    \caption{60\%}\label{fig:L4}
\end{subfigure}
\hfill
\begin{subfigure}[t]{0.098\linewidth}
    \centering
    \includegraphics[width=0.99\textwidth]{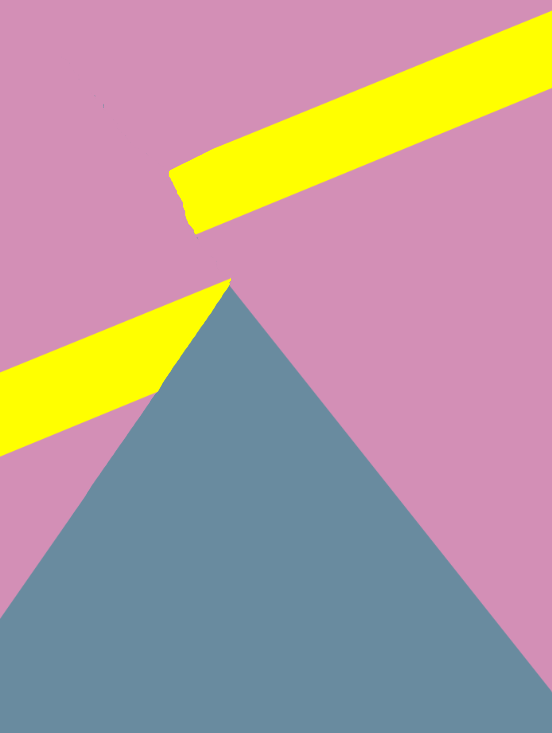}
    \caption{50\%}\label{fig:L5}
\end{subfigure}
\hfill
\begin{subfigure}[t]{0.07125\linewidth}
    \centering
    \includegraphics[width=0.99\textwidth]{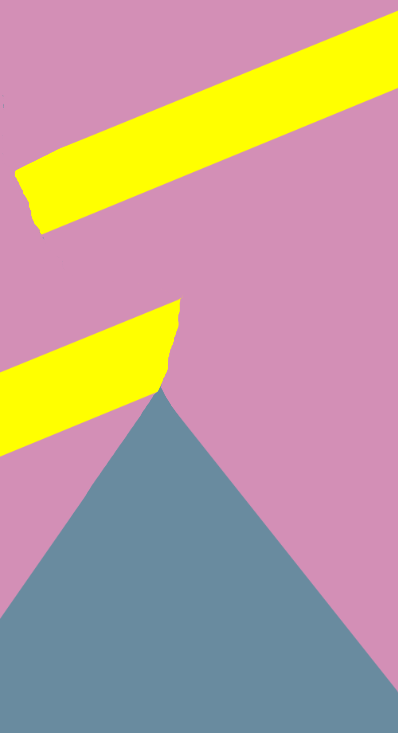}
    \caption{}\label{fig:L6}
\end{subfigure}
\hfill
\begin{subfigure}[t]{0.0525\linewidth}
    \centering
    \includegraphics[width=0.99\textwidth]{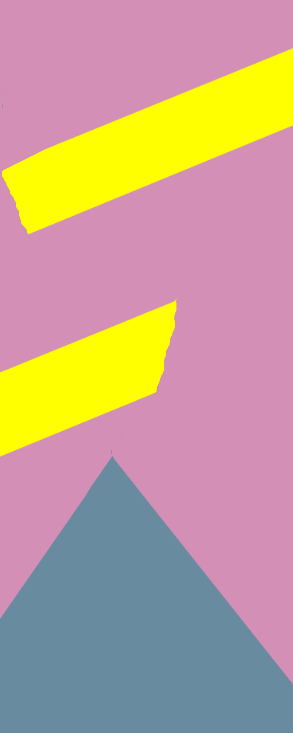}
    \caption{}\label{fig:L7}
\end{subfigure}
\hfill
\begin{subfigure}[t]{0.040\linewidth}
    \centering
    \includegraphics[width=0.99\textwidth]{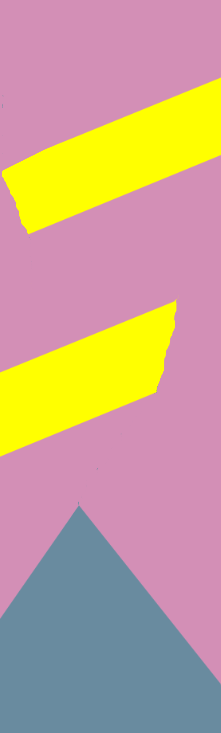}
    \caption{}\label{fig:L8}
\end{subfigure}
\hfill
\begin{subfigure}[t]{0.030\linewidth}
    \centering
    \includegraphics[width=0.99\textwidth]{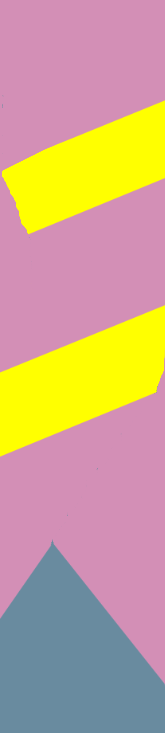}
    \caption{}\label{fig:L9}
\end{subfigure}
\hfill
\caption{An example illustrating the distinction between local geometric preservation and global geometric consistency: (a) the original synthetic image containing a triangular shape that partially occludes a diagonal beam; (b-j), the results of successive calligraphic cutting operations from $90\%$ to $10\%$. Although the characteristic geometry of the triangle is largely preserved, the two visible portions of the beam lose their global alignment and implied continuity.}
\label{fig:global_consistency_limitation}
\end{figure}

Figure~\ref{fig:global_consistency_limitation} illustrates this limitation using a synthetic image in which a triangular shape partially occludes a diagonal beam. Although calligraphic cutting largely preserves the straight boundaries and sharp apex of the triangle, the two visible portions of the beam become misaligned. Their individual geometric characteristics are largely retained, but their global collinearity and implied continuity behind the occluding shape are lost.

Addressing this limitation would require additional nonlocal constraints capable of establishing geometric relationships between spatially separated image features. Such constraints could incorporate collinearity, symmetry, parallelism, connectivity, and occlusion relationships into the construction or selection of cutting trajectories. Developing a computationally efficient framework that combines local calligraphic cutting with global geometric constraints constitutes an interesting direction for future research.

\subsection{Evaluation, Limitations, and Practical Deployment}

Our primary objective is to characterize the geometry of cutting and demonstrate its computational consequences, rather than establish a universal ranking of retargeted images. Mathematical analysis establishes geometric properties under stated assumptions; comparative images allow readers to examine how well the numerical implementation approximates those properties. Perceptual studies would address the separate question of which results viewers prefer. The historical comparisons and the reconstruction experiments provide visual evidence, but we have not measured angular error, straightness error, or perceptual preference systematically across the benchmark. Synthetic shapes with known slopes, angles, and curvature would provide a useful basis for quantitative evaluation of the implementation, while perceptual studies could examine the relevance of these properties for particular applications.

The algorithm does not require a trained network, semantic segmentation, or a user-specified saliency map. This simplicity is useful for deploying the method directly in a browser and for examining the effects of individual successive cuts. However, a browser implementation does not by itself establish suitability for all responsive layouts or real-time performance at arbitrary resolutions. Extreme resizing can exhaust accessible homogeneous corridors, remove important content, alter global proportions, or accumulate numerical artifacts. Optional user constraints, semantic importance estimates, hybrid resizing operations, or more accurate geometric costs could be useful in such cases. The reconstruction experiments caution against introducing these mechanisms without also examining how they affect candidate construction and computational expense.

The public Python implementation and the browser-based reconstruction provide complementary means of inspecting the algorithm. Readers can compare the historical examples with newly generated results and explore cases not selected by the authors. This is particularly useful for a retrospective study: the historical comparisons document the original research, whereas the software enables further examination of its limitations and possibilities in contemporary computing environments.

\subsection{Conclusion}

We have revisited calligraphic cutting as a continuous-domain generalization of seam carving, documenting the original research and its algorithmic reconstruction. Strict directional monotonicity guarantees a single cutting interval at each scanline, while the constant horizontal width gives invariant removed area and allows the perpendicular thickness of a linear segment to decrease as its length increases. The retained portions undergo translations, and the geometry of their joins determines which characteristic boundary properties are preserved. This formulation explains how non-intersecting, tangential, and appropriately aligned transverse cuts can change image dimensions without necessarily introducing new geometric discontinuities.

The recent reconstruction has also clarified a computational aspect of the original method: the construction of flexible composite trajectories, particularly the treatment of horizontal chains, is central to exploiting the geometric freedom of calligraphic cuts. Our exploratory comparisons show that additional geometric penalties and more complex searches did not consistently improve the architectural example. This observation motivates further investigation of simple geometry-guided candidate construction before increasing the sophistication of energy-based selection. By documenting the theory, algorithms, historical comparisons, and reconstructed implementations, we hope to make this approach available for independent evaluation and further development.

\section*{Software Availability}

The reconstructed Python implementation is publicly available at \url{https://github.com/frankwings/CalligraphicCut}. A standalone browser-based implementation has also been developed to support interactive experimentation with calligraphic cutting and comparison with conventional seam carving without installing additional software.

% Add the public browser implementation URL here once hosting is confirmed.

\section*{Disclosure of AI Assistance}

The original research, algorithm, and historical experimental results were developed by the authors in 2012--2013, independently of generative AI. During preparation of this retrospective manuscript, OpenAI's ChatGPT was used to assist with manuscript organization, language editing, literature exploration, mathematical exposition and formulation of proofs, and development and refinement of the browser-based software and exploratory computational experiments. The authors are responsible for verifying the mathematical arguments, software behavior, bibliographic information, and scientific claims, and for the final content of the manuscript.

\bibliographystyle{plainnat}
\bibliography{references}

\appendix 
\section{Extended Comparative Evaluation Using RetargetMe Images}
\label{sec:extended_comparisons}

This appendix presents an extended collection of comparative image retargeting results generated during our original research in 2012--2013. The purpose of including these historical comparisons is to document the behavior of calligraphic cutting across a diverse collection of images and resizing ratios. These results should be interpreted in the context of the image retargeting methods available at the time of the original study. They provide a publicly inspectable collection of comparative evidence for independent geometric and perceptual assessment, rather than a comparison against contemporary state-of-the-art methods.

\paragraph{Reading the comparison panels.} The original image appears at the top of each panel, followed by the available results of shift-map, seam carving, streaming-video retargeting, and calligraphic cutting in a two-by-two arrangement. The comparison images and method labels are retained from our historical collection based on RetargetMe \citep{Rubinstein2010,RetargetMeWebsite}. Missing panels indicate that the corresponding result was unavailable in the archived material. The comparisons are most informative when the reader examines the original and retargeted images together, distinguishing changes in the dimensions of a feature from changes in its characteristic geometry, and distinguishing both from the complete removal of depicted content.

\begin{figure}[htbp!]
\centering
    \includegraphics[width=0.99\textwidth]{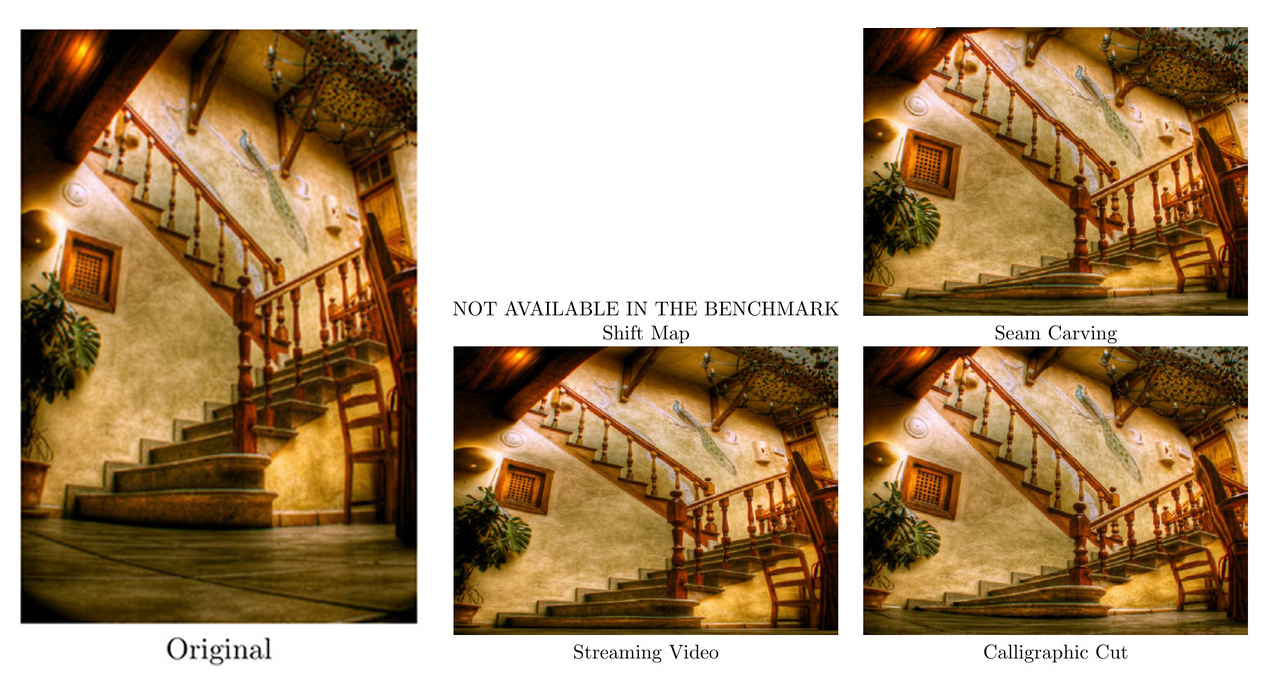}
\caption{RetargetMe benchmark image ``stair'' resized to approximately 50\% of its original height.}
\label{fig:page17}
\end{figure}

\begin{figure}[htbp!]
\centering
    \includegraphics[width=0.80\textwidth]{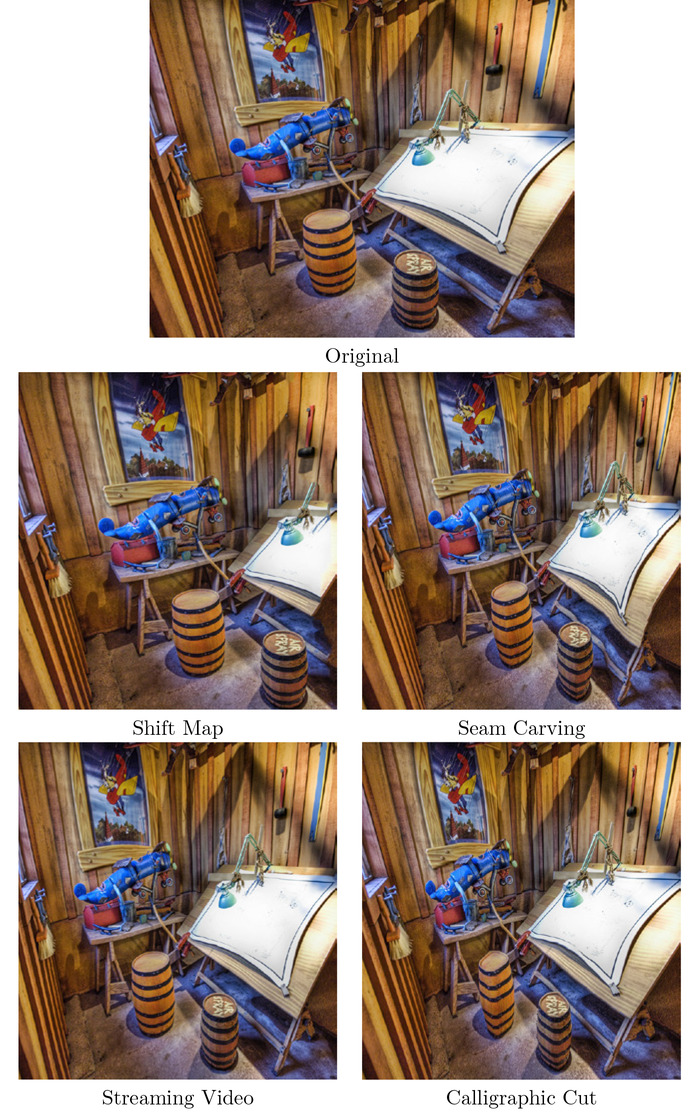}
\caption{RetargetMe benchmark image ``ArtRoom'' resized to 75\% of its original width.}
\label{fig:page2}
\end{figure}

\begin{figure}[htbp!]
\centering
    \includegraphics[width=0.80\textwidth]{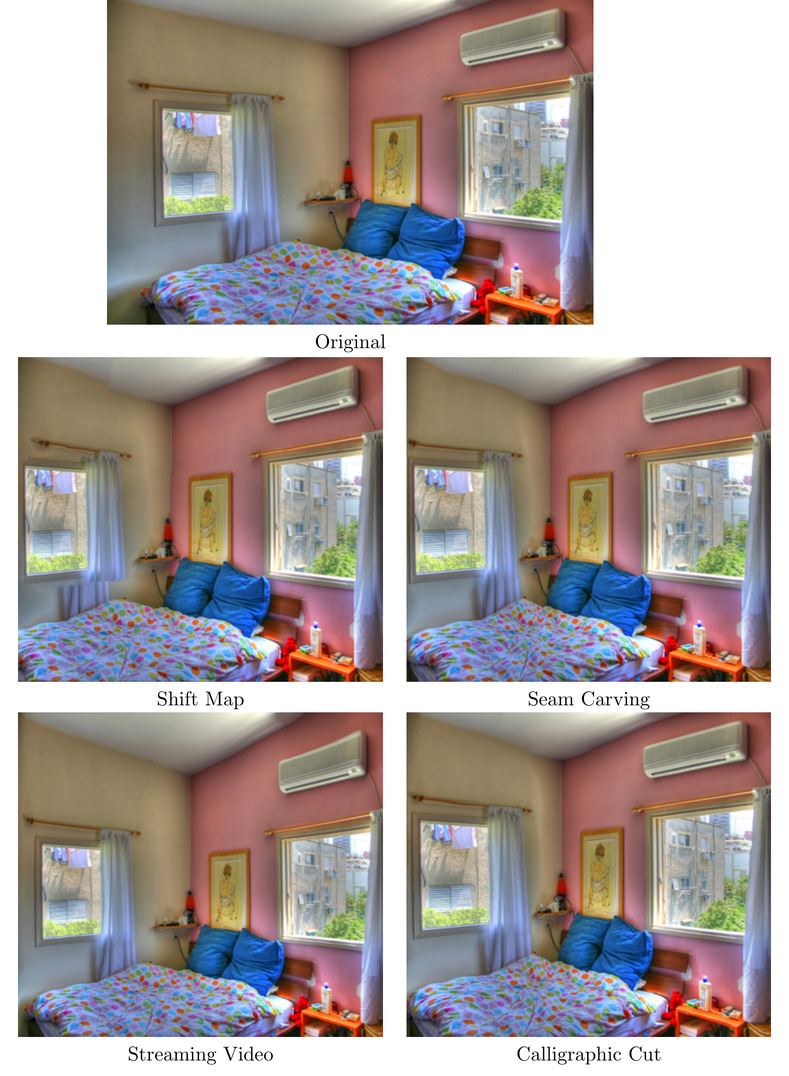}
\caption{RetargetMe benchmark image ``BedRoom'' resized to 75\% of its original width.}
\label{fig:page3}
\end{figure}

\begin{figure}[htbp!]
\centering
    \includegraphics[width=0.80\textwidth]{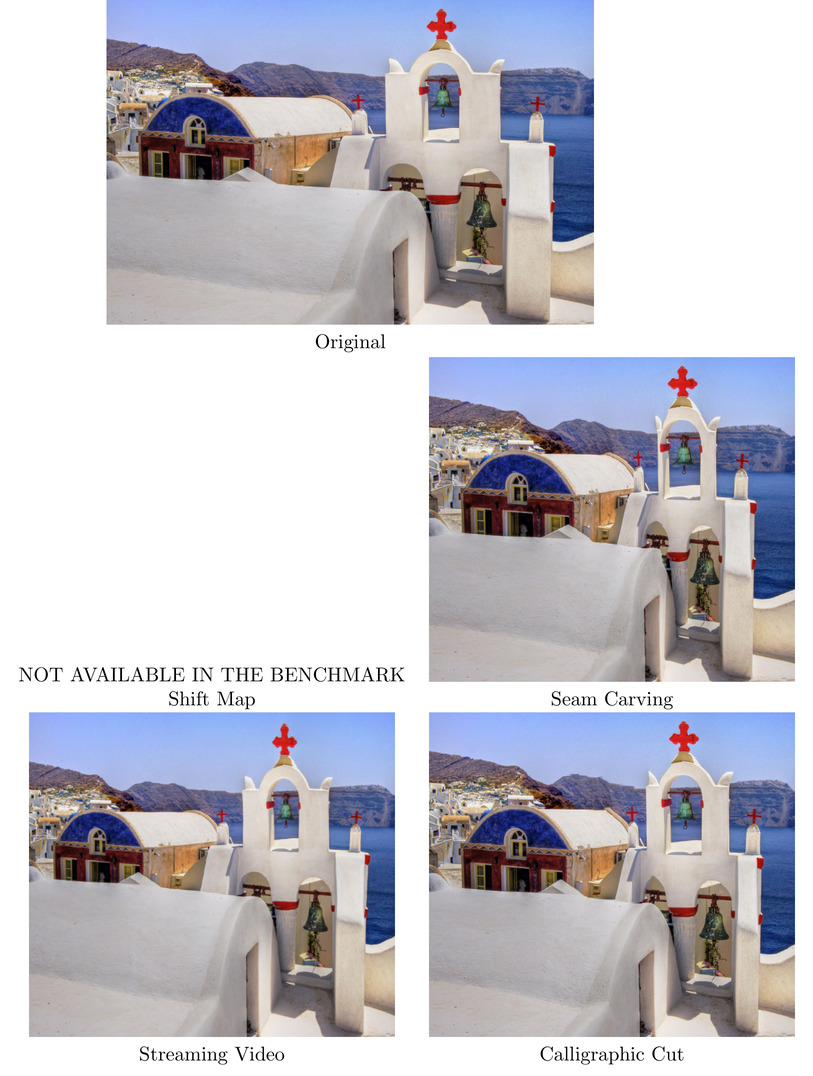}
\caption{RetargetMe benchmark image ``bells'' resized to approximately 75\% of its original width.}
\label{fig:page4}
\end{figure}

\begin{figure}[htbp!]
\centering
    \includegraphics[width=0.70\textwidth]{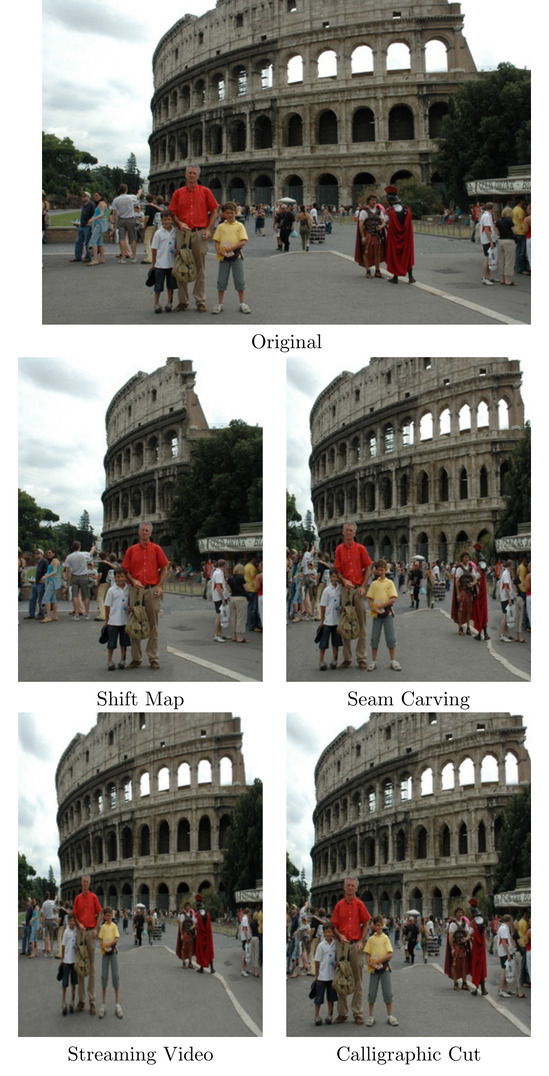}
\caption{RetargetMe benchmark image ``colosseum'' resized to approximately 50\% of its original width.}
\label{fig:page5}
\end{figure}

\paragraph{Architecture and interior spaces.} Architectural images offer particularly useful examples because they contain straight edges, corners, curved boundaries, and recognizable spatial relationships. In the ArtRoom and BedRoom examples (Figures~\ref{fig:page2} and~\ref{fig:page3}), the boundaries of furniture, windows, walls, and other interior elements provide references for examining local geometric changes. In the bells and colosseum examples (Figures~\ref{fig:page4} and~\ref{fig:page5}), the building silhouettes, arches, and repeated architectural elements make differences in the distribution of removed content visible. The colosseum comparison is especially instructive because the shift-map result retains a different portion of the building from the other results. The stair example (Figure~\ref{fig:page17}) illustrates the additional difficulty of vertical reduction in an image containing several intersecting oblique structures. These examples complement the pointed entrance example in the main manuscript, but should not be interpreted as evidence that every architectural boundary is preserved exactly.

\begin{figure}[htbp!]
\centering
    \includegraphics[width=0.70\textwidth]{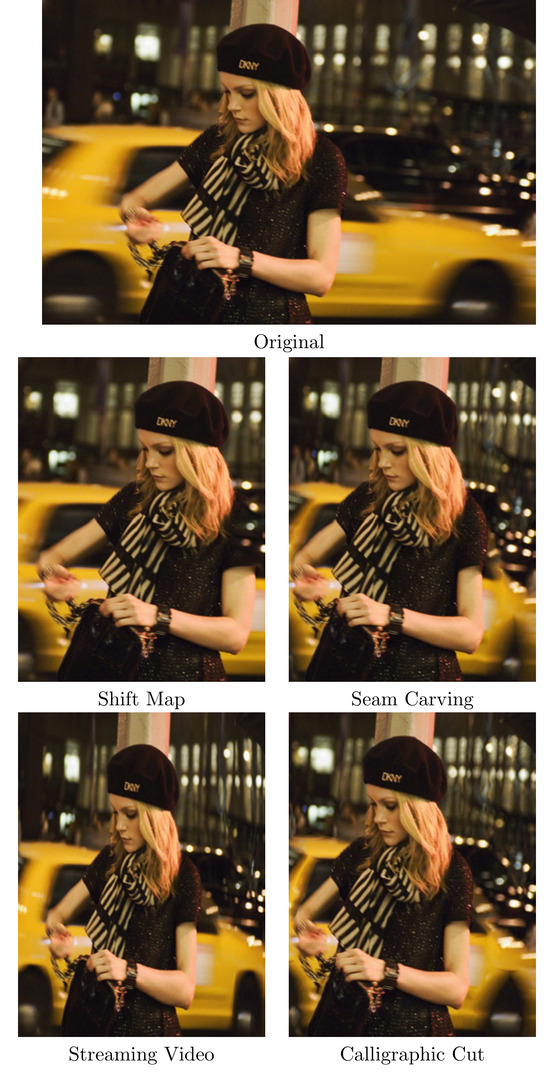}
\caption{RetargetMe benchmark image ``DKNYgirl'' resized to 50\% of its original width.}
\label{fig:page9}
\end{figure}

\begin{figure}[htbp!]
\centering
    \includegraphics[width=0.80\textwidth]{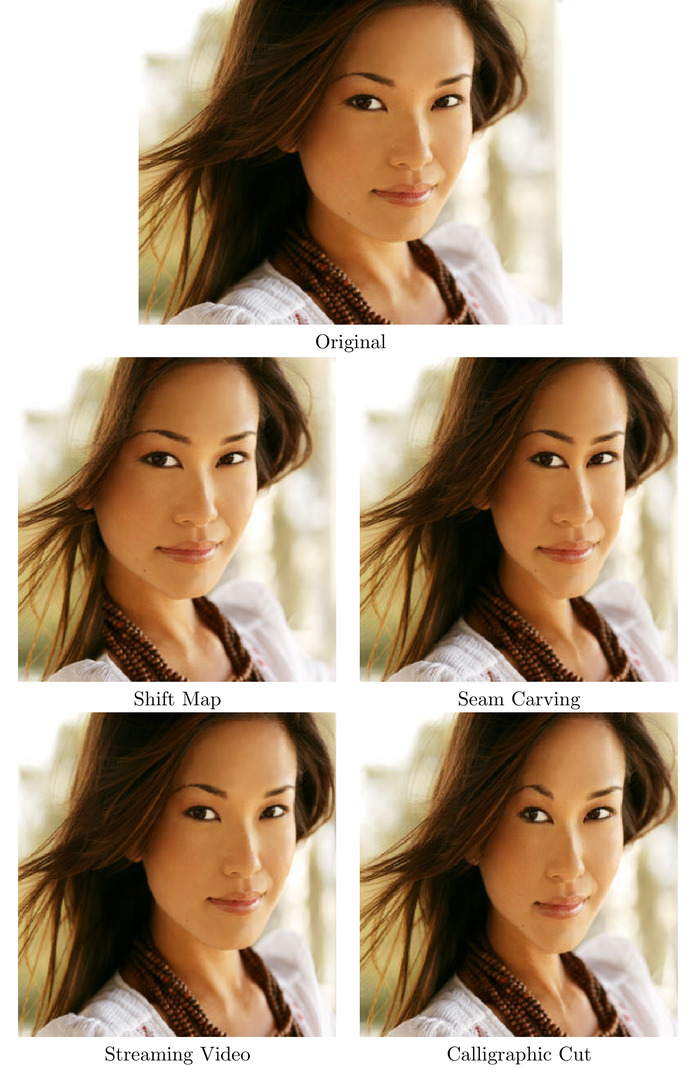}
\caption{RetargetMe benchmark image ``face'' resized to approximately 75\% of its original width. Shift-map removes part of the back of the head, whereas calligraphic cutting preserves a recognizable head silhouette.}
\label{fig:page10}
\end{figure}

\begin{figure}[htbp!]
\centering
    \includegraphics[width=0.60\textwidth]{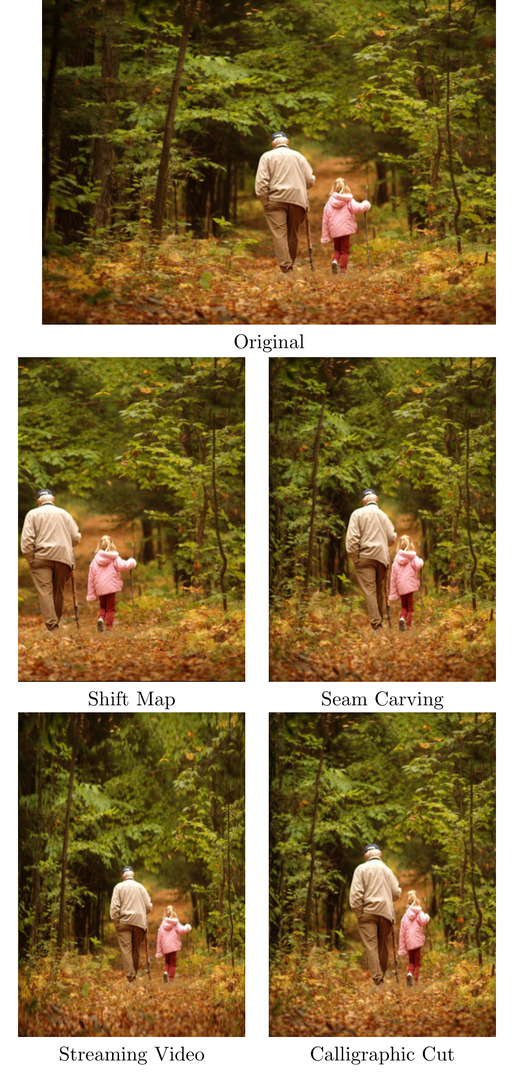}
\caption{RetargetMe benchmark image ``family'' resized to 50\% of its original width.}
\label{fig:page11}
\end{figure}

\begin{figure}[htbp!]
\centering
    \includegraphics[width=0.70\textwidth]{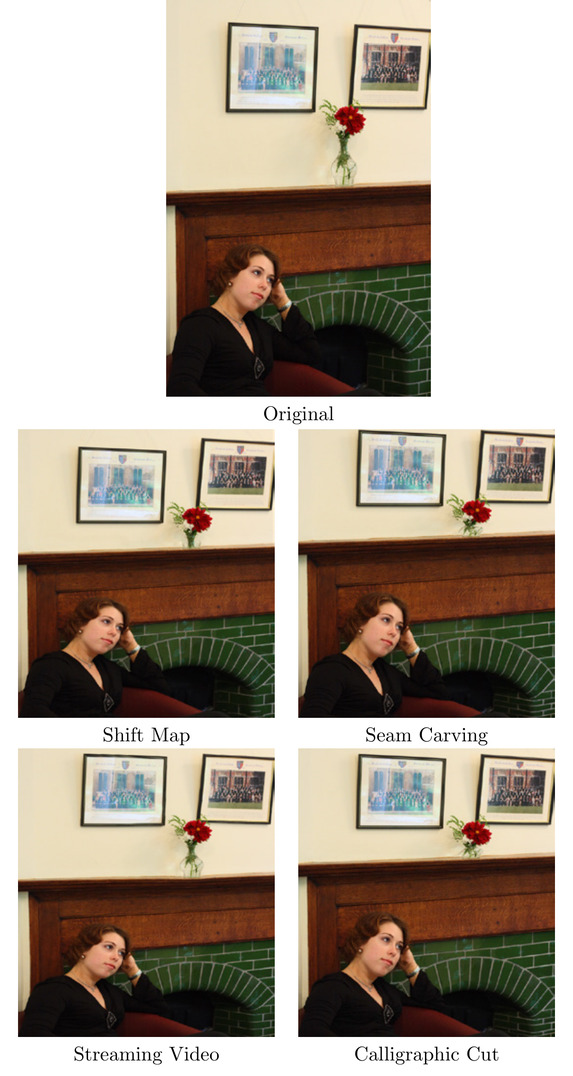}
\caption{RetargetMe benchmark image ``Woman'' resized to 75\% of its original height.}
\label{fig:page22}
\end{figure}

\paragraph{Human figures and familiar objects.} The preservation of local boundary geometry does not necessarily preserve the proportions of familiar objects. In the face example (Figure~\ref{fig:page10}), the relative dimensions of facial features and the silhouette of the head are important in addition to local contour continuity. The DKNYgirl, family, and Woman examples (Figures~\ref{fig:page9}, \ref{fig:page11}, and~\ref{fig:page22}) illustrate different relationships between people and their surroundings. In the family example, the position and relative prominence of the two figures change differently across the methods. In the Woman example, the picture frames and fireplace provide geometric references in addition to the human figure. Such images illustrate why the relative importance of dimensional changes, removal of background content, and changes in composition depends on the intended application.

\begin{figure}[htbp!]
\centering
    \includegraphics[width=0.80\textwidth]{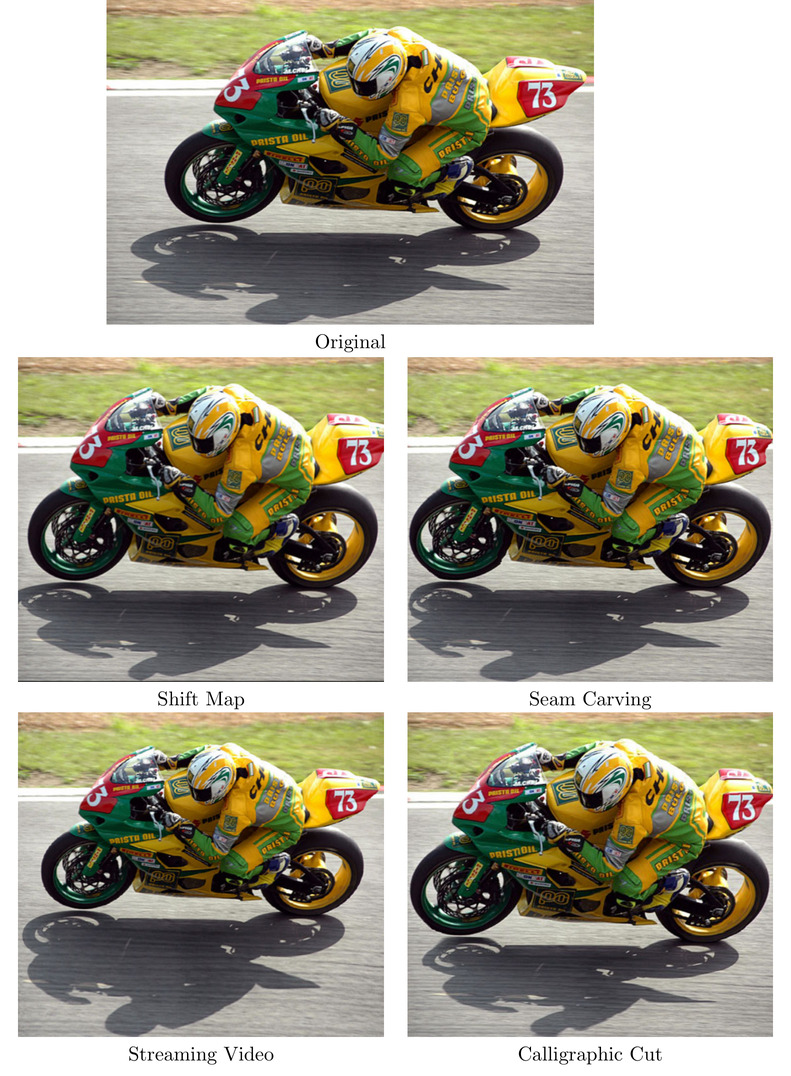}
\caption{RetargetMe benchmark image ``bike'' resized to approximately 75\% of its original width.}
\label{fig:page6}
\end{figure}

\begin{figure}[htbp!]
\centering
    \includegraphics[width=0.60\textwidth]{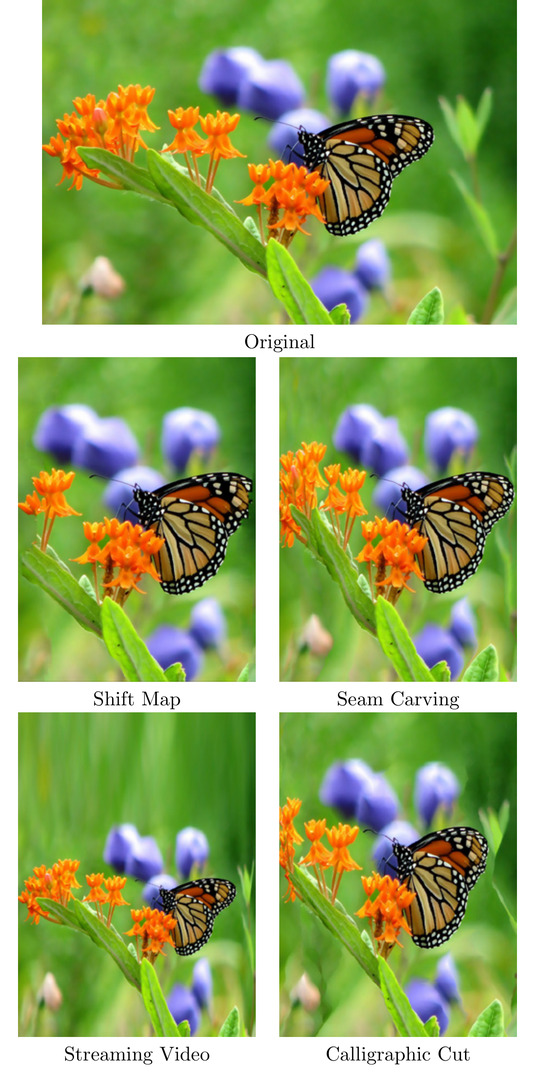}
\caption{RetargetMe benchmark image ``butterfly'' resized to approximately 50\% of its original width.}
\label{fig:page8}
\end{figure}

\begin{figure}[htbp!]
\centering
    \includegraphics[width=0.75\textwidth]{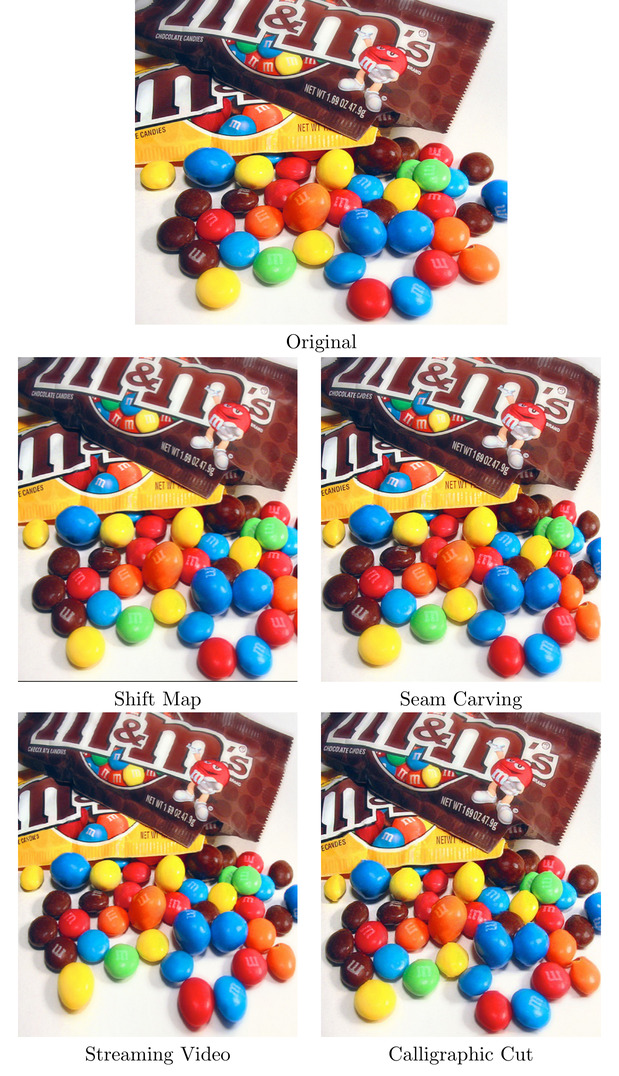}
\caption{RetargetMe benchmark image ``mnm'' resized to approximately 75\% of its original width.}
\label{fig:page14}
\end{figure}

\begin{figure}[htbp!]
\centering
    \includegraphics[width=0.80\textwidth]{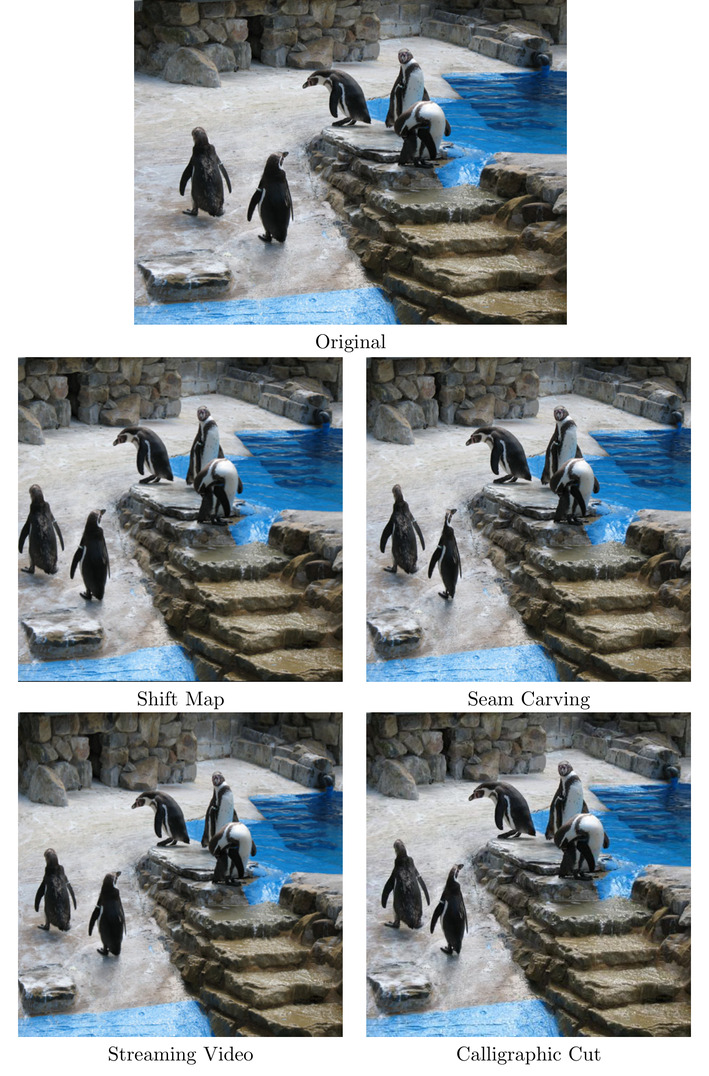}
\caption{RetargetMe benchmark image ``penguins'' resized to 75\% of its original width.}
\label{fig:page15}
\end{figure}

\begin{figure}[htbp!]
\centering
    \includegraphics[width=0.80\textwidth]{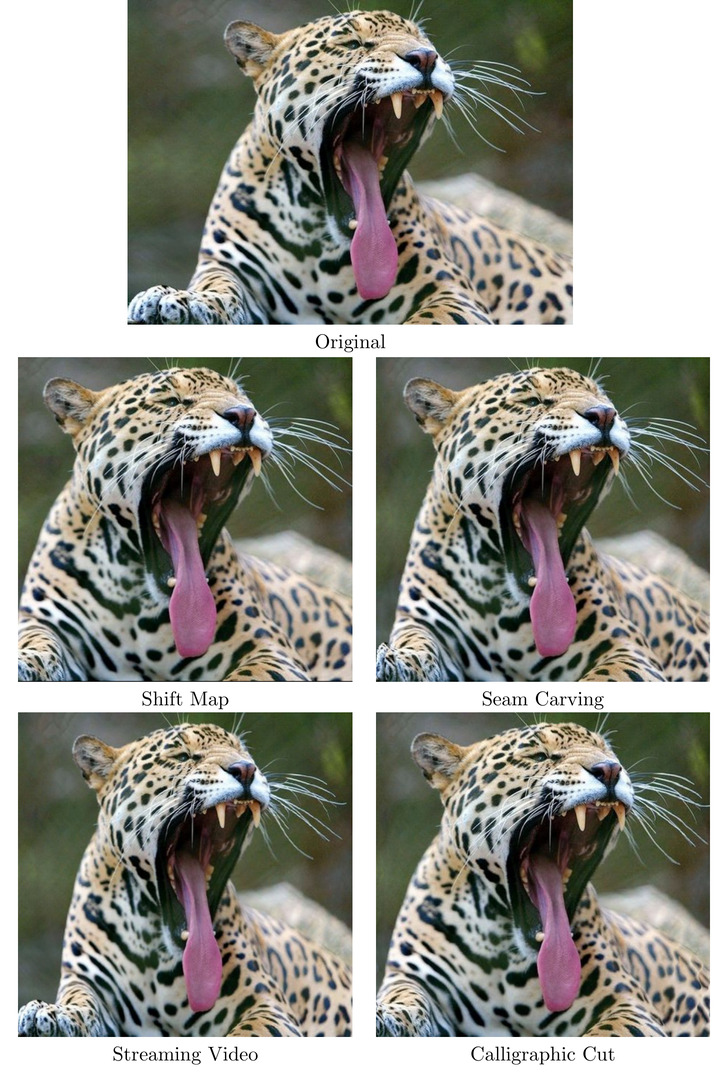}
\caption{RetargetMe benchmark image ``tiger'' resized to 75\% of its original width.}
\label{fig:page19}
\end{figure}

\paragraph{Curved boundaries and repeated objects.} The bike, butterfly, mnm, penguins, and tiger examples (Figures~\ref{fig:page6}, \ref{fig:page8}, \ref{fig:page14}, \ref{fig:page15}, and~\ref{fig:page19}) contain recognizable curved silhouettes and, in some cases, repeated elements. In the butterfly comparison, the apparent size and proportions of the butterfly differ among the results. In the candy and penguin examples, the reader can examine both the shape of individual objects and the changes in their relative positions. These are distinct geometric questions: even when individual retained features undergo translations, the distances between features on opposite sides of a cut may change. Moreover, smoothly curved boundaries can acquire new corners when suitable low-energy corridors are exhausted. The motorcycle and spotted-cat examples are useful reminders that preserving a recognizable silhouette is not equivalent to preserving all its original geometric proportions.

\begin{figure}[htbp!]
\centering
    \includegraphics[width=0.70\textwidth]{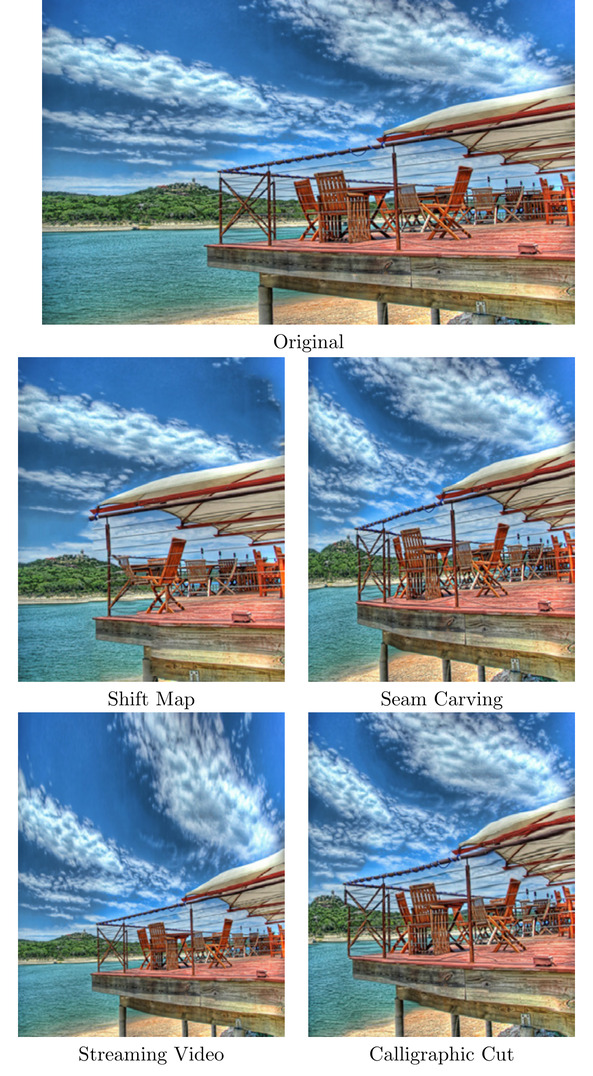}
\caption{RetargetMe benchmark image ``Deck'' resized to 50\% of its original width.}
\label{fig:page7}
\end{figure}

\begin{figure}[htbp!]
\centering
    \includegraphics[width=0.80\textwidth]{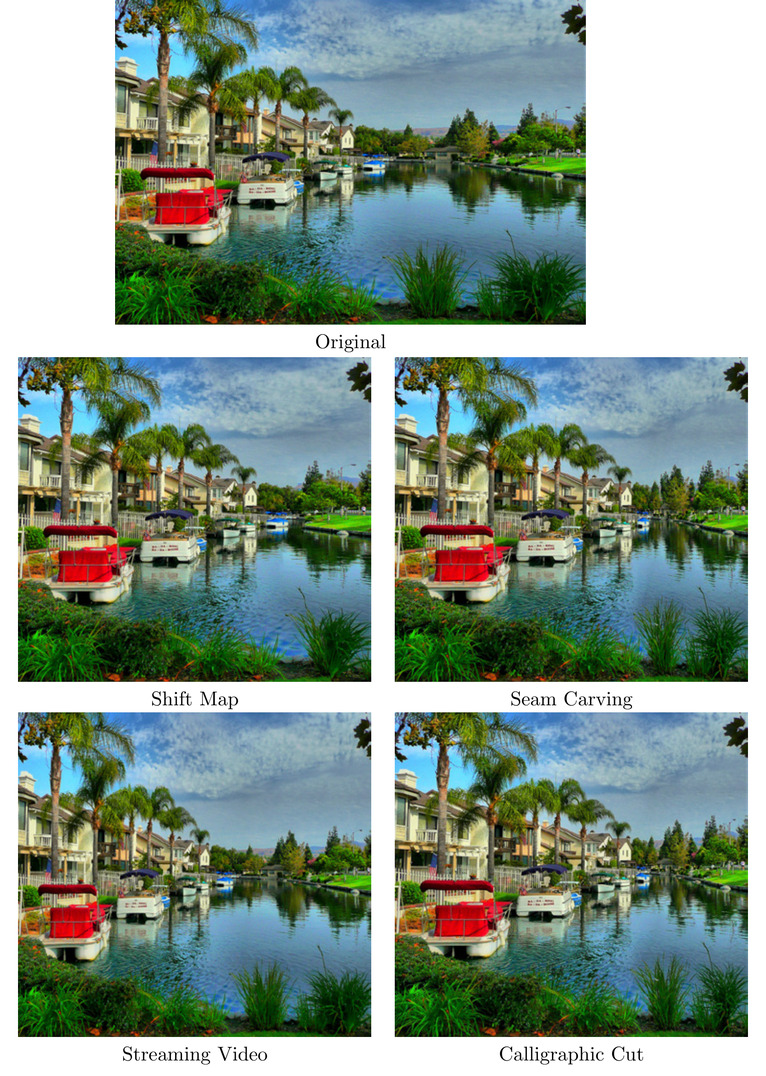}
\caption{RetargetMe benchmark image ``LakeVillage'' resized to 75\% of its original width.}
\label{fig:page12}
\end{figure}

\begin{figure}[htbp!]
\centering
    \includegraphics[width=0.60\textwidth]{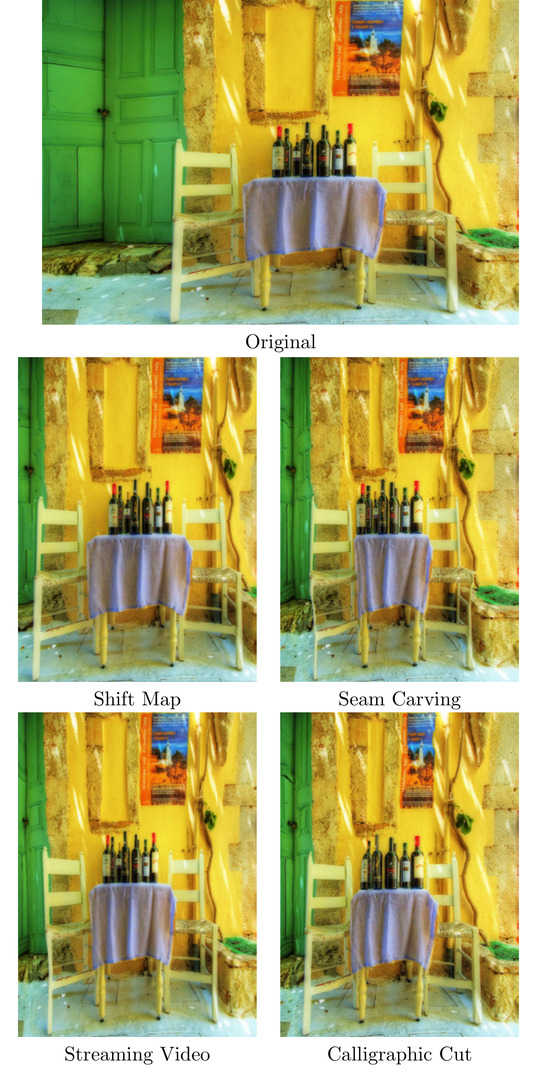}
\caption{RetargetMe benchmark image ``greek wine'' resized to 50\% of its original width.}
\label{fig:page13}
\end{figure}

\begin{figure}[htbp!]
\centering
    \includegraphics[width=0.80\textwidth]{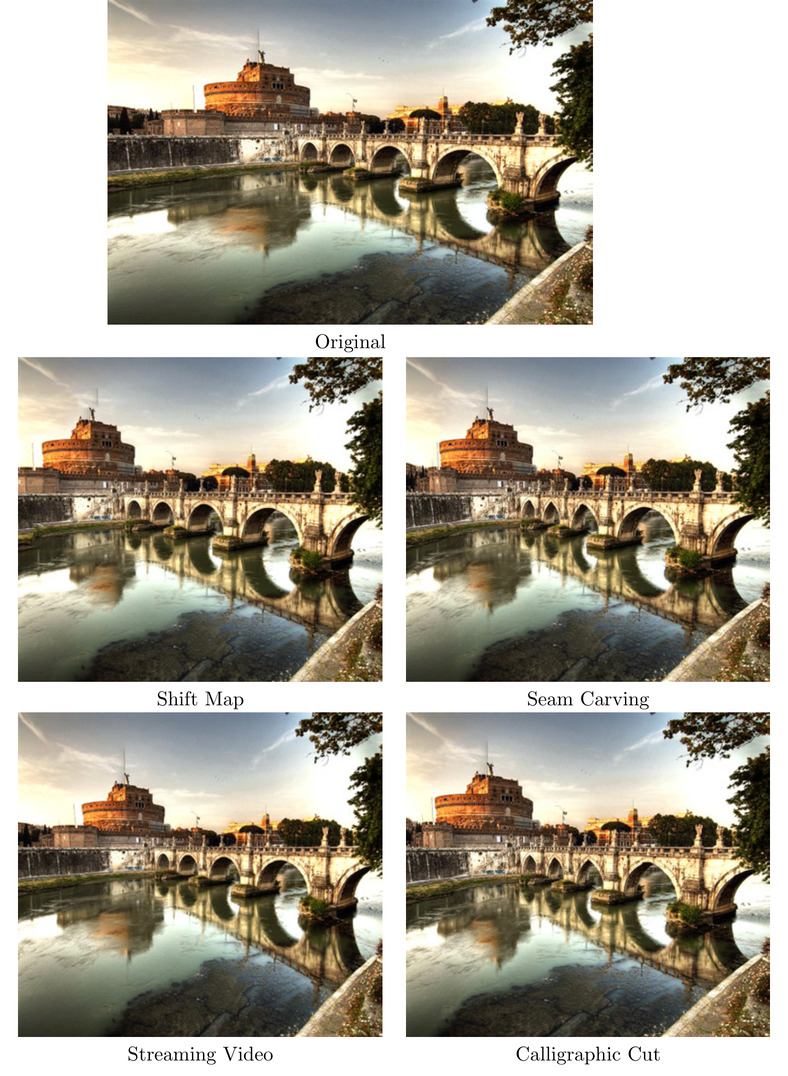}
\caption{RetargetMe benchmark image ``SetAngle'' resized to 75\% of its original width.}
\label{fig:page16}
\end{figure}

\begin{figure}[htbp!]
\centering
    \includegraphics[width=0.80\textwidth]{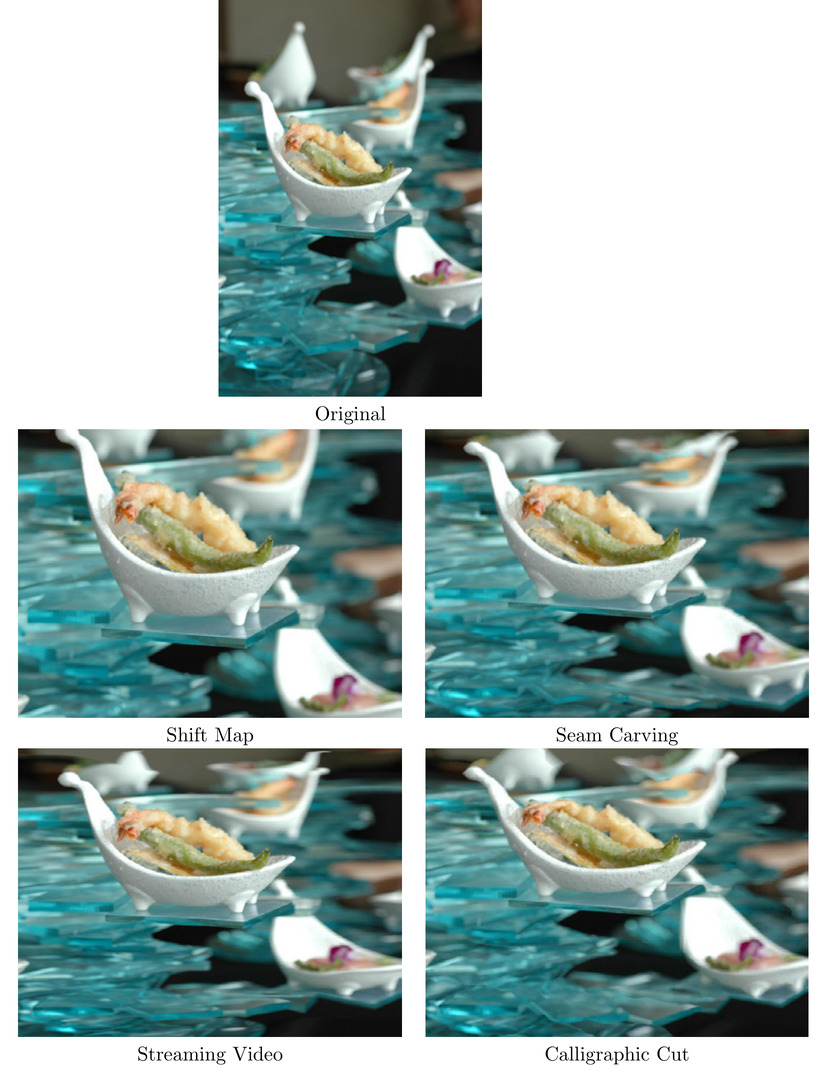}
\caption{RetargetMe benchmark image ``Tempura'' resized to 50\% of its original height.}
\label{fig:page18}
\end{figure}

\begin{figure}[htbp!]
\centering
    \includegraphics[width=0.80\textwidth]{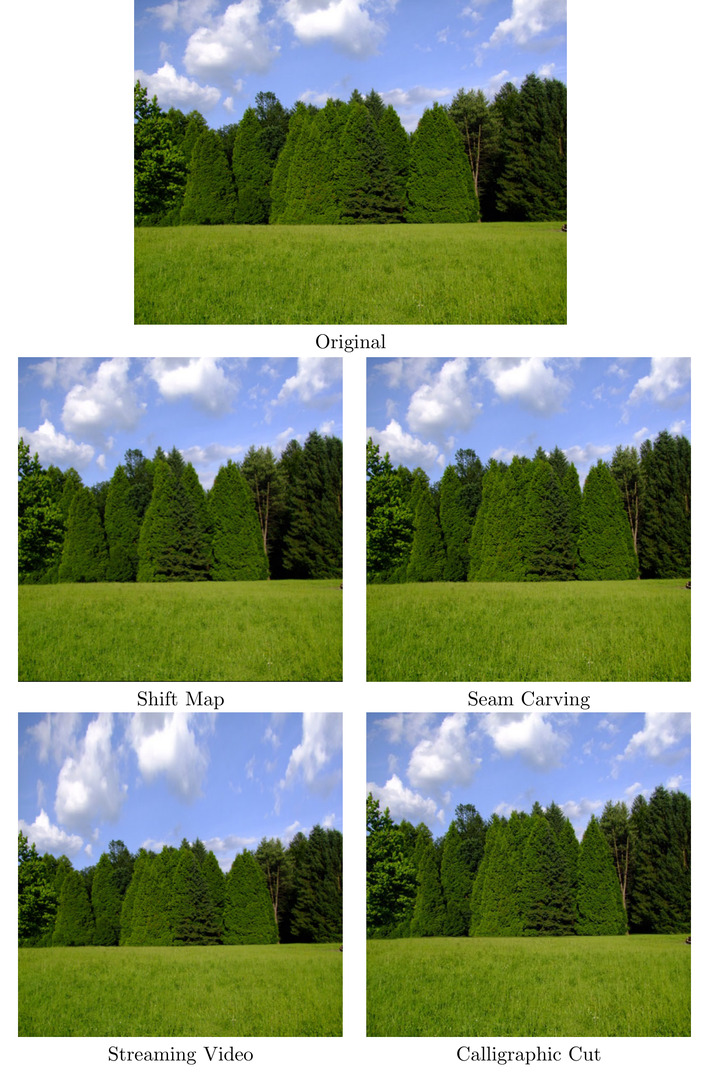}
\caption{RetargetMe benchmark image ``trees'' resized to 75\% of its original width.}
\label{fig:page20}
\end{figure}

\begin{figure}[htbp!]
\centering
    \includegraphics[width=0.60\textwidth]{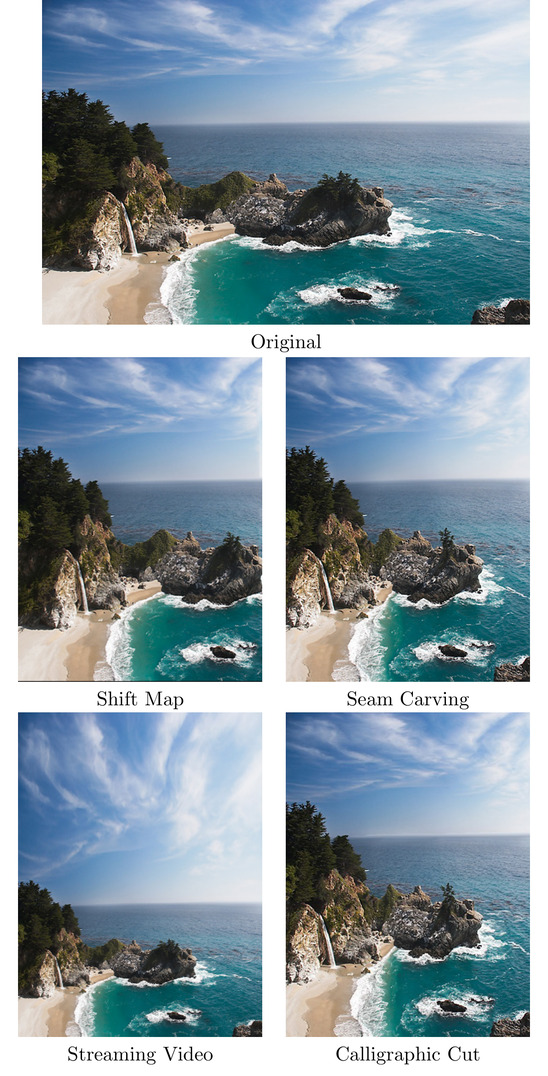}
\caption{RetargetMe benchmark image ``waterfall'' resized to approximately 50\% of its original width.}
\label{fig:page21}
\end{figure}

\paragraph{Landscapes and mixed structures.} In LakeVillage, SetAngle, trees, and waterfall (Figures~\ref{fig:page12}, \ref{fig:page16}, \ref{fig:page20}, and~\ref{fig:page21}), the distribution of natural textures and the relationships between foreground and background are important. Differences among the results in the trees example are relatively subtle, whereas the waterfall comparison exhibits conspicuous differences in the amount and arrangement of sky retained. The Deck and greek wine examples (Figures~\ref{fig:page7} and~\ref{fig:page13}) combine rigid structures with irregular backgrounds, allowing the reader to compare changes in furniture and architectural edges with changes in surrounding textures. The Tempura example (Figure~\ref{fig:page18}) similarly combines recognizable curved objects with a textured background.

\paragraph{Scope of the assessment.} The gallery deliberately retains examples in which the advantages of calligraphic cutting are less apparent, as well as examples that illustrate its geometric potential. These observations are qualitative and do not constitute measured geometric errors or a formal perceptual study. By presenting the complete archived collection, we aim to allow readers to form independent judgments and identify examples for further quantitative investigation.

% The extended RetargetMe figure collection (fig:page2 through fig:page22) remains in the original 4_results file; it is intentionally omitted here to keep the main manuscript compact. Add a supplementary-material link when its public location is established.

% Optional historical gallery; disabled by default to avoid large image files in the main paper.

%\ifccfullgallery
%\subsection{Extended Historical Comparisons}

%\fi

% sec 6

%On the other hand, the calligraphic cutting may later be compared with warping methods by adding their particular saliency maps and user-inputs as constraints to our energy function.

%This is not unexpected based on the great success of seam carving on natural images.

%Note that even in the flagship example of shift-map our method provides an acceptable result in preserving the face, as shown in Figure~\ref{fig:comparison2}.

%This is very important since cartoons and illustrations need to be resized for different devices

% Append after \input{6_appendix} in main.tex. Appendix mode is already active.
% Replace the two screenshot placeholders with actual screenshots after finalizing the interface.
\clearpage
\section{Interactive Calligraphic Cutting: Software and User Guide}
\label{sec:interactive_guide}

The interactive browser implementation complements the theoretical formulation and historical comparisons presented in this paper. It allows readers to apply successive calligraphic cuts to their own images, inspect individual cutting trajectories, and compare the results with forward-energy seam carving. The reference implementation follows the horizontal-chain construction described in Section~4, without additional curvature penalties or learned importance maps. The project page is at \url{https://people.tamu.edu/~ergun/software/calligraphic_cutting/}, accessible through the software collection at \url{https://people.tamu.edu/~ergun/software/index.html}. The project page is intended as an explanatory entry point rather than a direct launch of the application. It will provide access to the reference browser implementation, additional experimental versions as they become available, the research publications, and historical materials from the original SIGGRAPH presentation, including the poster, slides, and video. The reconstructed Python implementation by Youyou Wang is available at \url{https://github.com/frankwings/CalligraphicCut}.

% Update the planned availability language above once the website is published.
\subsection{Preparing an Image and Computing Cuts}

\begin{figure}[H]
\centering
\IfFileExists{suppimages/interface0.jpg}{\includegraphics[width=\textwidth]{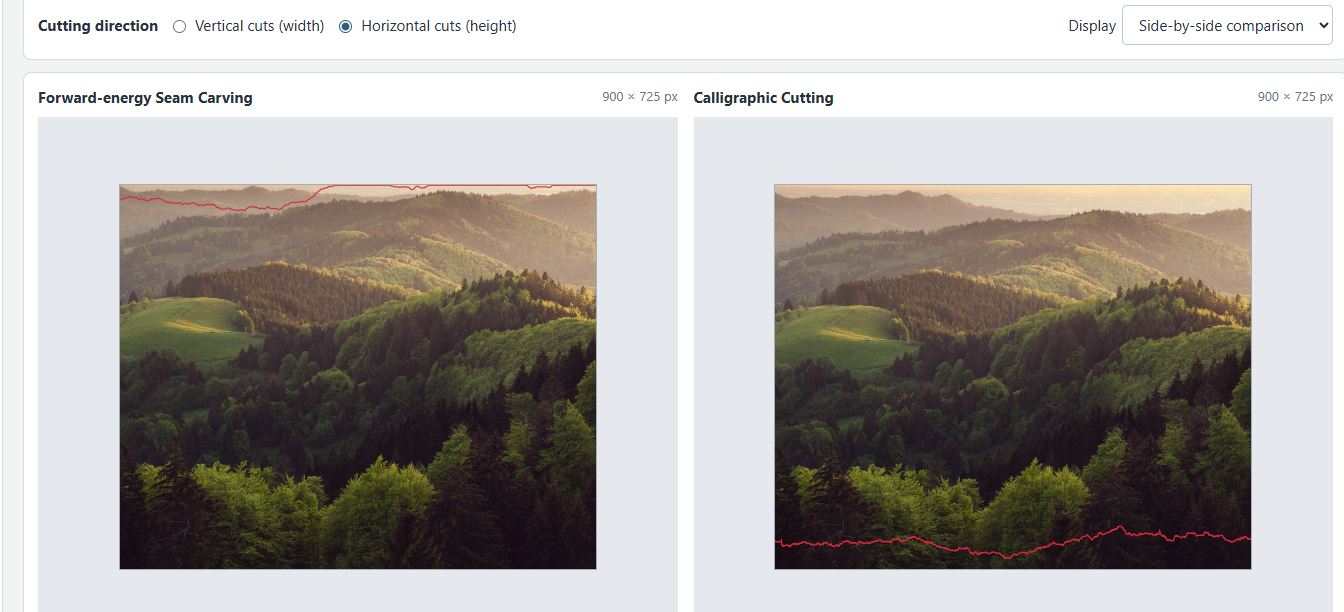}}{\fbox{\parbox[c][0.32\textheight][c]{0.94\textwidth}{\centering Screenshot placeholder: interface overview\\[4pt] Original image, cutting direction, computation controls,\\ and research visualization settings.}}}
\caption{Overview of the interactive calligraphic cutting application. The interface provides image selection, cutting direction, comparison display, computation controls, and optional visualization of the cutting trajectories.}
\label{fig:cc_interface_overview}
\end{figure}

The application runs locally in a web browser without requiring a separate installation or server-side image processing. Figure~\ref{fig:cc_interface_overview} illustrates the interface. To begin, select \emph{Open image} to load a local image, or choose a built-in example from the \emph{Example} menu. The synthetic examples provide particularly useful tests of sharp extrema, curved contours, and oblique boundaries. In the current reference implementation, images whose longer dimension exceeds 900 pixels are proportionally reduced at loading to limit computational and memory requirements. The displayed original dimensions refer to this working image.

Choose vertical cuts to reduce width while retaining height, or horizontal cuts to reduce height while retaining width. The display menu permits a side-by-side comparison or a view of calligraphic cutting alone. Set the maximum reduction percentage before starting computation; for instance, a maximum reduction of 50\% permits removal of approximately half the pixels along the selected dimension. The speed control changes the pace of the interactive computation rather than the geometric construction of cuts. Select \emph{Compute / Play} to begin, \emph{Pause} to suspend the computation, or \emph{Single step} to inspect the next stage of the cutting process. The current cut can be displayed before it is applied. \emph{Stop computation} terminates the process while retaining the cuts already computed, and \emph{Reset} discards the computed sequence and restores the working original image.

\clearpage
\subsection{Interactive Resizing and Comparative Exploration}

\begin{figure}[H]
\centering
\IfFileExists{suppimages/interface1.jpg}{\includegraphics[width=\textwidth]{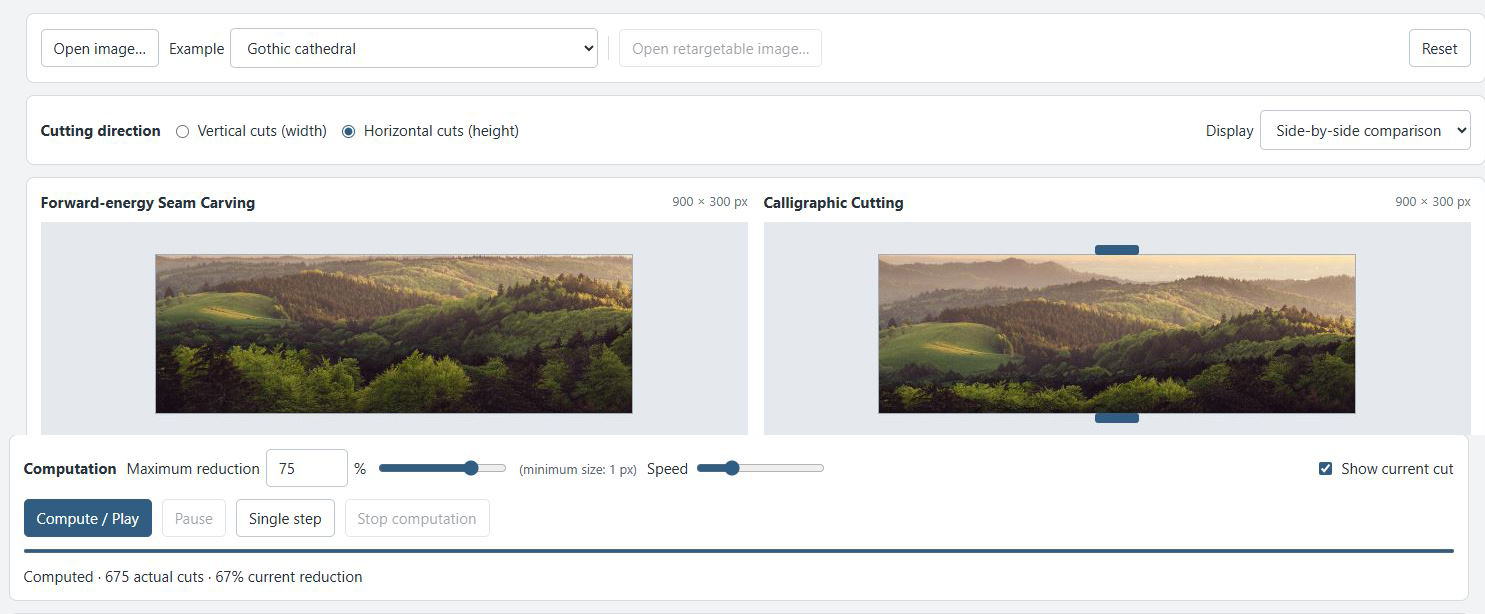}}{\fbox{\parbox[c][0.32\textheight][c]{0.94\textwidth}{\centering Screenshot placeholder: completed comparison\\[4pt] Forward-energy seam carving and calligraphic cutting\\ at the same reduced width, with interactive resizing handles.}}}
\caption{Interactive exploration of the computed resizing sequence. The two methods are displayed at identical dimensions, allowing readers to examine differences in contour continuity, straightness, characteristic angles, and the distribution of removed content.}
\label{fig:cc_interface_comparison}
\end{figure}

After the computation finishes (or is stopped after at least one cut), the user can interactively explore the precomputed sequence of resized images. Drag the blue handles at the left or right edge for width reduction, or at the top or bottom edge for height reduction. Alternatively, enter the desired dimension in the \emph{Current size} field. The admissible range extends from the original dimension to the smallest dimension already computed. The \emph{Original size} control returns the display to the original working image without discarding the computed cuts. Both comparison views remain synchronized at the same dimensions. Figure~\ref{fig:cc_interface_comparison} illustrates this mode of operation. Select \emph{Save PNG} to export the current calligraphic cutting result without the diagnostic overlays.

\subsection{Reference Parameters and Research Visualization}

The reference algorithm parameters are the weak-gradient threshold $\xi_1=0.003$ and the directional reliability threshold $\xi_2=0.3$, using the normalized Sobel gradient described in Section~4. These thresholds determine when a contour-following tangent estimate is treated as reliable. Unreliable samples are handled through same-column links or horizontal-chain resolution, as appropriate. Changing either threshold resets the computation; the reference defaults can be restored through the corresponding control. For reproducible comparisons, we recommend beginning with these defaults and changing one parameter at a time. The research visualization controls allow the central cutting trajectory and pixel grid to be displayed. The current-cut overlay helps relate the geometric construction to the observed changes in image content.

The application retains floating-point color values between successive cuts and recomputes gradients after each cut. Interactive resizing explores the computed sequence rather than recovering content from a single reduced raster image. Readers may use synthetic examples to inspect the preservation of straight segments and sharp extrema, and photographs to examine the behavior of the method on more complex structures. These explorations support independent geometric and visual assessment, but do not establish a universal perceptual preference. Alternative browser implementations, if provided on the project page, should be distinguished from the reference implementation when reporting experimental results.

% Recheck control names, image-loading limit, and screenshot captions against the released interface.
% The current draft documents the working V13 reference implementation; disabled retargetable-image controls are intentionally not described as available features.

\end{document}